\documentclass[fleqn,usenatbib]{mnras}
\usepackage{newtxtext}
\usepackage[varvw]{newtxmath}%
\usepackage[T1]{fontenc}

\DeclareRobustCommand{\VAN}[3]{#2}
\let\VANthebibliography\thebibliography
\def\thebibliography{\DeclareRobustCommand{\VAN}[3]{##3}\VANthebibliography}

\usepackage{graphicx}%
\usepackage{amsmath}%
\usepackage{booktabs}
\usepackage{color}
\usepackage{orcidlink}%
\hypersetup{hypertexnames=false}

\newcommand{\msun}{\mathrm{M}_{\odot}}
\newcommand{\mpo}{{\tt MAMPOSSt-PM}}

\title[A dark matter halo in NGC 6397?]{A dark matter halo in NGC~6397? The role of tides and stellar distances}

\author[T. Yasin et al.]{
Tariq Yasin\,\orcidlink{0000-0002-6314-1607},$^{1}$\thanks{E-mail: tariq.yasin@physics.ox.ac.uk}
Gary A. Mamon\,\orcidlink{0000-0001-8956-5953},$^{2}$
and Eduardo Vitral\,\orcidlink{0000-0002-2732-9717}$^{3,4}$
\\
$^{1}$Astrophysics, University of Oxford, Denys Wilkinson Building, Keble Road, Oxford, OX1 3RH, UK\\
$^{2}$Institut d'Astrophysique de Paris (UMR 7095: CNRS \& Sorbonne Universit\'e), 98 bis bd Arago, F-75014 Paris, France\\
$^{3}$Institute for Astronomy, University of Edinburgh, Royal Observatory, Blackford Hill, Edinburgh EH9 3HJ, UK\\
$^4$LIRA, Observatoire de Paris, Université PSL, Sorbonne Université, Université Paris Cité, CY Cergy Paris Université, CNRS, 92195 Meudon, France
}

\date{Accepted XXX. Received YYY; in original form ZZZ}

\pubyear{2026}

\begin{document}
\label{firstpage}
\pagerange{\pageref{firstpage}--\pageref{lastpage}}
\maketitle

\begin{abstract}
Whether globular clusters (GCs) formed within their own dark matter halo remains an open question. One possible signature of a surviving halo is an elevated velocity dispersion in the cluster outskirts. We test this for NGC~6397, the second-closest GC, whose \emph{Gaia} proper motion dispersion rises beyond $\approx5$ effective radii ($R_{\rm e}$). We introduce, in \mpo, a proper motion space formulation of spherical Jeans modelling that forward models each star's raw proper motion, marginalises over its unknown depth within the cluster and includes the full \emph{Gaia} covariance. We show that neglecting this depth biases the inferred dark mass upward, most severely for nearby, extended clusters with large bulk proper motions. We then apply our likelihood to NGC~6397, comparing models with and without a halo in samples reaching increasingly large projected radii. In those reaching $4$--$6\,R_{\rm e}$, well inside the Jacobi radius, where equilibrium modelling is most reliable, a halo is disfavoured. A halo is preferred within $2\,R_{\rm e}$, but the implied mass lies beyond the data and is disfavoured by wider samples. A halo is also preferred near the cluster edge, but a non-parametric profile places the extra mass in a shell near the Jacobi radius. Dark-matter-free $N$-body simulations show that tidally stripped stars produce a comparable outer rise in dispersion, and mock catalogues drawn from them return halo parameters similar to the data's at many orbital phases. On balance, our analysis finds that the present-day internal dynamics of NGC~6397 do not require an extended halo.

\end{abstract}


\section{Introduction}
\label{sec:intro}

The gravitational influence of dark matter (DM) has been measured from the anisotropies of the cosmic microwave background \citep{planckcollaborationPlanck2018Results2020a}, through the lensing and hot-gas haloes of galaxy clusters \citep{cloweDirectEmpiricalProof2006,allenCosmologicalParametersObservations2011}, down to the rotation curves of individual galaxies \citep{bosmaDistributionKinematicsNeutral1978,rubinRotationalProperties211980}. The least massive systems known to be dominated by it are the faintest dwarf galaxies; below their scale its distribution is untested, even though cold dark matter is expected to cluster down to Earth-mass haloes \citep{wangUniversalityStructureDark2019}.

Globular clusters (GCs) sit at this frontier. They are dense systems with stellar masses comparable to those of the smallest dwarfs, yet no dark matter component has ever been securely detected in one: across the Milky Way population, dynamical mass-to-light ratios are consistent with the stellar content alone \citep{kruijssenDissolutionSolutionReduced2009,baumgardtCatalogueMassesStructural2018}. Stars are also seen escaping from many clusters in tidal tails \citep[e.g.][]{odenkirchenDetectionMassiveTidal2001}; additional bound mass would deepen the potential and suppress this escape, so the observed rates place limits on any dark component within or beyond the stellar distribution, and argue strongly against extended haloes \citep{mooreConstraintsGlobalMasstolight1996}. Several models nevertheless suggest that at least some GCs formed within DM mini-haloes at high redshift \citep[e.g.][]{peeblesDarkMatterOrigin1984,ricottiCommonOriginGlobular2016,gutckeLowmassGlobularClusters2024}, and simulations of their formation increasingly blur the boundary between clusters and dwarfs \citep{taylorEmergenceGlobularClusters2025}. In this formation channel, tidal interactions with the host galaxy progressively strip the mini-halo, exposing the compact stellar system seen today; if stripping is incomplete, part of the halo survives in the cluster outskirts \citep{mashchenkoGlobularClustersDark2005,vitralPropertiesGlobularClusters2022a}. \citet{penarrubiaStellarEnvelopesGlobular2017} derive the equilibrium distribution of stars ejected from the core of a GC embedded in a DM halo, which form an extended stellar envelope. Detecting a remnant halo around a GC would therefore favour this channel over the other proposed formation scenarios \citep[e.g.][]{Peebles&Dicke68,Searle&Zinn78,Harris91,Forbes+97,Abadi+06,PortegiesZwart+10,Longmore+14,KruijssenDiederik14,KruijssenDiederik15}.

Whether GCs host DM haloes, today or for much of their lives, also bears on the many analyses that use GCs as dynamical probes, most of which model them as purely stellar systems. The tidal streams of dissolving clusters are used to constrain the Galactic potential \citep[e.g.][]{price-whelanINFERRINGGRAVITATIONALPOTENTIAL2014,pearsonTidalStreamMorphology2015,Ibata+24} and to search for dark subhaloes through the density perturbations they imprint, probing the particle nature of DM itself \citep[e.g.][]{Carlberg16,banikNovelConstraintsParticle2021}. The survival and positions of clusters within dwarf galaxies constrain the host DM halo through dynamical friction \citep{orkneyGlobularClustersProbes2019,boldriniFornaxGlobularCluster2019}. In the classic ``Fornax timing problem'', dynamical friction should long ago have dragged the Fornax dwarf spheroidal's GCs  into its centre, yet they persist \citep{tremaineFormationNucleiGalaxies1976,ohGlobularClustersFornax2000}; embedding them in DM mini-haloes has been proposed as a solution \citep{boldriniEmbeddingGlobularClusters2020}. A retained halo would change how a cluster disrupts, how fast it sinks, and the stream it sheds. Such a case may already have been observed in the extremely metal-poor stream C-19, which shows GC abundance patterns yet is dynamically hot \citep{yuanPristineSurveyXVII2022}, with a width and velocity dispersion too large for the debris of a GC without DM on its orbit, but reproduced by the tidal disruption of a stellar system with GC-like abundances embedded in a cold DM subhalo \citep{erraniPristineSurveyXVIII2022}.

In clusters that have not been disrupted, the signature of an extended DM halo would be kinematic. By adding mass at large radii, a halo flattens or reverses the outward decline of the stellar velocity dispersion, both in equilibrium models \citep{penarrubiaStellarEnvelopesGlobular2017} and in cosmological simulations that evolve clusters inside their own subhaloes \citep{carlbergSimulatingGlobularClusters2022}. Flat or rising outer velocity-dispersion profiles in some globular clusters have been interpreted as possible evidence for surviving DM haloes \citep{bianchiniExploringOutskirtsGlobular2019,carlbergTestingDarkMatter2021}. For example, \citet{bianchiniExploringOutskirtsGlobular2019} found flat dispersions extending to the Jacobi radius in NGC~3201, and in NGC~6397 itself the \emph{Gaia} dispersion profile in fig.~6 of \citet{vitralDoesNGC63972021}, outside the $8\,$arcmin they modelled, rises beyond $\simeq18\,$arcmin ($3.7\,R_\mathrm{e}$). Across larger samples, \citet{hernandezAsymptoticKinematicsGlobular2020} found the asymptotic outer dispersion of 40 GCs to scale with stellar mass, while \citet{carlbergTestingDarkMatter2021} measured \emph{Gaia} proper motion dispersion profiles in the outskirts of 19 metal-poor GCs: eleven fall with radius, six are approximately flat, and two rise outward. A remnant DM halo has also been proposed for NGC~5824 from its extended, untruncated stellar envelope \citep{diazCaseNGC5824Cluster2026}, and claimed for M54 from its outer kinematics \citep{carlbergDarkMatterHalo2022}, though M54 is the nuclear cluster of the Sagittarius dwarf and so sits within a dark halo of its host rather than one of its own; the flat outer dispersion of NGC~4147 has instead been attributed to formation in a dwarf galaxy later accreted by the Milky Way \citep{piattiDarkMatterFormation2025}.

Tests in other GCs, however, have found no DM halo. In the remote GCs NGC~2419 and MGC1, tides are too weak to shape the outskirts. A DM halo would flatten the outer stellar density profile by binding stars at larger radii, but neither GC shows such a flattening, which led \citet{conroyEvidenceDarkMatter2011} to exclude DM haloes exceeding the stellar mass. Kinematic tests point the same way. The mass-to-light ratio of NGC~2419 is consistent with its stellar population alone \citep{baumgardtVelocityDispersionMasstolight2009}; \citet{ibataGlobularClustersPossess2013} could not rule out DM in NGC~2419 entirely, but any within its $10\,$arcmin extent must be far more concentrated than a plausible progenitor halo; and a spherical Jeans analysis of ten nearby GCs found no evidence for a dark component \citep{reynosoCordovaUpperLimitsDark2022}. Whether claiming a DM halo or excluding one, the kinematic analyses assume dynamical equilibrium, and most work from binned dispersion profiles rather than the individual stars; those that report haloes also do not infer the orbital anisotropy jointly with the mass. Many of the proper motion analyses are also vulnerable to a further systematic, the conversion to velocities at a single cluster distance, which causes biases when the data reach deep into the cluster outskirts, where the signal of an extended halo should be strongest.

Here we improve on the dynamical modelling by developing a spherical Jeans analysis that forward models per-star proper motions and infers the orbital anisotropy jointly with a multi-component mass profile. We do this by extending \mpo\ \citep{vitralDoesNGC63972021},\footnote{\mpo\ was conceived and first coded by G. Mamon.} an extension of \texttt{MAMPOSSt} (Modelling Anisotropy and Mass Profiles of Observed Spherical Systems; \citealt*{mamonMAMPOSStModellingAnisotropy2013}), a Bayesian mass-orbit modelling framework that solves the spherical Jeans equation and evaluates the resulting velocity distribution star by star. \texttt{MAMPOSSt} and \mpo\ performed very well in a comparison of analogous codes to recover the radial profiles of mass and velocity anisotropy \citep{readBreakingBetaComparison2021}. \mpo\ has been applied to the internal kinematics of three nearby GCs, including NGC~6397 \citep{vitralDoesNGC63972021,vitralStellarGraveyardsClustering2022,vitralElusiveDarkCentral2023}, and to the DM halo of the Draco dwarf spheroidal \citep{vitralHSTPROMOInternalProper2024}, but the GC studies focused on dark masses in the inner cluster and did not include an extended DM component. \mpo\ currently uses a plane-of-sky velocity likelihood, converting \emph{Gaia} proper motions to velocities at a single assumed cluster distance. We instead write the likelihood in terms of the raw proper motions, which lets us marginalise each star's unknown depth within the cluster, removing the single-distance projection bias, and include the full proper motion covariance. We compare models with and without a dark halo by their Bayesian evidence, testing density profiles motivated by simulations of halo stripping in GCs \citep{mashchenkoGlobularClustersDark2005,vitralPropertiesGlobularClusters2022a}, as well as a non-parametric mass profile.

As a first application we choose NGC~6397, the second-closest GC to the Sun, at $2.48\,$kpc \citep{baumgardtAccurateDistancesGalactic2021} and close enough that \emph{Gaia} measures the proper motion of each member star individually. A DM mini-halo has already been proposed for it. \citet{boldriniAbsenceObviousTidal2021} argued from $N$-body simulations that a purely baryonic cluster in the Milky Way's tidal field should develop tidal tails exceeding $1\,$kpc and approach disruption by the present day, found no such tails in \emph{Gaia} EDR3, and suggested that a mini-halo shielded the cluster from stripping before being removed itself. They also noted that a surviving remnant could heat the cluster outskirts, pointing to the outer rise in the dispersion profile of \citet{vitralDoesNGC63972021}, the signal we test here. Its origin leaves room for one. Dynamically it is classified as having formed in situ, on a disc-like orbit \citep{massariOriginSystemGlobular2019,boldriniNewClassificationExsitu2025}, yet it is far more metal-poor than typical disc material, and the classification lies close to the in-situ/accreted boundary \citep{boldriniNewClassificationExsitu2025}, so a high-redshift mini-halo origin is not excluded. The mini-halo interpretation is contested. The recent direct $N$-body models of \citet{arnoldDirectNBodySimulations2025} reproduce the present-day structure of NGC~6397, and the extra-tidal stars seen in \emph{Gaia} DR3, from a purely stellar cluster with no dark component.

Our dynamical analysis assumes equilibrium, but that assumption is weakest in the outskirts, the same region where the halo signal is strongest. Stars near the Jacobi radius are the first to be disturbed by tides, and those that are energetically unbound yet remain close to the cluster for many orbital periods (`potential escapers') can inflate the outer dispersion of a cluster with no DM at all \citep{kupperPeculiaritiesVelocityDispersion2010,claydonPropertiesEnergeticallyUnbound2017,claydonSphericalModelsStar2019}; the simulations of \citet{vitralPropertiesGlobularClusters2022a} show tidally driven inflation of the outer dispersion both with and without a mini-halo. An equilibrium model has no way to represent such stars, which may bias the inferred mass and/or anisotropy. We therefore fit our dynamical models within seven apertures, from $\sim2$ effective radii out to the Jacobi radius, so that we can test whether the evidence for a halo rests on the outermost, possibly tidally affected stars. We also run DM-free $N$-body simulations of NGC~6397 on its orbit, to test whether tides alone can reproduce the observed dynamics. Finally, we repeat our full inference procedure on mock catalogues drawn from the simulations, to test what fitting an equilibrium halo model returns for a tidally evolved cluster.

The structure of the paper is as follows. Section~\ref{sec:data} describes the proper motion sample. Section~\ref{sec:dynamics} sets out the proper motion space likelihood, the mass and anisotropy models, the priors and the evidence calculation, and Section~\ref{sec:simulations} the DM-free $N$-body simulations. Section~\ref{sec:results} gives the halo constraints and their run with aperture, and compares the simulated clusters, and mock catalogues drawn from them, with the data. Section~\ref{sec:discussion} weighs a remnant halo against tides for NGC~6397, and identifies for which other Milky Way GCs the single-distance bias is important when analysing the outskirts; Section~\ref{sec:conclusions} concludes. Throughout, $R$ denotes projected radius and $r$ three-dimensional radius.

\section{Data}
\label{sec:data}

\begin{figure*}
\centering
\includegraphics[width=\textwidth]{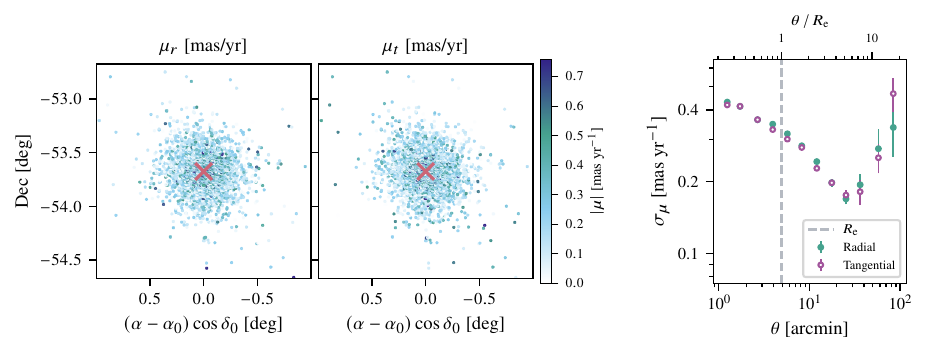}
\caption{\emph{Left and centre:} sky distribution of the NGC~6397 sample about the cluster centre ($\alpha_0,\delta_0$; red cross), coloured by the absolute radial ($\mu_r$, left) and tangential ($\mu_t$, centre) residual proper motion after subtraction of the bulk motion. \emph{Right:} binned radial (filled) and tangential (open) proper motion dispersions against angular distance $\theta$ from the cluster centre, corrected for measurement uncertainties, with error bars as described in Section~\ref{sec:data}. The dashed line marks the projected effective radius $R_{\rm e}$ (Table~\ref{tab:properties}). The dispersions include a contribution from the spread of stellar depths along the line of sight, which our distance-marginalised likelihood accounts for.
}
\label{fig:sky}
\end{figure*}

Our data combine proper motion measurements from \emph{Gaia} EDR3, obtained from the \emph{Gaia} archive,\footnote{\url{https://gea.esac.esa.int/archive/}} with the \emph{HST} proper motions of \citeauthor{vitralStellarGraveyardsClustering2022} (\citeyear{vitralStellarGraveyardsClustering2022}, henceforth V+22) in the central region. For each star the catalogue supplies the two proper motion components $(\mu_{\alpha*},\mu_\delta)$ together with the full $2\times2$ measurement covariance -- that is, the two component uncertainties and their correlation coefficient (all three enter the likelihood through $\boldsymbol{\Sigma}_{\rm Gaia}$ in equation~\ref{eq:ctot}). We do not include line-of-sight velocities, as they are available for far fewer stars and are more susceptible to systematic effects such as binary orbital motions and spectral template mismatch.
NGC~6397 is among the nearest and best-studied globular clusters: it is old, metal-poor, nearly spherical, and has very low rotation relative to its velocity dispersion \citep{bianchiniInternalRotationGlobular2018,sollimaEyeGaiaGlobular2019}. The key properties adopted in this work are summarised in Table~\ref{tab:properties}.

We apply the same selection and processing to the \emph{Gaia} EDR3 and \emph{HST} proper motion data as 
\cite{vitralStellarGraveyardsClustering2022}. We retain the full cleaned \citeauthor{vitralStellarGraveyardsClustering2022} \emph{HST} sample of 6499 stars in the central region (202$''$ field of view), while extending the \emph{Gaia} EDR3 sample to a much larger radius of $2^{\circ}$, as we are seeking to detect DM in the outskirts. The resulting combined sample contains 14\,034 member stars, comprising 6499 \emph{HST} stars and 7535 \emph{Gaia} stars; the analyses below use subsets of it, since each aperture keeps only the stars inside its projected radius: 11\,962 lie within the smallest ($\theta_{\rm max}=11\,$arcmin) and 14\,018 within the largest ($70\,$arcmin), the remaining 16 lying beyond $70\,$arcmin. In brief, the V+22 selection combines three requirements: a Renormalised Unit Weight Error below the 90th percentile of the sample (${\tt RUWE} \lesssim 1.1$), a proper motion membership probability $P_{\rm mem}>0.9$ under a mixture fit of a Gaussian cluster and an asymmetric Pearson~VII field population, and then a colour--magnitude filter.  The magnitude range follows from the V+22 stitching rather than from a separate cut: the bright limit is set by the brightest \emph{HST} star, at F606W\,$=16.2$, and the samples reach $19.0$ (\emph{Gaia}) and $21.6$ (\emph{HST}). These cuts are fixed properties of the catalogue; the field star (FS) interloper fraction inferred in our modelling ($N_{\rm FS}/N_{\rm GC} \lesssim 10^{-4}$; Section~\ref{sec:results}) measures only the residual field contamination that survives them. Because $P_{\rm mem}$ is computed from the measured proper motion, this cut could in principle remove genuine members with large velocities; we bound its effect in Section~\ref{ssec:caveats} and find it negligible within $40\,$arcmin.

\begin{table}
\centering
\caption{Properties of NGC~6397. The distance is the combined measurement of \citet{baumgardtAccurateDistancesGalactic2021}, sampled in the inference (Table~\ref{tab:model_params}); plot coordinate conversions use the reference value $D_0=2.48$\,kpc; all other values are from V+22. The quoted structural parameters are the V+22 values for the model including a diffuse central cluster of unresolved objects with \emph{Gaia}.}
\label{tab:properties}
\begin{tabular}{lc}
\hline
Property & Value \\
\hline
Distance & $2.482 \pm 0.019\,$kpc \\
Age & $12.87\,$Gyr \\
$[\mathrm{M/H}]$ & $-1.54$ \\
$A_V$ & $0.558$ \\
$R_{\rm e}$ & $4\farcm9 = 3.54\,$pc \\
S\'{e}rsic index $n$ & $3.27$ \\
Total stellar mass $M_\star$ & $1.13 \times 10^5\,\msun$ \\
$(\alpha_0,\,\delta_0)$ & $(265\fdg175,\,-53\fdg674)$ \\
\hline
\end{tabular}
\end{table}

Fig.~\ref{fig:sky} shows the sky distribution of the sample, coloured by the residual proper motion after subtraction of the bulk motion, together with the binned radial and tangential dispersions $\sigma_{\mu_r}$ and $\sigma_{\mu_t}$. The residual motions are largest in the dense core, and a population of stars with elevated residuals is visible in the outskirts, where the binned dispersion turns up beyond $\approx5\,R_{\rm e}$. Dispersions are estimated by Gaussian maximum likelihood \citep{vanderMarelAnderson2010} in the well-populated inner bins, with the bias correction and uncertainties from Monte Carlo resampling, and by the Gapper estimator \citep{wainerThissenRobust1976,beersEstimatingLocationScale1990} with bootstrap uncertainties in the sparse outer bins ($\lesssim 30$ stars), where the maximum-likelihood estimate becomes unreliable. This upturn is measured in proper motion space. Converting proper motions to intrinsic velocities requires a distance for each star, and previous DM studies of nearby clusters adopted a single common distance, neglecting the cluster's line-of-sight depth and the changing projection of its bulk motion across the field; both alter the shape of the converted profile, and both matter for a cluster as extended on the sky as NGC~6397. We therefore evaluate the likelihood directly in proper motion space (PM-space), as set out in Section~\ref{sec:dynamics}.

\section{Dynamical Inference}
\label{sec:dynamics}

\begin{figure*}
\centering
\includegraphics[width=\textwidth]{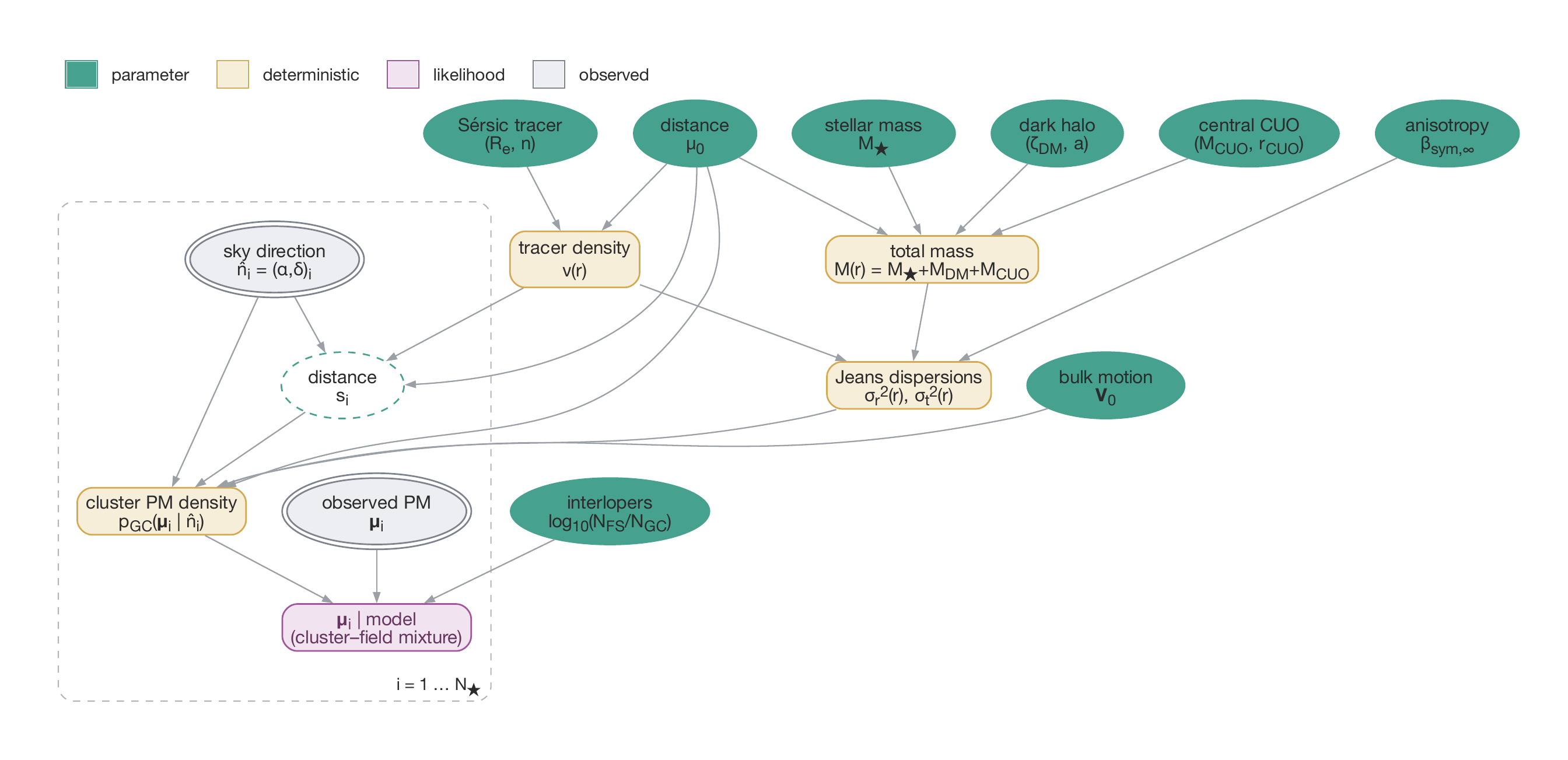}
\caption{Probabilistic graphical model of the PM-space \mpo\ likelihood. Teal ellipses are free parameters, gold boxes are deterministic quantities, the pink box is the likelihood, and grey double-outlined ellipses are observed data. The dashed ellipse $s_i$ denotes a per-star latent distance that is marginalised, not sampled. The mass, anisotropy and tracer parameters determine the total mass $M(r)$, the deprojected S\'{e}rsic tracer density $\nu(r)$ and the spherical Jeans dispersions $\sigma_r^2(r)$ and $\sigma_t^2 = (1-\beta)\sigma_r^2$, which fix the velocity ellipsoid (equation~\ref{eq:cv}). Within the per-star plate ($i = 1\ldots N_\star$), each star's observed sky direction $\hat{\mathbf n}_i$ and its marginalised heliocentric distance $s_i$, together with the bulk motion $\mathbf V_0$, set the raw proper motion density of the cluster $p_{\rm GC}(\boldsymbol{\mu}_i\,|\,\hat{\mathbf n}_i)$, which with the field-to-cluster ratio enters the cluster--field mixture likelihood for the observed proper motion $\boldsymbol{\mu}_i$.
}
\label{fig:dag}
\end{figure*}

We test the DM halo hypothesis by modelling the stellar proper motions with \mpo, comparing models with and without a DM halo. \mpo\ solves the spherical Jeans equation with a parametric anisotropy profile and a locally Gaussian velocity ellipsoid, and evaluates the likelihood star by star. We extend it to forward model each star's raw \emph{Gaia} proper motion given its sky position, marginalising its heliocentric distance along the line of sight.

\subsection{Likelihood and conditioning} \label{sssec: analysis-formalism}

Each star~$i$ in our sample has a sky direction $\hat{\mathbf n}_i$, an angular separation $\theta_i$ from the cluster centre $\hat{\mathbf n}_0$, a raw proper motion vector $\boldsymbol{\mu}_i = (\mu_{\alpha*,i},\,\mu_{\delta,i})$, and its $2\times 2$ measurement covariance $\boldsymbol{\Sigma}_{{\rm Gaia},i}$. Our goal is to infer a model parameter vector $\boldsymbol{\Theta}$ --- comprising the mass profile, velocity anisotropy profile, tracer surface density, cluster distance, bulk motion, and a field contamination fraction (Table~\ref{tab:model_params}). 
The likelihood is a product over individual stars,
\begin{equation}
    \mathcal{L}(\boldsymbol{\Theta}) = \prod_i p(\boldsymbol{\mu}_i\,|\,\hat{\mathbf n}_i;\,\boldsymbol{\Theta}) \ ,
    \label{eq:likelihood}
\end{equation}
of the raw proper motion density at each star's observed sky direction. We condition on the observed sky directions $\{\hat{\mathbf n}_i\}$ and on sample inclusion within the angular aperture $\theta_{\rm max}$ rather than modelling the joint distribution $p(\boldsymbol{\mu}_i,\hat{\mathbf n}_i\,|\,\boldsymbol{\Theta})$. Under this conditioning the angular number-count likelihood and its selection (which is awkward for our kinematic sample) are not part of the inference. The tracer density still enters, through the Jeans equation and as the prior on stellar distance, described by S\'{e}rsic parameters with priors from photometry. Conditioning on position does not, however, make the sample's construction ignorable. We assume that whether a star at a given position enters the sample does not depend on its proper motion. That assumption is not exact here, because the membership cut of Section~\ref{sec:data} is itself made in the proper motion plane; we bound the resulting bias in Section~\ref{ssec:caveats} rather than modelling it explicitly.

The observed sample contains field-star interlopers, so the per-star likelihood is a two-component mixture: a cluster term $p_{\rm GC}(\boldsymbol{\mu}\,|\,\hat{\mathbf n};\,\boldsymbol{\Theta})$ and a field term (Section~\ref{sssec:field}). The central computational task is evaluating $p_{\rm GC}$, the cluster prediction for the raw Gaia proper motion of a star at observed sky direction $\hat{\mathbf n}_i$. Section~\ref{sssec:forward_model} derives $p_{\rm GC}$ in three steps: the intrinsic dynamics, their transformation to proper motion and the integration along the line of sight. Only the first appears in the velocity-space \mpo\ likelihood. Fig.~\ref{fig:dag} shows the generative structure of the model as a probabilistic graphical model: the global parameters, the deterministic intrinsic quantities they determine, and the per-star likelihood.

\subsection{Forward model}
\label{sssec:forward_model}

\begin{figure*}
\centering
\includegraphics[width=\textwidth]{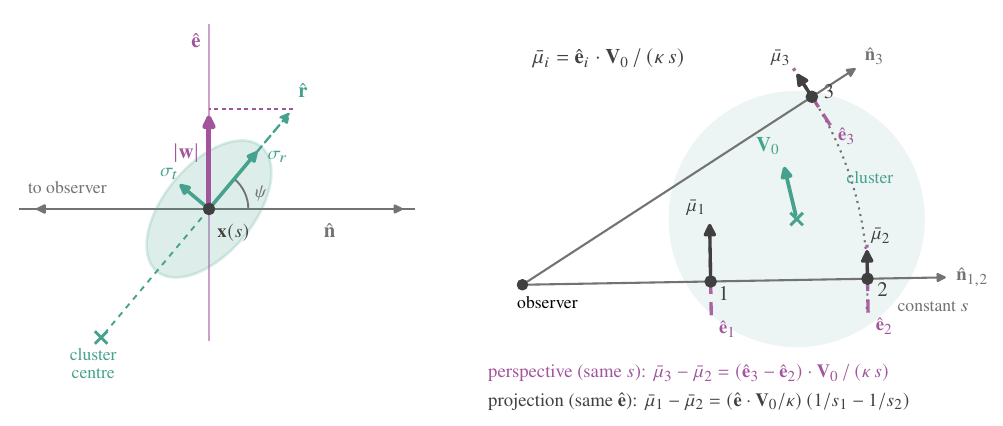}
\caption{Mapping of the cluster's three-dimensional velocity distribution to proper motions (Section~\ref{sssec:forward_model}). Teal marks cluster quantities and purple the sky-tangent basis. Both panels are planar cuts through the observer, the cluster centre and the star, so the drawn $\hat{\mathbf e}$ is the tangent direction in that plane and stands for the full basis $(\hat{\mathbf e}_{\alpha},\hat{\mathbf e}_{\delta})$ of equation~(\ref{eq:cmu}). \emph{Left:} the velocity covariance at a point $\mathbf x(s)$ on the line of sight $\hat{\mathbf n}$. The velocity ellipsoid (equation~\ref{eq:cv}) has dispersion $\sigma_r$ along the cluster-centric radial direction $\hat{\mathbf r}$ and $\sigma_t$ perpendicular to it. Its variance along $\hat{\mathbf e}$ is $\sigma_t^2+(\sigma_r^2-\sigma_t^2)|\mathbf w|^2$, where $|\mathbf w|=\sin\psi$ (purple arrow) is the projection of $\hat{\mathbf r}$ on to the plane of the sky and $\psi$ is the angle between $\hat{\mathbf r}$ and $\hat{\mathbf n}$. \emph{Right:} the mean proper motions $\bar\mu_i$ (black arrows) of three stars in the cluster (teal shading). The bulk velocity $\mathbf V_0$ (teal arrow at the cluster centre) projects on to each star's sky-tangent direction $\hat{\mathbf e}_i$ (dashed purple, perpendicular to that star's line of sight) as $\bar\mu_i = \hat{\mathbf e}_i\cdot\mathbf V_0/(\kappa s)$, the component form of equation~(\ref{eq:pm_mean}). Stars 1 and 2 share a line of sight, so their mean proper motions are parallel with lengths scaling as $1/s$ (the single-distance projection effect). Stars 2 and 3 lie at the same distance $s$, and $\bar\mu$ rotates with the tangent basis (the perspective effect). The relations below the panel give the difference in mean proper motion due to each effect.}
\label{fig:pmforward_geometry}
\end{figure*}

A star is labelled by its observed sky direction $\hat{\mathbf n}_i$ and an unobserved heliocentric depth $s$ along the line of sight in that direction. The cluster-centric position, radius and radial direction at that point are
\begin{equation}
    \mathbf x_i(s) = s\,\hat{\mathbf n}_i - D\,\hat{\mathbf n}_0, \qquad r_i(s) = \bigl|\mathbf x_i(s)\bigr|, \qquad \hat{\mathbf r}_i(s) = \frac{\mathbf x_i(s)}{r_i(s)},
    \label{eq:xs}
\end{equation}
with $\hat{\mathbf n}_0$ the fixed cluster sky position and $D$ the cluster distance, sampled as described below. All vectors here and below are written in a common equatorial Cartesian frame, so that cluster-centric and sky-tangent directions can be combined by dot products alone. Every quantity below is evaluated at this point, and $\hat{\mathbf r}_i(s)$ rotates as $s$ varies along the line of sight (Fig.~\ref{fig:pmforward_geometry}).

\subsubsection*{Intrinsic dynamics}

Given parametric profiles for the total mass $M(r)$, velocity anisotropy $\beta(r)$, and tracer number density $\nu(r)$ (Sections~\ref{sssec: massbeta}--\ref{sssec: surfdens}), the three-dimensional radial velocity dispersion $\sigma_r^2(r)$ is obtained by solving the spherical Jeans equation under the assumption of a steady state and no streaming \citep{Binney80}:
\begin{equation}
  \frac{{\rm d}\left (\nu\sigma_r^2\right)}{{\rm d}r} + 2\,\frac{\beta(r)}{
    r}\,\nu(r)\sigma_r^2(r) = -\nu(r) \frac{G\,M(r)}{r^2} \ .
\label{eq: jeans}
\end{equation}
This is the only point at which the mass profile enters the dynamical model. The velocity anisotropy is defined as
\begin{equation} \label{eq: anisotropy}
    \beta(r) = 1 - \displaystyle{\frac{\sigma_{\theta}^{2}(r) + \sigma_{\phi}^{2}(r)}{2 \,\sigma_{r}^{2}(r)}} \ ,
\end{equation}
where the subscripts $\theta$ and $\phi$ denote tangential components in spherical coordinates, and under the assumption of spherical symmetry $\sigma_\phi = \sigma_\theta$.

Following \citet{mamonMAMPOSStModellingAnisotropy2013}, the local velocity distribution at $\mathbf x_i(s)$ is taken to be an anisotropic Gaussian aligned with the spherical coordinate axes, that is a product of one-dimensional Gaussians in $v_r$, $v_\theta$ and $v_\phi$. Since the ellipsoid is degenerate in the tangential plane ($\sigma_\theta = \sigma_\phi \equiv \sigma_t$), its covariance can be written as an isotropic part plus a radial excess,
\begin{flalign}
    \mathbf C_{v}\bigl(r_i(s)\bigr) &= \sigma_t^2\,\mathbf I_3 + \bigl(\sigma_r^2 - \sigma_t^2\bigr)\,\hat{\mathbf r}_i \hat{\mathbf r}_i^{\rm T} \ ,
    \label{eq:cv}
\end{flalign}
where  $\sigma_t^2 = \left(1-\beta\right)\sigma_r^2$, with $\sigma_r^2 = \sigma_r^2(r_i(s))$ and $\beta = \beta(r_i(s))$ from equations~(\ref{eq: jeans}) and~(\ref{eq: anisotropy}). This is the diagonal covariance ${\rm diag}(\sigma_r^2,\sigma_t^2,\sigma_t^2)$ of the spherical frame, written without reference to $\hat{\boldsymbol\theta}$ and $\hat{\boldsymbol\phi}$. The variance along any unit direction $\hat{\mathbf e}$ is $\hat{\mathbf e}^{\rm T}\mathbf C_v\,\hat{\mathbf e} = \sigma_t^2 + (\sigma_r^2-\sigma_t^2)\,(\hat{\mathbf e}\cdot\hat{\mathbf r}_i)^2$, which returns $\sigma_r^2$ along $\hat{\mathbf r}_i$ and $\sigma_t^2$ perpendicular to it. The covariance therefore requires only $\hat{\mathbf r}_i$, with no rotation between the spherical and equatorial frames.

The velocity distribution of equation~(\ref{eq:cv}) has zero mean: the Jeans equation~(\ref{eq: jeans}) assumes no streaming, so in the cluster rest frame $\langle\mathbf v\rangle = 0$ everywhere, and every mean stellar motion comes from the bulk translation introduced next. Internal rotation is therefore excluded by construction. The elements of $\mathbf C_v$ are pre-evaluated by solving equation~(\ref{eq: jeans}) on a radial grid for the given mass and anisotropy profiles, before the likelihood loops over stars. The expression is fully three-dimensional. The velocity-space \mpo\ likelihood projects the velocity ellipsoid at this point on to a single plane of the sky shared by all stars (Appendix~\ref{app:vspace}). We instead project it on to each star's own sky-tangent plane, in the transformation to proper motion space below.

\subsubsection*{Transformation to proper motion space}

Given the depth $s$, two maps take the star's velocity to a proper motion: a Galilean boost to the heliocentric frame, and projection on to the sky-tangent plane with a $1/(\kappa s)$ scaling. Here $\kappa = 4.7404\,\mathrm{km\,s^{-1}}\,(\mathrm{mas\,yr^{-1}\,kpc})^{-1}$ converts a proper motion at distance $s$ into a transverse velocity, so the same velocity yields a different proper motion at different depths. Both maps are linear, so the proper motion distribution is also Gaussian.

First, we apply the Galilean boost. The cluster centre of mass moves with
\begin{equation}
    \mathbf V_0 = V_{\rm LOS}\,\hat{\mathbf n}_0 + \kappa D\bigl[\mu_{\alpha*,0}\,\hat{\mathbf e}_{\alpha}(\hat{\mathbf n}_0) + \mu_{\delta,0}\,\hat{\mathbf e}_{\delta}(\hat{\mathbf n}_0)\bigr],
    \label{eq:v0}
\end{equation}
assembled from the systemic line-of-sight velocity $V_{\rm LOS} = 18.51\,\mathrm{km\,s^{-1}}$ (held fixed at the \citealt{vitralStellarGraveyardsClustering2022} value) and the sampled bulk proper motion $(\mu_{\alpha*,0},\mu_{\delta,0})$ at the cluster centre. A star's heliocentric velocity is then $\mathbf v = \mathbf V_0 + \mathbf u$, with $\mathbf u \sim \mathcal{N}_3(\mathbf 0,\mathbf C_v)$, where $\mathcal{N}_\mathrm{D}(\mathbf x,\mathbf C)$ is the D-dimensional normal distribution of mean $\bf x$ and covariance $\mathbf C$. The boost shifts the mean and leaves the covariance untouched.

Second, we map into observable coordinates. A star at depth $s$ has proper motion equal to its transverse velocity divided by $\kappa s$, so with the Gaia sky-tangent basis $(\hat{\mathbf e}_{\alpha}(\hat{\mathbf n}_i),\hat{\mathbf e}_{\delta}(\hat{\mathbf n}_i))$ stacked into the $2\times3$ matrix $\mathbf P_i = (\hat{\mathbf e}_{\alpha},\hat{\mathbf e}_{\delta})^{\rm T}$, the observable is $\boldsymbol{\mu} = \mathbf P_i\mathbf v/(\kappa s)$. This map acts on the mean and the covariance simultaneously,
\begin{equation}
    \bar{\boldsymbol{\mu}}(s) = \frac{\mathbf P_i \mathbf V_0}{\kappa\,s}, \qquad
    \mathbf C_{\mu}(s) = \frac{\mathbf P_i\,\mathbf C_{v}\,\mathbf P_i^{\rm T}}{(\kappa\,s)^2}.
    \label{eq:pm_mean}
\end{equation}
Because $(\hat{\mathbf e}_{\alpha},\hat{\mathbf e}_{\delta},\hat{\mathbf n}_i)$ is orthonormal, $\mathbf P_i\mathbf I_3\mathbf P_i^{\rm T} = \mathbf I_2$ and $\mathbf P_i\hat{\mathbf r}_i\hat{\mathbf r}_i^{\rm T}\mathbf P_i^{\rm T} = \mathbf w_i\mathbf w_i^{\rm T}$, so equation~(\ref{eq:pm_mean}) reduces to
\begin{equation}
    \mathbf C_{\mu}(s) = \frac{1}{(\kappa s)^2}\Bigl[\sigma_t^2\,\mathbf I_2 + \bigl(\sigma_r^2-\sigma_t^2\bigr)\,\mathbf w_i \mathbf w_i^{\rm T}\Bigr], \qquad
    \mathbf w_i = \begin{pmatrix} \hat{\mathbf r}_i\cdot\hat{\mathbf e}_{\alpha} \\[2pt] \hat{\mathbf r}_i\cdot\hat{\mathbf e}_{\delta}\end{pmatrix},
    \label{eq:cmu}
\end{equation}
where, for a star at $(\alpha,\delta)$, $\hat{\mathbf e}_{\alpha} = (-\sin\alpha,\,\cos\alpha,\,0)$ and $\hat{\mathbf e}_{\delta} = (-\sin\delta\cos\alpha,\,-\sin\delta\sin\alpha,\,\cos\delta)$. The isotropic part of the ellipsoid survives projection unchanged, while the radial excess is foreshortened by $|\mathbf w_i|^2 = 1 - (\hat{\mathbf r}_i\cdot\hat{\mathbf n}_i)^2$, the square of the fraction of $\hat{\mathbf r}_i$ lying in the plane of the sky. The unobserved third component is the line-of-sight velocity, which proper motions alone do not constrain.

Finally, the per-star measurement covariance $\boldsymbol{\Sigma}_{{\rm Gaia},i}$, including its correlation term, is independent of the internal motion, so covariances add:
\begin{equation}
    \mathbf C_i(s) = \mathbf C_{\mu}(s) + \boldsymbol{\Sigma}_{{\rm Gaia},i} \ ,
    \label{eq:ctot}
\end{equation}
and at fixed depth the observable proper motion is exactly Gaussian:
\begin{flalign}
    p(\boldsymbol{\mu}_i \,|\, s) &= \mathcal{N}_2(\bar{\boldsymbol{\mu}}(s), \mathbf C_i(s)) \nonumber \\
    &= \frac{1}{2\pi\sqrt{\mathrm{det}\left[\mathbf C_i(s)\right]}}\,
    \exp\Bigl[-\frac{1}{2}\left(\boldsymbol{\mu}_i-\bar{\boldsymbol{\mu}}(s)\right)^\mathrm{T} \nonumber \\
    &\qquad\qquad \times \mathbf C_i^{-1}(s)\left(\boldsymbol{\mu}_i-\bar{\boldsymbol{\mu}}(s)\right)\Bigr] \ .
\end{flalign}

The same per-star projection of the velocity ellipsoid onto the sky, followed by convolution with the astrometric covariance, underlies the Jeans analysis of Galactic RR Lyrae by \citet{weggGravitationalForceField2019}, there built from an explicit rotation between frames and evaluated once per star at its own photometric distance, which is possible because RR Lyrae have precise distances. We instead must marginalise over distance, as the \emph{Gaia} parallax cannot localise a star within the cluster, with the $16\,\mu$as line-of-sight depth of NGC~6397 an order of magnitude below the per-star parallax uncertainty.

\subsubsection*{Line-of-sight integration}

At fixed $\hat{\mathbf n}_i$ the prior on the depth is the tracer column, $p(s\,|\,\hat{\mathbf n}_i) \propto s^2\,\nu(r_i(s))$, formed from the heliocentric volume element and the deprojected tracer density. The tracer density $\nu(r)$ is obtained by deprojecting the S\'{e}rsic surface density profile using the polynomial approximations of \citet{vitralDoesNGC63972021}. The normalising column integral for angular distance $\theta_i$ and free parameters $\boldsymbol{\Theta}$ is

\begin{equation}
    W(\theta_i\,|\,\boldsymbol{\Theta}) = \int_{s_{\rm min,i}}^{s_{\rm max,i}}\! s^2\,\nu\bigl(r_i(s)\,|\,\boldsymbol{{\Theta}}\bigr)\,{\rm d}s\ ,
    \label{eq:column}
\end{equation}
which makes $p(s\,|\,\hat{\mathbf n}_i)$ a proper conditional density and is what removes the catalogue's angular selection from the inference; it is the PM-space analogue of the $\Sigma(R)$ normalisation in the velocity-space formulation (Appendix~\ref{app:vspace}). The integration interval is set by intersecting the line of sight with the numerical integration boundary of the dynamical model, of radius
$r_{\rm max}=10\,$kpc, about two hundred times the Jacobi radius. Since $r_{\rm max}>D$, the limits are $s_{\rm min,i}=0$ and
$s_{\rm max,i}\simeq D+r_{\rm max}$ for the small angular separations
considered here. 

The cluster proper motion density $p_{\rm GC}$ is then the Gaussian with mean $\bar{\boldsymbol\mu}(s)$ and covariance $\mathbf C_i(s)$, averaged along the line of sight over this depth prior,
\begin{flalign}
    p_{\rm GC}(\boldsymbol{\mu}_i \,|\, \hat{\mathbf n}_i;\,\boldsymbol{\Theta})
    = & \frac{1}{W(\theta_i\,|\,\boldsymbol{\Theta})}  \nonumber \\
    & \times \int_{s_{\rm min,i}}^{s_{\rm max,i}}\!\!\!
    s^2\,\nu\bigl(r_i(s)\bigr) 
    \mathcal{N}_2\!\bigl(\boldsymbol{\mu}_i;\,\bar{\boldsymbol{\mu}}(s),\mathbf C_i(s)\bigr)\,{\rm d}s.
    \label{eq:pm_forward_obs}
\end{flalign}
The Gaia covariance enters inside the integrand, through equation~(\ref{eq:ctot}), rather than as a convolution applied once at a single distance. 

The tracer weight is strongly concentrated around the
point of closest approach, $s=D\cos\theta_i$, and is negligible near the distant limits. We resolve this region using a 96-node sinh-stretched Gauss--Legendre quadrature, with the stretch scale set by the line-of-sight impact parameter of the star; the Jeans integral for $\sigma_r^2(r)$ uses a 96-node Gauss--Legendre rule. The cluster distance is sampled through its distance modulus $\mu_0$ (Table~\ref{tab:model_params}), so the heliocentric geometry of equation~(\ref{eq:xs}) propagates the distance uncertainty into the posterior.

Equation~(\ref{eq:pm_mean}) contains two geometric effects, drawn in Fig.~\ref{fig:pmforward_geometry}, that differ in size by a factor of several. The \emph{perspective effect} follows from the rotation of the tangent basis across the field: to first order at $s=D$ a star at angular separation $\theta$ acquires a spurious radial plane-of-sky (POS) velocity $V_{\rm POSr} = - V_{\rm LOS}\,\sin\theta$, with $V_{\rm POSt}=0$~\citep{vanderMarel+02,vandeVen+06}. For NGC~6397 this reaches $0.032\,\mathrm{mas\,yr^{-1}}$ at $\theta = 70\,$arcmin, some $7$ per cent of the central proper motion dispersion. 

The \emph{single-distance projection effect} follows instead from the $1/(\kappa s)$ factor in equation~(\ref{eq:pm_mean}). Assigning every star the cluster distance when its true depth differs by $\Delta s$ introduces a spurious proper motion scatter of order $\mu_{\rm bulk}\,\Delta s/D$, with $\mu_{\rm bulk}\simeq17.9\,\mathrm{mas\,yr^{-1}}$ the magnitude of the bulk proper motion. At $40\,$arcmin, where the tracer column has an rms depth of $20\,$pc (Section~\ref{ssec:pmforward_needed}), this is $1.7\,\mathrm{km\,s^{-1}}$, comparable to the measured dispersion of $\simeq2.3\,\mathrm{km\,s^{-1}}$ and about eight times the perspective term at the same radius. 

The forward model includes both effects, so neither is subtracted from the data, which for the single-distance effect would require each star's unknown depth. Because the mean proper motion varies as $1/s$ along each line of sight, the depth integral of equation~(\ref{eq:pm_forward_obs}) predicts the resulting spread of proper motions along the bulk-motion direction. This spread scales with the cluster's line-of-sight depth relative to its distance, so it is largest for the nearest and most extended clusters, which Section~\ref{ssec:pmforward_needed} turns into a ranking of the Galactic globular clusters. The velocity-space \mpo\ likelihood instead subtracts the predicted radial perspective contribution from $V_{\rm POSr}$ before comparison with the Jeans prediction \citep[the treatments of][are equivalent for this term]{vanderMarel+02,vandeVen+06}. It has no counterpart to the depth integral, so it attributes the single-distance spread to the internal dispersion, biasing the inference. We use the perspective subtraction only to study the bias in our simulations (Section~\ref{ssec:sim_projection}).

\subsection{Field contamination}
\label{sssec:field}

The observed sample may contain field star interlopers. We therefore model the per-star raw proper motion probability as a mixture of a cluster component and a field component:
\begin{equation}
    p(\boldsymbol{\mu}\,|\,\hat{\mathbf n};\,\boldsymbol{\Theta}) = \bigl[1 - f_{\rm field}(\hat{\mathbf n})\bigr]\,p_{\rm GC}(\boldsymbol{\mu}\,|\,\hat{\mathbf n};\,\boldsymbol{\Theta}) + f_{\rm field}(\hat{\mathbf n})\,p_{\rm FS}(\boldsymbol{\mu}) \ ,
    \label{eq:mixture}
\end{equation}
where $f_{\rm field}(\hat{\mathbf n}) = \Sigma_{\rm FS}/[\Sigma_{\rm GC}(R(\hat{\mathbf n})) + \Sigma_{\rm FS}]$ is the local field star fraction at the observed sky position, set by the ratio of a spatially uniform field surface density to the total, with $R(\hat{\mathbf n}) = D\sin\theta$ (the field fraction itself is independent of $D$, which cancels in the ratio). We sample the ratio of field to cluster stars in the aperture, $\log_{10}(N_{\rm FS}/N_{\rm GC})$ (Table~\ref{tab:model_params}). The field surface density $\Sigma_{\rm FS}$ is then $N_{\rm FS}$ spread uniformly over the aperture, with $N_{\rm GC}$ the number of cluster stars the S\'{e}rsic profile places there. The field star proper motion distribution $p_{\rm FS}(\boldsymbol{\mu})$ is modelled as a Pearson~VII distribution in proper motion, which captures the heavy tails of the Galactic field PM distribution better than a Gaussian \citep{vitralDoesNGC63972021,Vitral21}. Its shape is fixed at the V+22 field-population fit, with centre $(-1.36,\,-4.98)\,\mathrm{mas\,yr^{-1}}$, scale $6.2\,\mathrm{mas\,yr^{-1}}$ and logarithmic slope $-6.16$. We convolve it per star with the proper motion measurement uncertainty. Field stars that pass the membership cut need not share the proper motion distribution of the full field population, so the inferred contamination level is conditional on this approximation.

\subsection{Mass and velocity anisotropy profiles}
\label{sssec: massbeta}

The mass profile is modelled as a composite of multiple components. The most important for this analysis are the main-sequence stars and the possible DM halo. NGC~6397 is unlikely to harbour an intermediate-mass black hole (IMBH), but a central cluster of unresolved compact objects \citep[CUO;][]{vitralDoesNGC63972021}, formed mainly of white dwarfs, has been suggested both theoretically and observationally \citep{Kremer+21,vitralStellarGraveyardsClustering2022}. Following the V+22 preferred model, we include a central CUO component with free mass and scale radius, and no IMBH component (the sensitivity of the results to CUO modelling is quantified in Section~\ref{sssec:prior_sensitivity}). The total mass is therefore

\begin{equation}
    M_{\mathrm{tot}} = M_* + M_{\mathrm{DM}} + M_{\mathrm{CUO}} \ .
    \label{eq:mtot}
\end{equation}
For the DM component we test density profiles motivated by simulations of tidally stripped haloes \citep[e.g.][]{mashchenkoGlobularClustersDark2005}, including the GPU $N$-body models of GC mini-haloes of \citet{vitralPropertiesGlobularClusters2022a}. Cosmological $N$-body simulations show that DM haloes in isolation are well described by the NFW profile \citep*{navarroStructureDarkMatter1996}, but hypothetical GC haloes would have been subjected to repeated tidal stripping by the host galaxy. \citet{kazantzidisDensityProfilesCold2004} showed that haloes undergoing repeated tidal encounters develop the `Kazantzidis' profile,

\begin{flalign}
         \rho_{\rm DM}^{\rm Kaz}(r) &= \rho_0\,\frac{a}{r}\,\exp\left(-\frac{r}{a}\right) \ , \\
         M_{\rm DM}^{\rm Kaz}(r) &= M_\infty \,\left[1-\left(1+\frac{r}{a}\right)\exp\left(-\frac{r}{a}\right)\right] \ , \label{eq:kaz}
\end{flalign}
where $\rho_0$ is a density normalisation, $M_\infty = 4\pi\rho_0 a^3$, and $a$ is the radius where ${\rm d}\ln\rho/{\rm d}\ln r=-2$.
 The Kazantzidis model retains the $r^{-1}$ inner cusp of NFW but has a steeper exponential outer decline.

However, DM haloes may also develop cores through processes such as repeated supernova feedback \citep[e.g.][]{pontzenGovernato2012}. We therefore also test a cored variant, the exponential profile:
\begin{flalign}
         \rho_{\rm DM}^{\rm exp}(r) &= \rho_0 \,\exp\left(-\frac{2r}{a}\right) \ , \\
         M_{\rm DM}^{\rm exp}(r) &=
        M_\infty \,\left[1-\left(1+\frac{2r}{a}+2\,\frac{r^2}{a^2}\right) \exp\left(-\frac{2r}{a}\right)\right] , \label{eq:expo}
\end{flalign}
where $M_\infty = \pi\,\rho_0 a^3$ and $a$ is again the radius of logarithmic slope $-2$.
 The exponential model replaces the central cusp with a flat core.
We also consider a similar model to that of \cite{kazantzidisDensityProfilesCold2004}, but with a free inner slope:
\begin{flalign}
    \rho_\mathrm{DM}^\mathrm{gKaz}(r) &
    \,= \rho_0\,
    \left(\frac{r}{a}\right)^{-\gamma}\,\exp\left[-(2-\gamma)\,\left(\frac{r}{a}\right)\right]
     \\
    M_\mathrm{DM}^\mathrm{gKaz}(r) & 
    \,=M_\infty
    \,P\left[3-\gamma,(2-\gamma)\frac{r}{a}\right]
\end{flalign}
where 
$P$ is the regularised lower incomplete gamma function, $M_\infty = 4\pi\,\Gamma(3-\gamma)\,(2-\gamma)^{\gamma-3}\,\rho_0\,a^3$, and $a$ is, once more, the radius of logarithmic slope equal to $-2$.
 This is the profile $\rho_{\rm DM}(r)\propto r^{-\gamma}\exp(-r/a_{\rm K})$ fitted to the stripped GC mini-haloes of \citet{vitralPropertiesGlobularClusters2022a}, written in terms of $a=(2-\gamma)\,a_{\rm K}$. Setting $\gamma=1$ gives the Kazantzidis profile and $\gamma=0$ the exponential profile. 
 
In addition, we consider a non-parametric spherical model in which the enclosed dark mass is a piecewise power law (PPL) in radius (hereafter, shell-PPL), analogous to the piecewise power-law DM density of the non-parametric Jeans code {\tt GravSphere} \citep[][see also \citealt{martinSymbolicallyRegressingDark2026,martinConstrainingDarkMatter2026} for a more general non-parametric halo-fitting method using symbolic regression]{readSteger2017}. Shell edges are fixed at the angular radii $\theta_k \in \{5, 11, 20, 30, 40, 50, 60, 70, 80\}$\,arcmin and converted to three-dimensional radii $r_k$ at the sampled distance. Every edge up to and including the first one beyond $\theta_{\rm max}$ carries one free mass $m_k$, so a fit has three free masses at $\theta_{\rm max}=11\,$arcmin (edges at 5, 11 and 20\,arcmin) and nine at $\theta_{\rm max}=70\,$arcmin. The enclosed dark mass at the edges is cumulative, $M_k = \sum_{j\le k} m_j$, and is interpolated between edges as
\begin{equation}
\begin{aligned}
    M_{\rm DM}(r) &= M_k \left(\frac{r}{r_k}\right)^{\alpha_k},
    & r_k &\le r < r_{k+1}, \\
    \alpha_k &= \frac{\ln (M_{k+1}/M_k)}{\ln (r_{k+1}/r_k)} \ ,
\end{aligned}
    \label{eq:ppl}
\end{equation}
with constant density inside the innermost edge, $M_{\rm DM}(r) = M_1\,(r/r_1)^3$ for $r < r_1$, and, beyond the outermost edge, an exponential density tail whose scale length equals the outermost edge radius, so that the total mass converges. The enclosed mass is continuous by construction, but its logarithmic slope changes at each edge, so the implied density is discontinuous there.  The shell-PPL model is used primarily as a diagnostic of where the equilibrium model places any additional mass, rather than as a physical halo model.

We parameterise each DM profile by two parameters in the inference: the scale radius $a$ and the DM normalisation $\zeta_{\rm DM}$ at the fiducial three-dimensional radius $R_{\rm fid}=0.01772\,{\rm kpc}$. At the adopted distance, $R_{\rm fid}$ equals the projected radius at which the PM dispersion is at its minimum, $\simeq 24.5\,\mathrm{arcmin}\simeq 5\,R_{\rm e}$ (Fig.~\ref{fig:sky}). The normalisation $\zeta_{\rm DM}$ measures where $M_{\rm tot}(R_{\rm fid})$ lies, in $\log M$, between the mass of the stars and CUO alone and a ceiling $M_{\rm max}=10^{5.5}\,\msun$:

\begin{equation}
 \zeta_{\rm DM} = 
\left.
\frac{\log\left\{M_\mathrm{tot}(r)/\left[M_\star(r)+M_\mathrm{CUO}\right]\right\}}{\log\left\{M_\mathrm{max}(r)/\left[M_\star(r)+M_\mathrm{CUO}\right]\right\}}\right|_{r=R_\mathrm{fid}} ,
    \label{eq:qdm}
\end{equation}
so $\zeta_{\rm DM}=0$ corresponds to no DM and $\zeta_{\rm DM}=1$ to the ceiling. We report results as the enclosed dark mass $M_{\rm DM}(R_{\rm fid}) = M_{\rm tot}(R_{\rm fid}) - M_\star(R_\mathrm{fid}) - M_\mathrm{CUO}$, evaluated per posterior sample.

We also adopt a simple parameterised form for the stellar velocity anisotropy. While many studies assume isotropic velocities, core-collapsed systems typically exhibit radial anisotropy in their outer regions. We employ a generalised Osipkov--Merritt model \citep{Osipkov79,Merritt85,mamonDarkMatterDistribution2005} for the velocity anisotropy profile of the stars:
\begin{equation} \label{eq: gOM}
    \beta_{\mathrm{gOM}}(r) = \beta_{0} + \left(\beta_{\infty} - \beta_{0}\right) \, \displaystyle{\frac{r^2}{r^2 + r_{\beta}^2}} \ ,
\end{equation}
where $r_{\beta}$ represents the velocity anisotropy radius. We fix $\beta_0=0$. Following \citet{vitralDoesNGC63972021} and V+22, we set the 3D anisotropy radius $r_\beta$ equal to the projected S\'{e}rsic effective radius of the stellar tracer, converted to physical units.

\subsection{Posterior sampling and model comparison}
\label{sssec:mcmc}

The posterior distribution of the parameters given the observed sky directions and raw proper motions of the stars selected within the angular aperture $\theta_{\rm max}$ is
\begin{equation}
    p(\boldsymbol{\Theta}\,|\,\{\hat{\mathbf n}_i,\boldsymbol{\mu}_i\},\theta_{\rm max}) = \frac{\mathcal{L}(\boldsymbol{\Theta})\;\pi(\boldsymbol{\Theta})}{\mathcal{Z}} \ ,
    \label{eq:posterior}
\end{equation}
with $\mathcal{L}$ the likelihood of equation~(\ref{eq:likelihood}), $\pi$ the prior, and the normalising constant
\begin{equation}
    \mathcal{Z} = \int \mathcal{L}(\boldsymbol\Theta)\,\pi(\boldsymbol\Theta)\,{\rm d}\boldsymbol\Theta
    \label{eq:evidence}
\end{equation}
the Bayesian evidence, the probability of the data under the model as a whole, marginalised over its parameters. 

We sample the posterior (equation~\ref{eq:posterior}) at each $\theta_{\rm max}$ aperture and for each model family with the No-U-Turn sampler \citep[NUTS;][]{hoffmanNoUTurnSampler2014} as implemented in \texttt{NumPyro} \citep{phanComposableEffectsFlexible2019}, using the exact gradients of MPjax, our differentiable JAX implementation of the \mpo\ likelihood. For each run we draw four chains of 500 warm-up and 500 posterior samples. We assess convergence with the rank-normalised split-$\hat R$ and bulk effective sample size, computed on the samples used in the reported evidence estimates: $\hat R$ is typically below 1.01 (maximum 1.03) and the bulk effective sample size typically above 400 (minimum 110). One of the four chains is dropped from two shell-PPL runs ($\theta_{\rm max}=11$ and $50\,$arcmin) as poorly converged; every other run uses all four. The inference is tested end to end on equilibrium mock catalogues with an injected halo, which it recovers across four independent realisations (Appendix~\ref{appendix:singledist}).

The Bayesian evidence is obtained using the learned harmonic-mean estimator implemented in the \texttt{HARMONIC} package \citep{mcewenMachineLearningAssisted2021,polanskaLearnedHarmonicMean2025}. Models are then compared at each $\theta_{\rm max}$ aperture by the Bayes factor
\begin{equation}
    B = \frac{\mathcal{Z}_{\rm DM}}{\mathcal{Z}_{\rm no\,DM}} \ ,
    \label{eq:bayesfactor}
\end{equation}
which we report as $\log_{10}B$. For the parametric halo models we adopt the scale of \citet{kassRaftery1995} to interpret the Bayes factors, on which $B=3$, 20 and 150 ($\log_{10}B=0.48$, $1.30$ and $2.18$) are the boundaries for ``positive'', ``strong'' and ``very strong'' evidence.

\subsection{Priors}
\label{sssec: surfdens}

All model parameters and their priors are summarised in Table~\ref{tab:model_params}. We model the tracer surface density $\Sigma(R)$ as a S\'{e}rsic profile, which describes the cuspy, core-collapsed centre of NGC~6397 better than cored profiles such as Plummer models \citep{vitralDoesNGC63972021}. Its deprojection $\nu(r)$ weights the line-of-sight integral (equation~\ref{eq:column}), and its amplitude sets the field fraction in the mixture (equation~\ref{eq:mixture}). The effective radius and S\'{e}rsic index have Gaussian priors from the V+22 surface-density fit. This avoids modelling the spatial incompleteness of the kinematic sample, while still allowing the kinematic data to refine both parameters. All other parameters have flat priors except the distance modulus, which has a Gaussian prior. The parameters shared by the DM and no-DM models have identical priors.

\begin{table*}
\centering
\caption{\mpo\ model parameters and their priors: $\mathcal{U}(a,b)$ is uniform on $[a,b]$ and $\mathcal{N}(\mu,\sigma)$ is normal with mean $\mu$ and standard deviation $\sigma$. The Kazantzidis and exponential profiles share the DM priors, gKaz adds the free inner slope $\gamma$, and shell-PPL replaces $( \zeta_{\rm DM}, a)$ with its per-shell masses. The central CUO mass and radius are free in the fiducial runs and set to zero in the alternative $M_{\rm CUO}=0$ comparison. The cluster centre and systemic line-of-sight velocity are held fixed at $(\alpha_0, \delta_0)$ from Table~\ref{tab:properties} and $V_{\rm LOS} = 18.51\,$km\,s$^{-1}$.}
\label{tab:model_params}
\renewcommand{\arraystretch}{1.3}
\footnotesize
\setlength{\tabcolsep}{4pt}
\begin{tabular}{llll}
\toprule
Parameter & Units & Description & Prior \\
\midrule
\multicolumn{4}{l}{\textit{Stellar component (S\'{e}rsic)}} \\
$\log_{10}(R_{\rm e}/{\rm arcmin})$ & dex & Effective radius  & $\mathcal{N}(0.644,\, 0.043)$ \\
$n$ & --- & S\'{e}rsic index & $\mathcal{N}(3.313,\, 0.398)$ \\
$\log_{10}(M_\star/\msun)$ & dex & Total stellar mass & $\mathcal{U}(4.85,\, 5.15)$ \\
\midrule
\multicolumn{4}{l}{\textit{CUO component (Plummer)}} \\
$\log_{10}(r_{\rm CUO}/{\rm arcmin})$ & dex & Plummer scale radius ($r_{\rm CUO} < 0.1\,$pc) & $\mathcal{U}(-3,\, -0.858)$ \\
$\log_{10}(M_{\rm CUO}/\msun)$ & dex & Mass of dark subcluster & $\mathcal{U}(1,\, 5)$ \\
\midrule
\multicolumn{4}{l}{\textit{Velocity anisotropy (gOM)}} \\
$\beta_{\rm sym,\infty}$ & --- & Outer anisotropy & $\mathcal{U}(-1.99,\, 1.99)$ \\
\midrule
\multicolumn{4}{l}{\textit{Distance}} \\
$\mu_0$ & mag & Distance modulus ($D = 2.488\pm0.019\,$kpc) & $\mathcal{N}(11.979,\, 0.017)$ \\
\midrule
\multicolumn{4}{l}{\textit{Bulk motion}} \\
$\mu_{\alpha*,0}$ & mas\,yr$^{-1}$ & Bulk proper motion in RA & $\mathcal{U}(3.151,\, 3.351)$ \\
$\mu_{\delta,0}$ & mas\,yr$^{-1}$ & Bulk proper motion in Dec & $\mathcal{U}(-17.749,\, -17.549)$ \\
\midrule
\multicolumn{4}{l}{\textit{Interlopers}} \\
$\log_{10}(N_{\rm FS}/N_{\rm GC})$ & dex & Field-to-cluster star ratio & $\mathcal{U}(-5,\, -2)$ \\
\midrule
\multicolumn{4}{l}{\textit{DM halo (absent in the no-DM model)}} \\
$\zeta_{\rm DM}$ & --- & DM normalisation at $R_{\rm fid}\simeq5\,R_{\rm e}$ (equation~\ref{eq:qdm}) & $\mathcal{U}(0,\,1)$ \\
 $\log_{10}(a/{\rm kpc})$ & dex & DM halo radius of slope $-2$ & $\mathcal{U}(-2,\, -0.30)$ \\
$\gamma$ (gKaz only) & --- & Inner density slope & $\mathcal{U}(0,\, 1.8)$ \\
$\log_{10}(m_k/\msun)$ (shell-PPL only) & dex & Per-shell DM mass, one per shell (equation~\ref{eq:ppl}) & $\mathcal{U}(0,\, 7)$ \\
\bottomrule
\end{tabular}

\vspace{1ex}
\raggedright
\end{table*}

The symmetrised anisotropy is defined as
\begin{equation}
    \beta_{\rm sym} = 2\,\frac{\sigma_r^2-\sigma_\theta^2}{\sigma_r^2+\sigma_\theta^2} = \frac{\beta}{1-\beta/2} \ ,
    \label{eq:betasym}
\end{equation}
(which tends to $\beta$ for $|\beta| \ll 1$); we adopt a flat prior on $(-1.99,\,1.99)$ for its asymptotic value $\beta_{\rm sym,\infty}$. The field contamination level $\log_{10}(N_{\rm FS}/N_{\rm GC})$, which enters the likelihood through the mixture model (equation~\ref{eq:mixture}), has a flat prior between $-5$ and $-2$. In some runs the posterior reaches the lower bound, as the data are consistent with no field stars, so we quote only upper limits. The lower bound corresponds to fewer than $0.15$ expected field stars in the full sample, so its exact value does not affect the inference.

The remaining priors are specific to the DM models. The DM normalisation $\zeta_{\rm DM}$ (equation~\ref{eq:qdm}) has a flat prior on $[0,1]$, uniform in $\log_{10}M_{\rm tot}(R_{\rm fid})$, which allows dark masses from zero up to $\simeq2.5$ times the mass of the stars and CUO. The likelihood of each DM model becomes negligible at enclosed masses well below this upper limit, so the limit affects the evidence only through the prior width. Changing it from its fiducial value $M_{\rm max}=10^{5.5}\,\msun$ to $M_{\rm max}'$ shifts the Bayes factor by
\begin{equation}
\Delta\log_{10}B=-\log_{10}\!\left\{\frac{\log_{10}\left\{M_{\rm max}'/\left[M_\star(R_\mathrm{fid})+M_\mathrm{CUO}\right]\right\}}{\log_{10}\left\{M_{\rm max}/\left[M_\star(R_\mathrm{fid})+M_\mathrm{CUO}\right]\right\}}\right\}.
\label{eq:ceiling}
\end{equation}
Section~\ref{sssec:prior_sensitivity} shows how the choice of this upper limit affects the Bayes factors. The per-shell masses of the shell-PPL model have no comparable physical motivation, so each shell instead gets an independent, wide log-uniform prior, $\log_{10}(m_k/\msun)\sim\mathrm{Uniform}(0,7)$. These priors incur a large Occam penalty, which favours the no-DM and parametric models in any comparison against shell-PPL (Section~\ref{sssec:prior_sensitivity}).

The scale radius has a flat prior on $\log_{10}(a/{\rm kpc})$ over $a=0.01$--$0.5\,$kpc. The lower bound keeps the halo separate from the CUO, whose Plummer scale is below $0.1\,$pc. The upper bound, roughly ten Jacobi radii, marks where a halo stops being testable. For $a$ much larger than the extent of the data the halo density varies little across the sample (it is nearly uniform for the exponential profile, less so for Kazantzidis), so a wider prior would inflate the dark-model evidence without the data favouring a halo. The profiles are untruncated, so a halo with $a=0.5\,$kpc and $M_{\rm DM}(R_{\rm fid})\simeq10^{4}\,\msun$ would contain $10^{7}$--$10^{8}\,\msun$ in total, far more than the cluster could bind. We therefore quote only the enclosed dark mass at $R_{\rm fid}$, not the total mass of the fitted profile.

\subsection{Jacobi radius and choice of $\theta_{\rm max}$}
\label{sssec:thetamax}

Stars that have been tidally stripped are no longer in dynamical equilibrium and may bias the inference. Following \citet{boldriniAbsenceObviousTidal2021}, we estimate the circular-orbit Jacobi radius of NGC~6397 as \citep{Binney2008,bertinConstructionNonsphericalModels2008}
\begin{equation}
    r_{\rm J} = R_{\rm orb} \left(\frac{M_{\rm GC}}{\eta\,M_{\rm MW}(R_{\rm orb})}\right)^{1/3} , \qquad \eta = 3 - \frac{{\rm d}\ln M_{\rm MW}}{{\rm d}\ln R}\bigg|_{R_{\rm orb}} \ ,
    \label{eq:tidal_radius}
\end{equation}
where $R_{\rm orb}$ is the orbital radius, $M_{\rm GC}$ the cluster mass, $M_{\rm MW}(R_{\rm orb})$ the Milky Way mass enclosed within $R_{\rm orb}$ and $\eta$ depends on the local logarithmic slope of the Galactic mass profile. For the axisymmetric potentials we define $M_{\rm MW}(R)\equiv-R^2a_R(R,0)/G$, with $a_R$ the radial acceleration in the Galactic plane. With $M_{\rm GC}=1.13\times10^5\,\msun$ (V+22) and the \emph{Gaia} DR2 orbital radius $R_{\rm orb}=5.91\,$kpc adopted by \citet{boldriniAbsenceObviousTidal2021}, this gives $r_{\rm J}=56\,$pc in the \citet{mcmillanMassDistributionGravitational2017} potential of our fiducial simulation and $61\,$pc in the \citet{widrowDynamicalBlueprintsGalactic2008}-based potential of \citet{boldriniAbsenceObviousTidal2021}, who quote $59.9\pm3.2\,$pc. The online version of the \citet{baumgardtCatalogueMassesStructural2018} catalogue gives $50\,$pc using the eccentric-orbit prescription of \citet{webbInfluenceOrbitalEccentricity2013}. This lower value arises mainly from the catalogue's smaller $N$-body cluster mass ($8.2\times10^{4}\,\msun$), not from the prescription. We therefore take $r_{\rm J}\simeq50$--$61\,$pc ($69$--$84\,$arcmin).

NGC~6397's orbit is eccentric, with pericentre $\approx2.6\,$kpc and apocentre $\approx6.3\,$kpc in both our fiducial simulation (Section~\ref{sec:simulations}) and the \emph{Gaia} EDR3 orbit of the online catalogue \citep{baumgardtMeanProperMotions2019,vasilievGaiaEDR3View2021}. The cluster is currently near apocentre. At pericentre its Jacobi radius is smaller by a factor of $\simeq1.6$ ($36\,$pc in the fiducial potential, or $\approx50\,$arcmin at the adopted distance), so stars beyond this radius can be stripped near each pericentric passage. The tidal boundary also depends on the stellar orbits: prograde orbits are stripped most easily, followed by radial and then retrograde orbits \citep{readTidalStrippingSatellites2006}. A DM halo would further change the tidal boundary through the cluster's total mass distribution, in a way that is hard to constrain \citep[but see][]{erraniAsymptoticTidalRemnants2021}. The upturn of the dispersion profile at $\approx25\,$arcmin lies well inside even the pericentric Jacobi radius, which motivates our search for a DM halo.

Given these uncertainties in the tidal boundary, we repeat the \mpo\ analysis in seven nested circular apertures containing all stars with $\theta_i\leq\theta_{\rm max}$, for $\theta_{\rm max}=11$, 20, 30, 40, 50, 60 and 70\,arcmin ($2.2$--$14.3\,R_{\rm e}$). The smallest, comparable to the $2\,R_{\rm e}$ aperture of V+22, restricts the data to the inner region dominated by stars, while the largest lies within the range of Jacobi radius estimates. How the evidence changes with $\theta_{\rm max}$ shows whether a preference for DM arises from the inner kinematics or from the outermost data, where tidal contamination may be significant. Because $\theta_{\rm max}$ is an angular cut, a smaller aperture lowers the fraction of tidally disturbed stars without removing them: stars at large cluster-centric radii remain in the sample when they lie in front of or behind the cluster. The tracer density falls steeply, however, so at $\theta_{\rm max}=11\,$arcmin the mean per-star probability of lying beyond $r_{\rm J}=50\,$pc is only $\simeq0.01$ per cent.

The Jeans solution also couples the dynamical pressure at radius $r$ to a
tracer- and anisotropy-weighted integral of the gravitational
acceleration at radii $r'\geq r$ 

\begin{flalign}
    \nu(r)\sigma_r^2(r) &\,= G\int_r^{r_\mathrm{max}} \!\!\!
    \mathrm{d}r' \nu(r') \frac{M(r')}{r'^2}\,\exp\left[2\int_r^{r'}\!\!\! \mathrm{d}r'' \frac{\beta(r'')}{r''}\right] 
    \label{nusigr2}\\
    & \,= \frac{G}{k(r)}\,\int_r^{r_\mathrm{max}}
    \mathrm{d}r' k(r')\,\nu(r') \frac{M(r')}{r'^2} \ ,
    \label{nusigr2bis}
\end{flalign}
where equations~(\ref{nusigr2}) and (\ref{nusigr2bis}) are from \cite{vanderMarel94} and \cite{mamonDarkMatterDistribution2005}, respectively, with $k(x)=1$ for isotropic models and simple analytical forms for $k(x)$ provided for popular models of $\beta(r)$ in \cite{mamonMAMPOSStModellingAnisotropy2013}. 
An inner aperture therefore retains some sensitivity to exterior mass,
although this sensitivity declines rapidly where $\nu(r')$ becomes
small. Compact and diffuse haloes remain distinguishable when they
produce different dispersion profiles across the observed radial
range, but can be partially degenerate when their kernel-weighted
acceleration profiles are similar.

\section{Simulations}
\label{sec:simulations}

\subsection{Numerical setup}
\label{ssec:sim_setup}

To test whether tides and the single-distance projection effect can produce the outer upturn of the proper motion dispersion profile without a DM halo, we run numerical simulations of a model GC designed to match NGC~6397's observed properties in a Milky Way potential. The simulations follow a single-mass, collisionless realisation of the cluster forward from its present-day state for $\simeq1.5\,$Gyr, so they do not test whether the cluster survives over a Hubble time (a question addressed by longer $N$-body models in the literature; \citealt{boldriniAbsenceObviousTidal2021,arnoldDirectNBodySimulations2025}).

We generate the initial conditions using \texttt{AGAMA} \citep{vasilievAGAMAActionbasedGalaxy2019}, initialising the cluster as a single-component S\'{e}rsic model (with no DM halo or CUO) with the median parameters of our $\theta_{\rm max}=11\,$arcmin no-DM posterior (Table~\ref{tab:sim_setup}), using $N\simeq10^5$ particles of $1\,\msun$. These parameters differ from the V+22 values in Table~\ref{tab:properties} by $\simeq7$ per cent in both radius and stellar mass. The distribution function is obtained by Eddington inversion in the self-consistent gravitational potential, and the particle speeds are drawn from $p(v|r)\propto v^2\,f(v^2/2+\Phi(r))$ \citep{Eddington1916}. The velocities are isotropic ($\beta = 0$), as both this paper's dynamical fits and V+22 find them consistent with isotropy.

\begin{table}
\centering
\caption{Adopted parameters of the fiducial $N$-body simulation. The cluster model and present day state are based on the medians of the $\theta_{\rm max}=11\,$arcmin no-DM posterior (except $v_{\rm los}$, which is fixed in our inference). Here $r_{\rm GC}$ is the Galactocentric distance and $v_r=\dot r_{\rm GC}$, while $z$, $v_z$ and $v_\phi$ are cylindrical components.}
\label{tab:sim_setup}
{\footnotesize
\begin{tabular}{ll}
\toprule
\multicolumn{2}{l}{\textit{Cluster model}} \\
S\'{e}rsic index $n$ & $3.38$ \\
Effective radius $R_{\rm e}$ & $3.29\,$pc \\
Stellar mass $M_\star$ & $1.047\times10^5\,\msun$ \\
Particles $N$ & $104\,688$ of $1\,\msun$ \\
Anisotropy $\beta$ & $0$ \\
\midrule
\multicolumn{2}{l}{\textit{Present-day state}} \\
$(\alpha,\delta)$ & $(265.1754,\,-53.6744)\,$deg \\
$D$ & $2.480\,$kpc \\
$(\mu_{\alpha*},\mu_\delta)$ & $(3.246,\,-17.641)\,$mas\,yr$^{-1}$ \\
$v_{\rm los}$ & $18.51\,$km\,s$^{-1}$ \\
$(r_{\rm GC},z)$ & $(6.016,\,-0.499)\,$kpc \\
$(v_r,v_z,v_\phi)$ & $(51.5,\,-129.4,\,107.6)\,$km\,s$^{-1}$ \\
\midrule
\multicolumn{2}{l}{\textit{Numerics}} \\
Softening $\epsilon$ & $0.02\,$pc \\
Tree opening angle & $0.7$ \\
Duration & $1.5\,$Gyr \\
\bottomrule
\end{tabular}
}
\end{table}

We evolve the cluster for $1.5\,$Gyr with the tree gravity solver of the \texttt{GIZMO} $N$-body code \citep[which is based on \texttt{GADGET};][]{hopkinsNewClassAccurate2015}, with a maximum timestep of $1\,$Myr, equal to the snapshot interval. The fiducial static Galactic field is the best-fitting axisymmetric model of \citeauthor{mcmillanMassDistributionGravitational2017} (\citeyear{mcmillanMassDistributionGravitational2017}, hereafter McMillan17), as implemented in AGAMA: its bulge, thin and thick stellar discs, HI and molecular-gas discs, and dark halo are tabulated in $\Phi(R,|z|)$ and interpolated in GIZMO, reproducing the AGAMA forces to better than $10^{-5}$ over the orbit ($R\geq0.5\,$kpc). For comparison we also evolve the cluster in the \citet{widrowDynamicalBlueprintsGalactic2008}-based Milky Way model of \citet[their table~1]{boldriniAbsenceObviousTidal2021}, tabulated in the same way. The softening criterion of \citet{boldriniAbsenceObviousTidal2021}, $\epsilon\sim R_{\rm e}/N^{1/3}$, gives $\epsilon\simeq0.07\,$pc for these initial conditions. We use $\epsilon=0.02\,$pc for both runs and repeat the fiducial run at $0.07\,$pc as a numerical check. We ignore dynamical friction. Integrating the orbit of NGC~6397 with \texttt{galpy}~\citep{bovyGalpyPythonLibrary2015}, including the Chandrasekhar friction force for the simulated cluster mass and half-mass radius, changes the pericentre and apocentre by less than $1\,$pc over $1.5\,$Gyr.

\begin{figure}
	\includegraphics[width=\hsize]{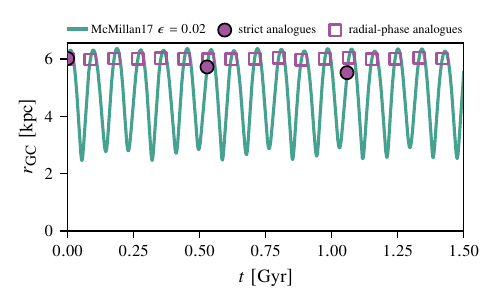}
    \caption{Galactocentric distance of NGC~6397 in the fiducial $N$-body run ($\epsilon=0.02\,$pc, McMillan17 potential). Filled circles mark the strict current-state analogues ($t=0$, $528$ and $1058\,$Myr) and open squares the $17$ radial-phase analogues (Section~\ref{ssec:sim_setup}).
    }
    \label{fig:orbital_history}
\end{figure}

The cluster starts from the median sky position, distance and bulk proper motion of the same posterior, with the fixed line-of-sight velocity (Table~\ref{tab:sim_setup}). We transform this state to Galactocentric coordinates using the solar distance of \citet{2019A&A...625L..10G}, the solar height of \citet{2019MNRAS.482.1417B} and the solar velocity of \citet{2018RNAAS...2..210D}. The cluster then lies $0.5\,$kpc below the disc plane and is moving outwards and away from it, $\tau_{\rm apo}\simeq11\,$Myr before apocentre, $\tau_{\rm peri}=54\,$Myr before pericentre and $\tau_{\rm disc}\simeq3.8\,$Myr after its last disc crossing. Fig.~\ref{fig:orbital_history} shows its Galactocentric distance $r_{\rm GC}$ over the integration. The orbit has a median pericentre of $2.61\,$kpc, apocentre of $6.33\,$kpc and radial period of $\simeq89\,$Myr, giving $17$ pericentric passages. Changing the softening to $0.07\,$pc alters the pericentre and apocentre by less than $1\,$pc. In the \citet{boldriniAbsenceObviousTidal2021} potential the orbit has a pericentre of $3.21\,$kpc, an apocentre of $6.53\,$kpc and a radial period of $108\,$Myr.

To compare the cluster at equivalent points in its orbit we extract two complementary sequences of snapshots from the fiducial run. The first, the \emph{strict current-state analogues}, are the snapshots closest to the present-day orbital state, and show how the cluster would appear at that state after further tidal evolution. Within each radial cycle we minimise a heuristic dimensionless squared distance from the initial state, $\mathcal{S}=\sum_k\left[(x_k-x_k^{0})/s_k\right]^2$, over the centre-of-mass position and velocity $(r_{\rm GC},v_r,z,v_z,v_\phi)$ and the orbital timings $(\tau_{\rm peri},\tau_{\rm disc})$, with fixed scales $s_k$.\footnote{In the order of the quantities listed, $s_k=0.15\,$kpc, $15\,$km\,s$^{-1}$, $0.15\,$kpc, $20\,$km\,s$^{-1}$, $25\,$km\,s$^{-1}$, $5\,$Myr and $3\,$Myr.} We restrict candidates to the same outbound branch ($v_r>0$, $z<0$ and $v_z<0$) and retain the closest snapshot when $\mathcal{S}<50$. This identifies the snapshots at $t=528$ and $1058\,$Myr in addition to the initial one. Because the orbit precesses, the matched snapshots sit at different azimuths. In the axisymmetric potential the tidal field depends only on $r_{\rm GC}$ and $z$, so the differing azimuth leaves the tidal state matched. Section~\ref{ssec:rotation} places each snapshot at the sky position, distance and bulk motion of the $t=0$ snapshot.

The second sequence, the \emph{radial-phase analogues}, uses a looser definition: the snapshot nearest to $\tau_{\rm apo}$ before each subsequent apocentre. This gives $17$ snapshots including $t=0$, whose vertical and disc-crossing phases, and exact $r_{\rm GC}$ and $v_r$, are free to vary. Both sequences are marked in Fig.~\ref{fig:orbital_history}.

\subsection{Bound mass determination}
\label{ssec:unbinding}

To quantify tidal mass loss, we determine which particles remain gravitationally bound at each snapshot using the iterative unbinding algorithm of \citet{vandenboschDarkMatterSubstructure2018}. At each snapshot, we compute the self-gravitational potential of the cluster using a Barnes--Hut tree code (\texttt{pytreegrav}; opening angle $\theta = 0.7$), with the Plummer-equivalent softening matched to each simulation. The binding energy of each particle is
\begin{equation}
    E_i = \tfrac{1}{2}\, m_i \lvert \mathbf{v}_i - \mathbf{v}_{\rm COM} \rvert^2 + m_i\, \Phi_i \,,
\end{equation}
where $\Phi_i$ is the gravitational potential sourced only by bound particles, and $\mathbf{v}_{\rm COM}$ is the centre-of-mass velocity computed from the 5 per cent most bound particles (those with the lowest $E_i$). At every iteration this 5 per cent is selected from the updated bound set, and its size is defined relative to the current bound count. Particles with $E_i \geq 0$ are classified as unbound and removed from the potential calculation; the procedure is then repeated until the set of bound particles converges (7--19 iterations). The bound mass fraction is $f_{\rm bound} = N_{\rm bound} / N_{\rm total}$. Since $\Phi_i$ contains only the cluster's self-gravity, this is a self-bound criterion rather than one evaluated in the Galactic effective potential. `Potential escapers' --- stars above the tidal escape energy but still energetically bound to the cluster alone, and still inside the Jacobi radius --- are therefore counted as bound.

\subsection{Correcting for viewing geometry}
\label{ssec:rotation}

As the cluster orbits the Milky Way, its position and velocity relative to the Sun change, and so does the projection of velocities onto the plane of the sky. This means that the projected profile at each snapshot reflects both intrinsic evolution and a changing viewing geometry (the cluster's position and motion relative to the Sun). For the projected density and dispersion profiles we remove the latter by placing every snapshot at the heliocentric centre and centre-of-mass velocity of the $t=0$ snapshot. Orbital quantities retain the native Galactocentric coordinates and velocities.

For each snapshot we compute the Galactocentric cluster centre $\mathbf{r}_{\rm GC}$ and centre-of-mass velocity $\mathbf{v}_{\rm GC}$ as component-wise medians and form the heliocentric sightline $\mathbf{s}=\mathbf{r}_{\rm GC}-\mathbf{r}_{\odot}$, with the solar position adopted above. We then construct the rotation matrix $\mathbf{R}$ that maps $\hat{\mathbf{s}}$ onto the initial sightline $\hat{\mathbf{s}}_0$ using the Rodrigues formula,
\begin{equation}
    \mathbf{R} = \mathbf{I} + [\hat{\mathbf{s}} \times \hat{\mathbf{s}}_0]_{\times} + \frac{[\hat{\mathbf{s}} \times \hat{\mathbf{s}}_0]_{\times}^{2}}{1 + \hat{\mathbf{s}} \cdot \hat{\mathbf{s}}_0} \, ,
\end{equation}
where $\mathbf{I}$ is the identity matrix, while $[\,\cdot\,]_{\times}$ denotes the skew-symmetric (antisymmetric) matrix of the cross-product, so that $[\hat{\mathbf{s}} \times \hat{\mathbf{s}}_0]_{\times}\,\mathbf{Y} = \left(\hat{\mathbf{s}} \times \hat{\mathbf{s}}_0\right) \times \mathbf{Y}$ for any vector $\mathbf{Y}$. This is the smallest rotation that carries $\hat{\mathbf{s}}$ on to $\hat{\mathbf{s}}_0$. For the projected diagnostics we transform the internal phase space as $\mathbf{x}'=\mathbf{r}_{\rm GC,0}+\mathbf{R}(\mathbf{x}-\mathbf{r}_{\rm GC})$ and $\mathbf{v}'=\mathbf{v}_{\rm GC,0}+\mathbf{R}(\mathbf{v}-\mathbf{v}_{\rm GC})$. Every snapshot thus has the same sky position, heliocentric distance, systemic line-of-sight velocity and bulk proper motion as the $t=0$ snapshot. The rotation preserves the angle between each snapshot's tidal tails and its own sightline, so the projected profiles still depend on how the tails are viewed. A further rotation about the sightline leaves the true-distance dispersions unchanged. It does alter the single-distance ones (Section~\ref{ssec:sim_projection}), which assign all stars the cluster distance and so depend on how the depth-correlated tidal streaming is oriented on the sky.

\subsection{Single-distance projection effects in the simulations}
\label{ssec:sim_projection}

We measure the single-distance projection effect in the simulations by mimicking the observations. For each particle we compute the sky position, proper motion and line-of-sight velocity seen from the Sun, and convert the proper motion to a plane-of-sky velocity in two ways. The \emph{single-$D$} conversion uses the cluster distance $d_0$ for every particle, $v_i=\kappa\,\mu_i\,d_0$, as is necessary for real data, where individual distances are unknown. The \emph{true-$D$} conversion uses each particle's own distance, $v_i=\kappa\,\mu_i\,d_i$, and is therefore free of the projection effect. In both we subtract the radial perspective term induced by the bulk line-of-sight motion, as in the velocity-space analysis. We then compute the radial and tangential dispersion profiles, $\sigma_{\rm POSr}$ and $\sigma_{\rm POSt}$ (Appendix~\ref{app:vspace}), for each conversion. The difference between the single-$D$ and true-$D$ profiles is the single-distance projection effect. The \mpo\ likelihood itself does not use either conversion, since it marginalises over each star's distance.

For the simulated particles we compute dispersions as standard deviations with bootstrap uncertainties. The maximum-likelihood and Gapper estimators used for the data (Section~\ref{sec:data}) correct for measurement uncertainties and sparse sampling, neither of which applies to the particles. We define the break radius of a profile as the radius at which the dispersion reaches its minimum before rising outwards.

\section{Results}
\label{sec:results}

\subsection{Dynamical inference}

\subsubsection{Dark matter halo constraints}
\label{sssec:dm_constraints}

\begin{figure*}
\centering
\includegraphics[width=\hsize]{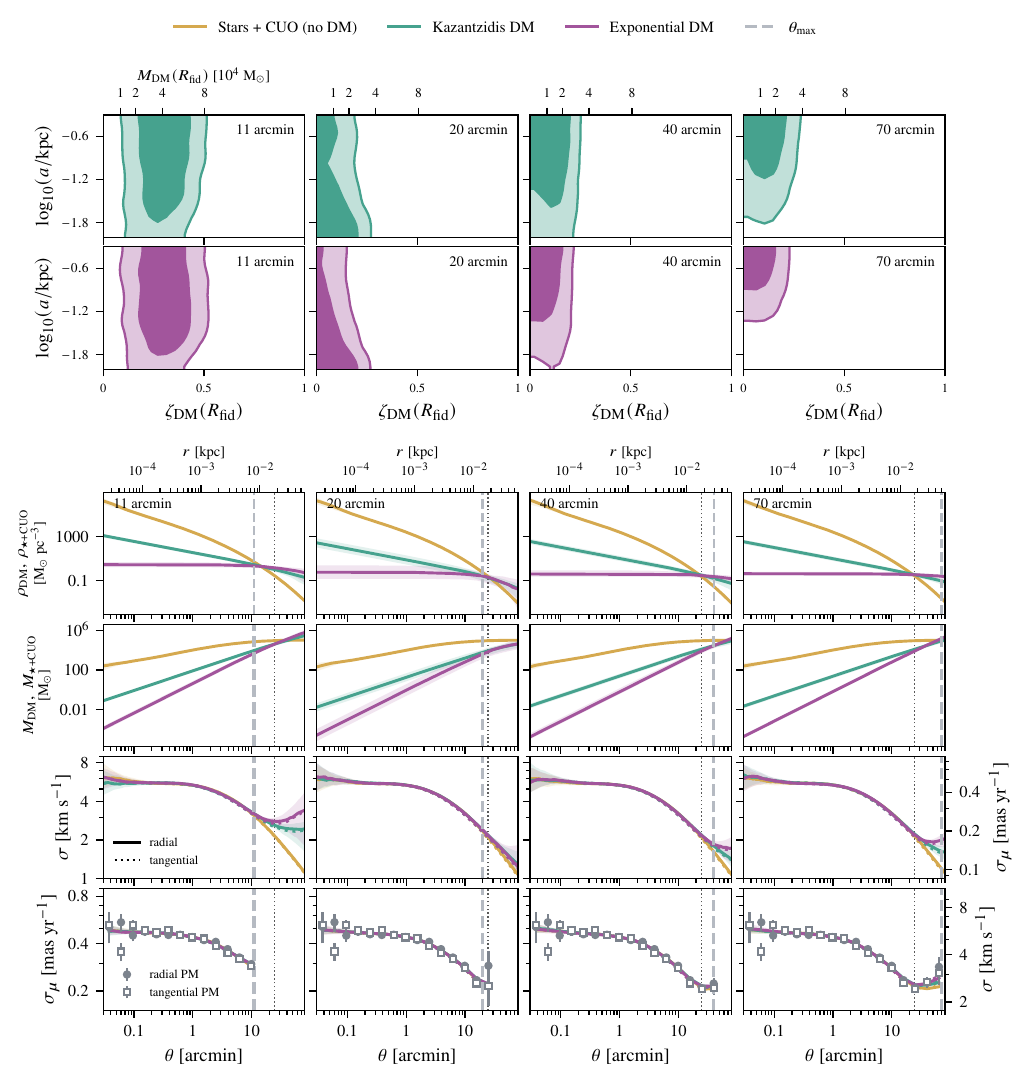}
    \caption{Posterior summaries for the no-DM model and the Kazantzidis and exponential haloes, with columns for $\theta_{\rm max}=11$, 20, 40 and $70\,$arcmin. The top two rows show the joint posterior in the DM normalisation $\zeta_{\rm DM}$ (equation~\ref{eq:qdm}) and the halo scale radius $a$ for the Kazantzidis (first row) and exponential (second row) haloes, with 68 and 95 per cent contours. The upper axis converts $\zeta_{\rm DM}$ to the enclosed dark mass at $R_{\rm fid}\simeq5\,R_{\rm e}$ for the median stars-plus-CUO mass (which the posteriors fix to within $\sim$5 per cent). The third and fourth rows show the DM density and enclosed mass, with the stars-plus-CUO profile of the no-DM fit in gold. The fifth row shows the intrinsic stellar-tracer dispersion, and the bottom row the posterior-predictive proper motion dispersion, with the observed binned dispersions as grey points (filled radial, open tangential). Solid and dotted curves denote radial and tangential components, and shaded bands central 68 per cent posterior intervals. Dashed vertical lines mark $\theta_{\rm max}$ and dotted vertical lines $R_{\rm fid}$, at $D=2.48\,$kpc. Both the predicted curves and the grey points include the \emph{Gaia} measurement errors, unlike the error-corrected dispersions of Fig.~\ref{fig:sky}.}
    \label{fig:pmforward_kaz_expo_panel}
\end{figure*}

\begin{figure*}
\centering
\includegraphics[width=\hsize]{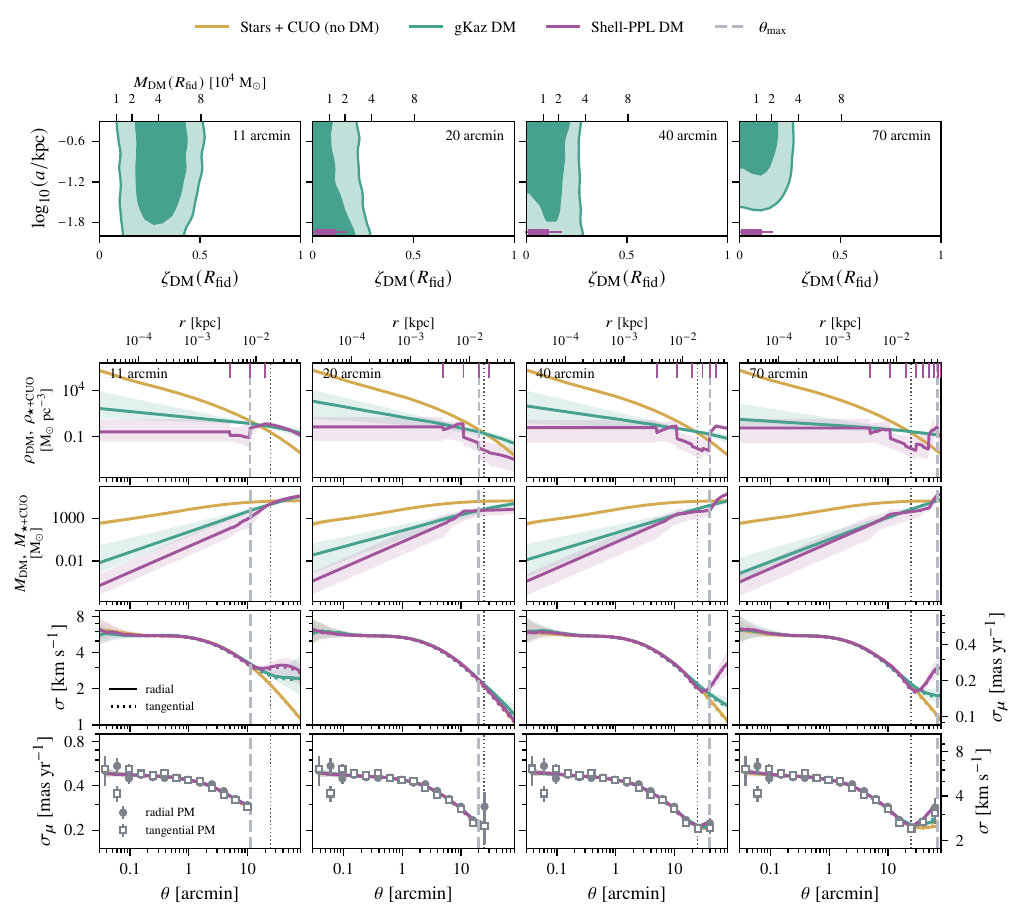}
    \caption{As Fig.~\ref{fig:pmforward_kaz_expo_panel}, but for the two flexible dark-mass models --- the free-inner-slope gKaz profile (teal) and the non-parametric shell-PPL enclosed-mass model (purple; equation~\ref{eq:ppl}). The top row shows the gKaz joint posterior in $\zeta_{\rm DM}$ and $a$. The purple bars just above the $\zeta_{\rm DM}$ axes show the median (dot) and central 68 (thick) and 95 per cent (thin) intervals of the $\zeta_{\rm DM}$ equivalent to the shell-PPL dark mass at $R_{\rm fid}$. Their vertical position is arbitrary, as shell-PPL has no scale radius. The bar is omitted at $11\,$arcmin, where $R_{\rm fid}$ lies outside the shell grid. The gKaz prior is uniform in $\zeta_{\rm DM}$, while the shell-PPL prior is specified in shell masses. Short purple ticks at the top of the density panels mark the shell edges $r_k$ of each aperture's shell-PPL model. Shells with negligible fitted mass appear as deep notches in the density, which beyond the outermost edge follows the fixed exponential tail (Section~\ref{sssec: massbeta}).}
    \label{fig:pmforward_gkaz_shellppl_panel}
\end{figure*}

We fit four DM halo families at each of the seven apertures from
$\theta_{\rm max}=11$ to $70\,$arcmin, comparing each with the
no-DM baseline.
The top two rows of Fig.~\ref{fig:pmforward_kaz_expo_panel} show the joint posterior on the DM normalisation $\zeta_{\rm DM}$ and scale radius $a$ for the Kazantzidis and exponential profiles respectively, with the corresponding enclosed dark mass at the fiducial radius $R_{\rm fid}\simeq5\,R_{\rm e}\simeq25\,$arcmin on the upper axis. For $\theta_{\rm max} = 20$--$70\,$arcmin the posterior contours extend to $\zeta_{\rm DM}=0$. At these apertures the 95 per cent upper bound on the enclosed dark mass at $R_{\rm fid}$ is a sixth to a third of the stars-plus-CUO mass at the same radius. At the smallest aperture ($\theta_{\rm max} = 11\,$arcmin), which probes only the region well inside $R_{\rm fid}$, the posterior lies clearly away from zero. Its enclosed dark mass at $R_{\rm fid}$ (extrapolated beyond $\theta_{\rm max}$) is $\simeq0.5$ times the stars-plus-CUO mass there. For all apertures the posterior on the DM scale radius extends to the upper prior bound, $a=0.5\,$kpc, and at $\theta_{\rm max}=60$ and $70\,$arcmin it favours the most extended haloes the prior allows. In the enclosed-mass row these haloes are subdominant over the radii the data cover, becoming comparable to the stars-plus-CUO mass only near the Jacobi radius. None of the DM models changes the inferred stellar mass profile appreciably.

Fig.~\ref{fig:pmforward_gkaz_shellppl_panel} shows the same posterior summaries for the free-inner-slope gKaz profile and the non-parametric shell-PPL model. At all apertures the posterior on the gKaz inner slope $\gamma$ is nearly as broad as its $\mathcal{U}(0,\,1.8)$ prior, leaving both a cusp and a core allowed. The shell-PPL density profile (density row) is non-monotonic at many apertures, with the dark mass placed in localised shells. In particular, the shell-PPL model finds substantial dark mass at $\theta_{\rm max}=11$, $60$ and $70\,$arcmin. At $11\,$arcmin the fit places this mass just beyond the aperture, and at $60$ and $70\,$arcmin in the outermost shell inside it, close to the Jacobi radius.

At $\theta_{\rm max}=11\,$arcmin, where the posterior lies away from zero, the enclosed dark mass rises from $\lesssim2$ per cent of the stars-plus-CUO mass at $2\,$pc to $7$--$14$ per cent at the $\sim8\,$pc edge of the data. The apparent precision of the extrapolation to $R_{\rm fid}$ is set by the rigidity of the two-parameter halo families between $8$ and $18\,$pc, since the data constrain only the integrated pressure that mass outside the aperture supplies (Section~\ref{sssec:thetamax}). The $\theta_{\rm max}=20$ and $30\,$arcmin fits, whose data extend to $14$--$22\,$pc, prefer masses at $R_{\rm fid}$ in mild ($\sim2\sigma$) tension with this extrapolation.

For the same $\theta_{\rm max}=11\,$arcmin aperture the shell-PPL reconstruction places the excess just beyond the data, where the stars added at $\theta_{\rm max}=20\,$arcmin disfavour it. Its two shells interior to the data are unconstrained, while the $8$--$14.4\,$pc shell just beyond them holds $\simeq2\times10^{4}\,\msun$. With only two shells inside the aperture, the reconstruction has limited power to localise the excess within it. Refitted without the beyond-aperture shell, it moves the mass to the adjacent $3.6$--$8\,$pc shell at an order of magnitude lower mass, with a decrease in log-likelihood below one unit. The stars that probe $8$--$14.4\,$pc, added at $\theta_{\rm max}=20\,$arcmin, drive the beyond-aperture shell to $\lesssim10^{3.4}\,\msun$, a factor of $\simeq8$ below the $11\,$arcmin value. A small interior component remains allowed.

At larger apertures the shell-PPL mass distribution is more consistent between the different aperture fits. For all four fits from $\theta_{\rm max}=40$ to $70\,$arcmin the dark mass within $40\,$arcmin has only an upper limit, of $\lesssim3\times10^{4}\,\msun$ at 95 per cent. At $\theta_{\rm max}=60$ and $70\,$arcmin the enclosed dark mass rises steeply beyond $50\,$arcmin (Fig.~\ref{fig:pmforward_gkaz_shellppl_panel}, enclosed-mass row). At $\theta_{\rm max}=70\,$arcmin it grows by a median factor of $31$ between $50$ and $70\,$arcmin, reaching $\sim5$ times the stars-plus-CUO mass there. The $\theta_{\rm max}=40\,$arcmin fit departs from the wider apertures only beyond its own edge, where it places several times more mass within $50\,$arcmin.

The bottom rows of Figs.~\ref{fig:pmforward_kaz_expo_panel} and~\ref{fig:pmforward_gkaz_shellppl_panel} compare the predicted proper motion dispersion profiles with the binned data. The no-DM baseline and all four DM models have similar PM dispersion profiles over most of the cluster ($r \lesssim 10\,$pc), where the stellar mass dominates for all apertures. For $\theta_{\rm max}=11$--$30\,$arcmin the no-DM and DM dispersion profiles agree within the range of the data, although at $\theta_{\rm max}=11\,$arcmin the DM models prefer an upturn in dispersion outside the aperture. Within the $11\,$arcmin data the Kazantzidis and exponential fits change the predicted dispersion by $\lesssim3$ per cent, a slightly shallower decline with radius than in the no-DM fit that is too small to see in the figures. At $\theta_{\rm max}=40$ and $70\,$arcmin, which extend beyond the minimum of the observed PM dispersion at $R_{\rm fid}$, the dark components lead to an upturn in both the intrinsic dispersion and the projected PM dispersion at the aperture edge.

The full posterior for the no-DM model at $\theta_{\rm max} = 20\,$arcmin, overlaid with the exponential-halo posterior, is given in Fig.~\ref{fig:corner_nodm_expo}. The shared parameters are well constrained, except for the CUO scale radius $r_{\rm CUO}$ and the field-to-cluster star ratio $N_{\rm FS}/N_{\rm GC}$, which have only upper limits ($N_{\rm FS}/N_{\rm GC}\lesssim10^{-4}$; Section~\ref{sssec: surfdens}). The outer velocity anisotropy parameter $\beta_{\rm sym,\infty}$ is consistent with zero ($0.051 \pm 0.046$), indicating that the data do not require anisotropy at large radii.

\subsubsection{Model comparison}
\label{sssec:model_comparison}

\begin{figure}
	\includegraphics[width=\hsize]{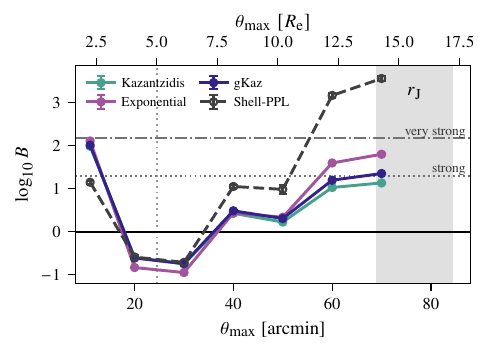}
	    \caption{Bayes factor $\log_{10}B$ of each DM model relative to the no-DM model as a function of aperture $\theta_{\rm max}$, with the upper axis in effective radii. Shell-PPL is drawn with a dashed line and open markers. The uncertainties on $\log_{10}B$ (Table~\ref{tab:evidence}) are mostly smaller than the markers. The horizontal dotted and dash-dotted lines mark the thresholds for strong and very strong evidence (defined in Section~\ref{sssec:mcmc}). The vertical dotted line marks the radius beyond which the observed dispersion turns up (Fig.~\ref{fig:sky}), and the grey band the range of Jacobi-radius estimates.}
    \label{fig:model-selection}
\end{figure}

We compare DM and no-DM models using the Bayes factor $\log_{10}B$ at each aperture (Fig.~\ref{fig:model-selection}). Its dependence on $\theta_{\rm max}$ is U-shaped, with significant support for the parametric haloes only at the smallest aperture and at $\theta_{\rm max}=60$--$70\,$arcmin. At $\theta_{\rm max}=20$--$30\,$arcmin, where the data reach $4$--$6\,R_{\rm e}$ and lie well inside the Jacobi radius, all four DM models are disfavoured, with $\log_{10}B\approx-0.6$ to $-0.95$. For the parametric families this is robust to the DM prior choices, while the shell-PPL values are sensitive to the Occam penalty from their wide priors (Section~\ref{sssec:prior_sensitivity}). The proper motions therefore give no support for a physical dark halo at $4$--$6\,R_{\rm e}$. At $40$ and $50\,$arcmin the parametric haloes reach at most the threshold for positive evidence on the \citeauthor{kassRaftery1995} scale (Section~\ref{sssec:mcmc}). Together, the apertures from $20$ to $50\,$arcmin bound the dark mass within $\sim10\,R_{\rm e}$, but not a halo whose dynamical effect is concentrated further out.

At $\theta_{\rm max}=11\,$arcmin the parametric families reach $\log_{10}B\approx2.0$, strong evidence just below the threshold for very strong. Decomposed star by star, the likelihood gain behind this evidence accrues smoothly from the $\sim5000$ stars at $1.5$--$6.5\,$pc, which prefer more pressure support than the modelled stellar mass supplies. Each star contributes little, consistent with the $\lesssim3$ per cent change in the predicted dispersion of Section~\ref{sssec:dm_constraints}. The wider apertures at $20$ and $30\,$arcmin, whose data cover the radii where the $11\,$arcmin fits place much of this mass, disfavour a halo.

At the largest apertures the preference for the parametric haloes returns. At $\theta_{\rm max}=70\,$arcmin they reach $\log_{10}B=1.1$--$1.8$, which is positive evidence for the Kazantzidis profile and strong evidence for the exponential and gKaz profiles. The 60 and 70\,arcmin apertures add only 17 and 4 stars to the $\sim$14\,000 within $50\,$arcmin, so the outer preference rests on 21 stars. From $\theta_{\rm max}=40\,$arcmin outwards shell-PPL is preferred more strongly than the parametric families, reaching $\log_{10}B\approx1$ at $40$--$50\,$arcmin and $3.2$--$3.6$ at $60$--$70\,$arcmin. This holds despite the larger Occam penalty of its eight or nine wide per-shell priors. This preference corresponds to the narrow outer shells and steeply rising enclosed dark mass described in Section~\ref{sssec:dm_constraints}.

\subsubsection{Prior and model sensitivity}
\label{sssec:prior_sensitivity}

The model comparison for the parametric haloes is only weakly sensitive to the DM prior widths. The likelihood of these models becomes negligible above $M_{\rm DM}(R_{\rm fid})\approx10^{4.5}\,\msun$ at $\theta_{\rm max}\geq20\,$arcmin and above the enclosed stellar mass at $11\,$arcmin, well below the prior ceiling $M_{\rm max}=10^{5.5}\,\msun$ on the total mass at $R_{\rm fid}$. Changing this ceiling then only rescales the prior volume, shifting $\log_{10}B$ by the amount in equation~(\ref{eq:ceiling}). Over any ceiling from $\log_{10}(M_{\rm max}'/\msun)\simeq5.25$ (a dark mass equal to the stellar mass) to $\gtrsim6.5$ (an unstripped $\sim10^8\,\msun$ mini-halo), the resulting shift in $\log_{10}B$ stays within one category of the \citeauthor{kassRaftery1995} scale of evidence (Section~\ref{sssec:mcmc}). Even lowering the ceiling to the posterior's own upper limit, which raises $\log_{10}B$ by $\simeq0.7$, leaves the intermediate apertures below the threshold for positive evidence. At $40$--$50\,$arcmin, however, a ceiling at which the dark mass equals the stellar mass ($\Delta\log_{10}B=+0.26$) already brings the parametric families to the threshold for positive evidence, so the weak support there depends on the prior range. 

The shell-PPL priors are instead wide, so narrowing them raises the shell-PPL evidence as long as the narrower prior still contains the posterior. We evaluate this by reweighting the posterior samples. Lowering the upper bound of each shell from $10^7$ to $10^6\,\msun$, which keeps at least 94 per cent of the posterior at all apertures, raises the shell-PPL values by $0.2$--$0.6$. A bound of $10^5\,\msun$ lifts the intermediate values to $\approx0$. At $60$ and $70\,$arcmin it excludes nearly all of the posterior mass of the outermost shells, so its effect there cannot be assessed by reweighting. Both the intermediate non-detection and the outer preference are thus robust to the prior widths.

The results presented so far include a central cluster of unresolved objects (CUO) whose mass and scale radius are free (Section~\ref{sssec: massbeta}). As a sensitivity test, we rerun all models with $M_{\rm CUO}$ fixed to zero (Table~\ref{tab:evidence}). The halo evidence at $\theta_{\rm max}=11\,$arcmin rises to $\log_{10}B \approx 2.9$--$3.0$ across the parametric families, while at $\theta_{\rm max}=20$--$70\,$arcmin it stays negative to weak ($-0.84$ to $+0.73$). The rise is not a degeneracy between the halo and the CUO --- the two are uncorrelated in the joint posterior, with $|\rho|\le0.05$ between the halo normalisation and $\log_{10}M_{\rm CUO}$, and freeing the halo shifts the recovered CUO mass by $0.10$--$0.14\,$dex compared to a posterior width of $\simeq0.25\,$dex. Instead, it reflects the no-DM baseline losing its own central-mass component: with $M_{\rm CUO}=0$ the stars alone cannot account for the inner dark-mass excess, so any component that can, including a centrally concentrated halo, is favoured by comparison.

We next test whether our results are sensitive to treating the stars as a single population. In the fiducial model a single S\'ersic profile supplies both the tracer density and the stellar mass, while NGC~6397 is strongly mass-segregated \citep{vitralDoesNGC63972021}. Stellar mass missing from the model could then be absorbed by the dark component. We refit with the two-population prescription of \citet{vitralDoesNGC63972021}, which splits the stars at $0.51\,\msun$ into populations with independent S\'ersic profiles. We sample their mass ratio and share the anisotropy profile and all other priors. The data strongly prefer two populations, with the fainter one more extended. The exponential-halo evidence nonetheless changes by at most $0.15$ at $\theta_{\rm max}=11$--$30\,$arcmin, falling from $\log_{10}B=2.11$ to $1.96$ at $11\,$arcmin. Our conclusions at these apertures thus hold in the two-population model. 

\subsection{Simulations}
\label{ssec:results_simulations}

We use the DM-free $N$-body simulations (described in Section~\ref{sec:simulations}) to test whether tides alone can reproduce the observed dispersion profile, and what our equilibrium model infers from a cluster shaped by them. Of the snapshots analogous to the present-day cluster (see Section~\ref{ssec:sim_setup}), most develop an outer rise in their projected dispersion as they evolve, which at some orbital phases resembles the observed radial and tangential profiles. Applied to mock catalogues drawn from these snapshots, our dynamical inference correctly returns no halo for the initial equilibrium state, while many, but not all, of the evolved snapshots return halo parameters similar to those inferred for NGC~6397.

\subsubsection{Tidal evolution of the simulated cluster}
\label{sssec:sim_evolution}

\begin{figure}
\includegraphics[width=\hsize]{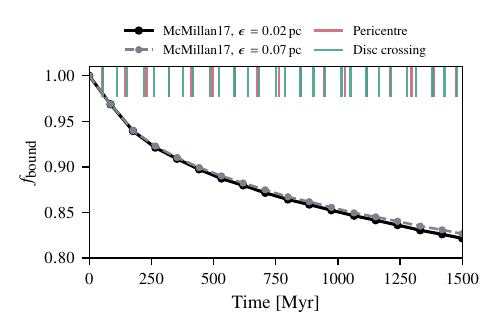}
\caption{Bound mass fraction $f_{\rm bound}$ for the full-history $N$-body runs, determined by the iterative unbinding algorithm of \citet{vandenboschDarkMatterSubstructure2018}: the fiducial McMillan17 run at $\epsilon=0.02\,$pc and its $\epsilon=0.07\,$pc check. Points sample one common radial phase per orbit, with the final snapshot appended. Vertical ticks mark the pericentre passages and disc crossings of the fiducial run. }
\label{fig:bound_fraction}
\end{figure}

Over $1.5\,$Gyr ($\simeq17$ orbits in the fiducial potential) the simulated cluster loses mass steadily (Fig.~\ref{fig:bound_fraction}), with the bound fraction determined by the iterative unbinding procedure of Section~\ref{ssec:unbinding}. The McMillan17 cluster loses $18$ per cent of its mass, or $17$ per cent at $\epsilon=0.07\,$pc, while the run in the \citet{boldriniAbsenceObviousTidal2021} potential loses $13$ per cent over the same interval. The bound remnant contracts as it is stripped, its three-dimensional half-mass radius falling from $4.4$ to $3.5\,$pc and its 99th-percentile radius from $59$ to $27\,$pc. The mass loss is initially rapid, consistent with loosely bound outer material adjusting to the imposed Milky Way tidal field, and subsequently slows as the remaining particles occupy deeper regions of the gravitational potential.

\begin{figure*}
\centering
\includegraphics[width=\textwidth]{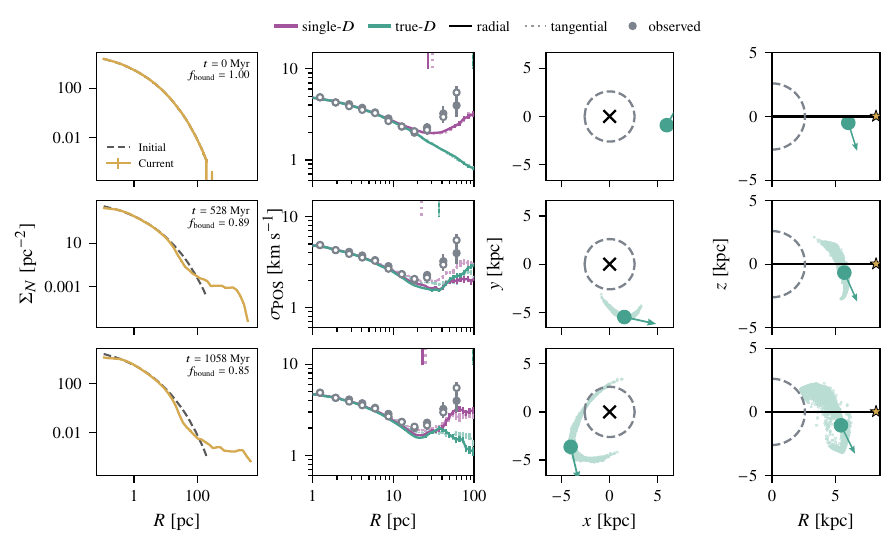}
\caption{Three strict current-state analogues (Section~\ref{ssec:sim_setup}), the simulation snapshots that best match the present-day orbital position, velocity and phase of NGC~6397. The snapshots are at $t=0$, $528$ and $1058\,$Myr from top to bottom ($f_{\rm bound}=1.00$, $0.89$ and $0.85$). From left to right the columns show the surface density profile, the plane-of-sky velocity dispersion profile, and face-on and meridional views of the orbit. The profiles include all particles, bound and unbound, and are projected from the $t=0$ viewing geometry (Section~\ref{ssec:rotation}), while the orbit panels show each snapshot's own Galactocentric position. In the density panels $\Sigma_N$ is the number of particles per projected area, with the snapshot in gold (with counting errors) and the initial profile as a grey dashed curve. In the dispersion panels the true-$D$ curves convert each particle's proper motion using its own distance, and the single-$D$ curves use one cluster distance after subtracting the radial perspective term. Radial components are solid and tangential components dotted in a lighter tint. Short ticks at the top mark the corresponding break radii of each profile, and grey points show the observed NGC~6397 profile of Fig.~\ref{fig:sky}, converted to velocity at $D_0=2.48\,$kpc (filled radial, open tangential). In the orbit panels the teal point and arrow show the cluster centre and its velocity, and light-teal dots show the particles. The dashed circle marks the pericentre radius ($2.6\,$kpc), the cross the Galactic centre, the horizontal line the Galactic plane and the star the Sun.}
\label{fig:multipanel_orbit_strict_analogues}
\end{figure*}

\begin{figure*}
\centering
\includegraphics[width=\textwidth]{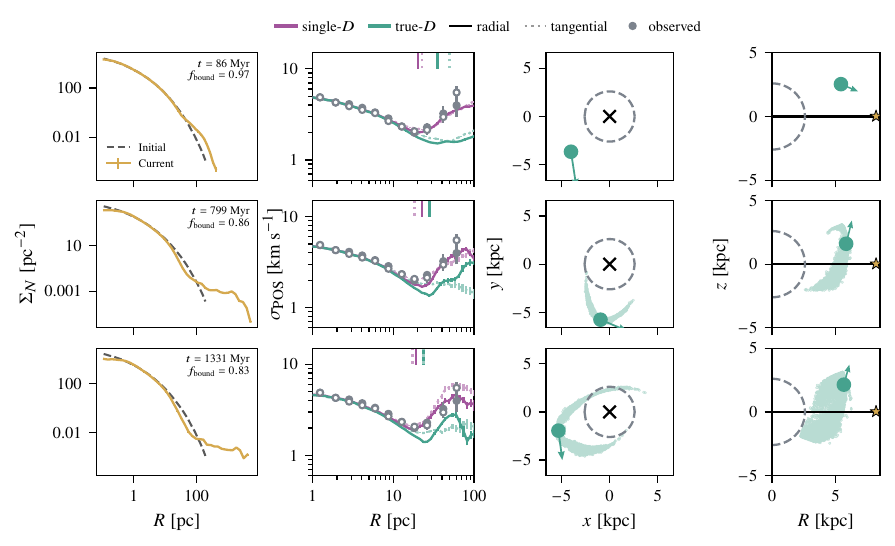}
\caption{As Fig.~\ref{fig:multipanel_orbit_strict_analogues}, but for three radial-phase analogues (Section~\ref{ssec:sim_setup}), which match the present-day time to apocentre but not the vertical or disc-crossing phase, at $t=86$, $799$ and $1331\,$Myr ($f_{\rm bound}=0.97$, $0.86$ and $0.83$).}
\label{fig:multipanel_orbit_pm_examples}
\end{figure*}

In both the strict current-state and radial-phase analogue sequences, the surface density profile (first column of Figs.~\ref{fig:multipanel_orbit_strict_analogues} and \ref{fig:multipanel_orbit_pm_examples}) shows progressive tidal evolution. Relative to the initial conditions it is increasingly depleted at intermediate radii, while the stripped material raises it at large radii and appears in the face-on views as an outer tail, whose apparent surface density depends on its orientation to the line of sight. The inner profile remains largely unchanged.

In the plane-of-sky velocity dispersion profiles of the all-particle sequences (second column of Figs.~\ref{fig:multipanel_orbit_strict_analogues} and \ref{fig:multipanel_orbit_pm_examples}), the evolved rows develop an outer flattening or rise whose amplitude and component vary with orbital phase and tail orientation. In the radial-phase sequence one snapshot still declines in true-$D$ out to $70\,$pc, while another rises strongly in both components (Fig.~\ref{fig:simulation_profile_grid}a). Of the radial-phase snapshots, those at $t=86$ and $799\,$Myr match the observed radial and tangential proper motion dispersion profiles over $20$--$70\,$arcmin more closely than any other, showing that a purely stellar cluster on this orbit passes through phases at which both components of the observed outer profiles are reproduced. The snapshot at $t=1331\,$Myr, near the end of the run, reproduces the outer rise in the radial component while overshooting the tangential one.

At $t=0$, before any stripping has occurred, the single-$D$ conversion alone produces an outer rise (purple points in the second column of Fig.~\ref{fig:multipanel_orbit_strict_analogues}) comparable in amplitude to the halo signal it would be mistaken for. At $30$--$50\,$pc the boost is $85$--$106$ per cent of that produced by the best-fitting Kazantzidis halo and $60$--$73$ per cent of the exponential-halo boost (Appendix~\ref{appendix:boost}). However, this rise is smaller than the observed one. The PM-space fits, which model this projection, prefer no halo out to $30\,$arcmin but extra mass at $60$--$70\,$arcmin, so projection alone does not account for the rise at the largest radii. A separate check leaving the radial perspective term in changes $\sigma_{\rm POSr}$ by at most $0.011\,{\rm km\,s^{-1}}$, so perspective is not the source of the upturn.

The bound remnant behaves differently (Fig.~\ref{fig:simulation_profile_grid}b). Removing the self-unbound particles removes most of the outer excess, so the excess comes from stripped material. At $50$--$70\,$pc the mean single-$D$/true-$D$ ratio falls from $1.9$--$2.7$ at $t=0$ to $1.1$--$1.6$ in the bound sets of the later analogues, which retain only $89$ and $19$ stars at $50$--$100\,$pc. The bound profiles are not monotonic everywhere, because the self-bound criterion retains potential escapers, which are expected to inflate the outer dispersion of a purely stellar cluster \citep{kupperPeculiaritiesVelocityDispersion2010,claydonPropertiesEnergeticallyUnbound2017}, and small residual rises consistent with this remain.

\subsubsection{Equilibrium fits to the simulated cluster}
\label{sssec:sim_fits}

The $t=0$ state is an equilibrium realisation with no DM and no tidal structure, so fitting it isolates the likelihood itself. We fit four independent mock catalogues drawn from it twice with the $70\,$arcmin exponential-halo model, holding the cluster distance fixed in both and changing only whether each star's depth is marginalised along the line of sight or set to the common cluster distance. The PM-space fits give medians $\zeta_{\rm DM}=0.016$--$0.044$, with all four 95 per cent intervals reaching zero. The evidence prefers the no-DM model in all four, $\Delta\log_{10}\mathcal{Z}=-1.2$ to $-1.8$. The single-distance fits give $\zeta_{\rm DM}=0.049$--$0.071$, exclude zero at 95 per cent in all four, and prefer the halo by $\Delta\log_{10}\mathcal{Z}=+23$ to $+38$ (Fig.~\ref{fig:mock_qdm_depth_bias}, left panel). This margin is the misfit of a depth-free likelihood to a cluster with real depth, and evidences are comparable only within one likelihood. The scale radii also differ, with $a\simeq0.015\,$kpc, near the lower prior bound, for the PM-space fits and $a=0.28$--$0.43\,$kpc for the single-distance fits, five to eight times the aperture and so near-uniform in density across it.

We also use the simulation snapshots to test what an equilibrium halo fit returns when the cluster it is given contains no DM and is tidally disturbed. We use 19 snapshots: the 17 one-per-orbit radial-phase analogues, including $t=0$, and the two later strict analogues ($t=528$ and $1058\,$Myr). From each we draw three independent mock catalogues of 14\,018 particles, uniformly at random and without replacement, from within $70\,$arcmin, and give each particle a proper motion uncertainty and covariance drawn at random from the observed catalogue. All snapshots are reprojected to the $t=0$ viewing geometry (Section~\ref{ssec:rotation}), so all 19 catalogues share the same sky position, heliocentric distance, systemic line-of-sight velocity and bulk proper motion. Their internal depth distributions, tail orientations and streaming differ, as do the particle and noise realisations. In the first realisation of the $t=442$ and $1240\,$Myr snapshots we exclude particles whose proper motion offset from the bulk exceeds the largest offset in the observed catalogue, $2.110\,$mas\,yr$^{-1}$, before drawing the mock. This permissive cut removes gross outliers rather than reproducing the membership selection. Each catalogue is fitted with the same $70\,$arcmin exponential-DM model, priors and PM-space likelihood as the data, except that the field-interloper component is disabled, as no field population is present in the mocks. In the data fit the interloper fraction is below $3\times10^{-4}$ (95 per cent), a few stars of the 14\,018, so we expect this difference to have little effect on the comparison.

\begin{figure*}
\centering
\includegraphics[width=\textwidth]{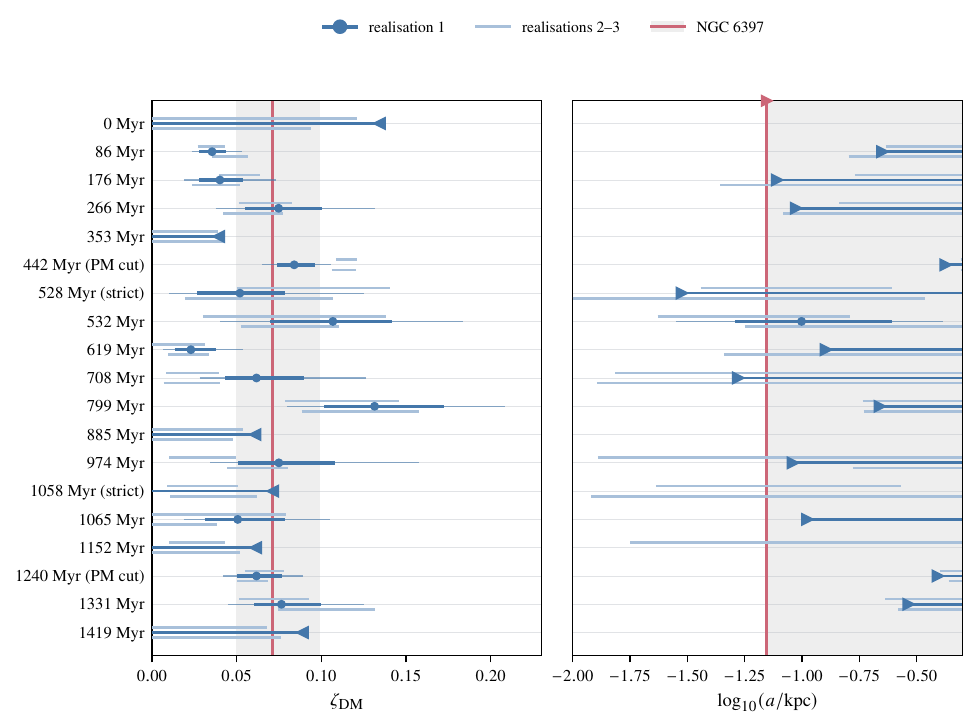}
\caption{Exponential-halo fits to mock catalogues drawn from the 17 radial-phase analogues and the two later strict current-state analogues of the DM-free fiducial McMillan17 simulation, labelled by snapshot time. Three independent catalogue realisations are drawn per snapshot and fitted with the $70\,$arcmin exponential-halo model, as described in Section~\ref{sssec:sim_fits}. \emph{Left:} the halo normalisation $\zeta_{\rm DM}$. The truth is $\zeta_{\rm DM}=0$ (i.e.\ no DM) for all snapshots. \emph{Right:} the halo scale radius. For the first realisation, thick and thin bars are the 68 and 95 per cent intervals of two-sided posteriors, while arrows are one-sided 95 per cent limits. The two additional realisations are shown as pale 68 per cent intervals, or as pale sticks extending to their one-sided 95 per cent limits. The right panel omits $a$ for realisations whose $\zeta_{\rm DM}$ posterior is an upper limit, since $a$ is then unconstrained. For NGC~6397 the red line and grey band show the median and 68 per cent interval of $\zeta_{\rm DM}$ (left) and the 95 per cent lower limit on $a$ and the range above it (right). The right panel spans the prior range of $\log_{10}(a/{\rm kpc})$.}
\label{fig:tidal_analogue_halo}
\end{figure*}

The true dark mass is zero in all 19 snapshots. In the first realisation of each, 13 return a two-sided $\zeta_{\rm DM}$ posterior, with medians spanning $0.023$--$0.131$, while the other six give only 95 per cent upper limits (Fig.~\ref{fig:tidal_analogue_halo}). The value inferred from NGC~6397 at the same aperture, $\zeta_{\rm DM}=0.071^{+0.028}_{-0.021}$ ($M_{\rm DM}\approx0.09\,[M_\star+M_{\rm CUO}]$ at $R_{\rm fid}$), lies inside the displayed 68 per cent interval of 8 of the 19 analogues, and inside the 95 per cent interval or below the 95 per cent upper limit of 13. The ensemble shows that the equilibrium model absorbs tidal and evolutionary structure as dark mass at some orbital phases and not at others. Of five mock catalogues whose exponential-halo fits resemble the data, two reproduce the observed jump in enclosed dark mass between $36$ and $50\,$pc when fitted with the shell-PPL model (factors of $32$ and $44$, compared to $31$ for the data), one shows a weaker rise, and two show none. 

The DM scale behaves the same way. Twelve of the thirteen analogues with a two-sided normalisation give only a 95 per cent lower limit on $\log_{10}(a/{\rm kpc})$, their posteriors reaching the upper prior bound. Only the $t=532\,$Myr snapshot gives a two-sided scale constraint. At that bound the scale exceeds the aperture by an order of magnitude ($a=0.5\,$kpc, compared to $0.051\,$kpc at $70\,$arcmin), so the DM halo is effectively a constant-density component over the fitted volume, and the fit measures its amplitude rather than its shape. The NGC~6397 fit is prior-limited in the same sense ($\log_{10}(a/{\rm kpc})>-1.15$, or $a>0.070\,$kpc, within the imposed $a<0.5\,$kpc bound), so its scale radius is a lower limit. The three realisations of a snapshot differ by less than the width of a single 68 per cent interval in 16 of the 19. The scatter between snapshots is $\sim$4 times the typical scatter between realisations, so the variation across the ensemble reflects orbital phase and tidal state rather than the random draw of particles and errors.

These mocks are not reconstructions of NGC~6397. Their particles are drawn at random from the simulation, so they inherit the simulated radial profile, with 107--728 particles beyond $30\,$arcmin compared to 126 stars in the data. No counterpart of the membership selection or of the field population is applied. By the later snapshots, the stripped material has also produced a pronounced break in the projected density profile (Fig.~\ref{fig:multipanel_orbit_pm_examples}, first column), which the single S\'{e}rsic tracer profile assumed in the fit cannot describe. The ensemble constrains the mechanism (that a cluster of this mass on this orbit can be tidally disturbed into what appears like a DM halo), not the frequency or amplitude to expect in the real catalogue.

\section{Discussion}
\label{sec:discussion}

\subsection{Dark matter, tides and projection}

We have modelled the \emph{Gaia} EDR3 and \emph{HST} proper motions of NGC~6397 with a modified \mpo\ likelihood that forward models each star's raw proper motion whilst marginalising its heliocentric distance. We compare four DM halo families against a no-DM baseline across seven apertures. Although the evidence prefers the  DM halo models in some apertures, the pattern of constraints and evidences across the models and apertures does not favour the detection of an equilibrium DM halo in NGC~6397. In the 20--30 arcmin ($4$--$6\,R_{\rm e}$) apertures, beyond the high stellar density region but still well inside the Jacobi radius, near which tidal effects are expected, the evidence is negative for every DM halo family we test, and at our fiducial radius of $5\,R_{\rm e}$ we constrain the enclosed dark mass to below $0.31$ of the stars-plus-CUO mass. A surviving halo may be expected to be detected only further out, and in the 60 and 70 arcmin apertures the dark halo models are clearly preferred; the dark masses the parametric families prefer there, $0.09$--$0.15$ of the stars-plus-CUO mass at $R_{\rm fid}$, are not excluded by the intermediate-aperture upper limits. However, the non-parametric shell-PPL model, which the Bayesian evidence prefers over every parametric family there, puts most of the dark mass between the pericentre and apocentre Jacobi radii, at $36$--$51\,$pc. Between $36$ and $50\,$pc its enclosed dark mass grows by a factor of $\sim30$ (Section~\ref{sssec:dm_constraints}), far more than the factor of $1.7$--$1.9$ over the same radii in the stripped remnants of \citet{vitralPropertiesGlobularClusters2022a}. This suggests that tidally disturbed stars are the more likely origin of the preferred dark mass.

The sharp rise in total enclosed mass begins at approximately $36\,$pc (the $50\,$arcmin shell edge), the pericentre Jacobi radius for the no-DM cluster, beyond which stars are stripped at each disc passage. However, this coincidence is not necessarily a strong argument against the presence of a DM halo below our mass constraints, as a retained halo may push out the Jacobi radius only modestly.  Recalculating the Jacobi radius of NGC~6397 with a DM halo distributed like the stripped remnants of \citet{vitralPropertiesGlobularClusters2022a} (whose simulations evolve $10^{6}\,\msun$ GCs in a dwarf galaxy) increases it by only $\simeq20$ per cent at pericentre and $\simeq40$ per cent at the present orbital radius, since $r_{\rm J}\propto M^{1/3}$. These remnants enclose $1.3$--$1.9\times10^{4}\,\msun$ within $R_{\rm fid}$, close to what our intermediate apertures allow.

At $\theta_{\rm max}=11\,$arcmin the shell-PPL model places the mass responsible for the halo preference just outside the aperture, where the stars added at $20\,$arcmin remove both the mass and the evidence (Section~\ref{sssec:dm_constraints}). The stars within $11\,$arcmin require slightly more pressure support than the modelled stellar mass provides, but cannot localise the mass that supplies it. One possible explanation is stellar mass segregation, with the fainter stars more extended than the bright tracer that sets the model's stellar mass. A two-population fit, however, leaves the excess in place (Section~\ref{sssec:prior_sensitivity}). The excess may instead indicate that the data require more freedom than our spherical, one- or two-population Jeans model with gOM anisotropy allows. Whether this anomaly persists with a fuller treatment of the stellar populations, a more general anisotropy profile, axisymmetry, rotation, or disequilibrium should be investigated in the future.

We use \texttt{AGAMA} to construct equilibrium mocks of NGC~6397 with our best-fitting structural parameters from the no-DM inference. By running both our PM-space likelihood (which marginalises over latent distance) and the single-distance likelihood used in conventional velocity-space analyses (which converts each PM to a velocity  using a common cluster distance) on unevolved equilibrium mocks, with and without an injected halo,  the PM-space likelihood recovers the DM content correctly (including when there is no DM halo). However, the single-distance likelihood falsely infers the presence of a DM halo when there is no halo, or inflates the amount when there is an injected halo (Appendix~\ref{appendix:singledist}). This projection bias also appears in the velocity dispersion profile. Using a single distance to convert PMs to velocities manufactures an outer rise in the velocity dispersion profile of a cluster that has no intrinsic rise (Fig.~\ref{fig:multipanel_orbit_strict_analogues}, top row; Appendix~\ref{appendix:boost}).  An outer rise in a plane-of-sky dispersion profile built by assuming a common distance for all stars is therefore not necessarily indicative of extra mass in a nearby cluster.  

We then  evolved the NGC~6397 mock in a static Milky Way potential using the collisionless $N$-body code \texttt{GIZMO}. Milky Way tides strip and heat the cluster from the outside in. As the simulation evolves, an outer excess in velocity dispersion appears within the first radial orbit ($89\,$Myr) even when each star's proper motion is converted to velocity using its true distance, so here the rise is produced by the tides themselves rather than by the single-distance projection bias. The amplitude of the dispersion excess depends on the orbital phase and on the orientation of the tidal tails. Applying the PM-space likelihood to mock clusters drawn from these evolved simulations returns DM halo constraints with parameters comparable to those of NGC~6397 in many, but not all, orbital phases.

Our results show the necessity of using a PM-space likelihood with distance marginalisation when attempting to model the outskirts of nearby clusters, and other systems in similar configurations, which we identify in Section~\ref{ssec:pmforward_needed}. Applying this likelihood to the real cluster, we do not detect a DM halo, but see an excess in equilibrium-inferred mass around the Jacobi radius that is compatible with tidal effects. The dynamics of our simulated cluster are approximately comparable to those of the real one, although we do not carry out a detailed fit. Overall we find no evidence that a DM halo is necessary to explain the current internal cluster dynamical data. It seems more likely that we have detected tides, as the mass appears in a shell beyond the pericentre Jacobi radius, and mock catalogues drawn from a tidally disturbed cluster with no DM return similar constraints at some orbital phases.

\subsection{Comparison with previous studies}
\label{ssec:literature}

Whilst ours is the first study to constrain an extended DM halo in NGC~6397 by  Bayesian modelling of the GC's internal kinematics, earlier work has approached the question through simulations, asking whether a cluster with no DM can reproduce its observed properties, and in particular why no prominent tidal tails are seen around it in \emph{Gaia}. The most detailed simulations of NGC~6397 are those of \citet{arnoldDirectNBodySimulations2025}. Evolving the cluster on its measured orbit with direct $N$-body integration, stellar evolution and one particle per star, their preferred run matches its line-of-sight velocity dispersion profile out to $\approx20\,$arcmin and its proper motion dispersion profile out to $\approx30\,$arcmin, its stellar mass function, its present-day bound mass ($9.3\times10^{4}\,\msun$) and its member star counts, with no dark component. Their cluster grows tidal tails several kpc long within $\approx1.5\,$Gyr; these are narrow at first but widen progressively, as stars escape at different orbital phases and with different velocities, so that by the present day they are poorly defined and spread along the whole orbit. Selecting candidates along the proper motion track of their simulated tails, they report extra-tidal stars in \emph{Gaia} DR3 that match the tails in location and number. They attribute the non-detection by \citet{boldriniAbsenceObviousTidal2021} to the variation of the tail proper motion across the field, which those authors did not model, and to the difficulty of detecting tail stars near the Galactic disc. Their proper motion comparison stops at $\approx30\,$arcmin, near the onset of the outer rise, and does not reach the $30$--$70\,$arcmin range modelled here.  

\citet{boldriniAbsenceObviousTidal2021} studied whether a no-DM NGC~6397 can survive in the Milky Way's tidal field, using the collisionless octree code \textsc{gothic} with $10\,\msun$ particles and no stellar evolution, so the mass segregation and remnant population resolved by \citet{arnoldDirectNBodySimulations2025} are not followed; the faster relaxation of the reduced-$N$ cluster is compensated by rescaling time by a factor of $\approx7$. They found that it should grow tidal tails longer than $1\,$kpc within $\approx3.5\,$Gyr and be roughly disrupted by the present day, and proposed that a DM mini-halo could act as a protective shield, stripped before the stellar component. The simulated cluster orbits between $5.1$ and $9.2\,$kpc, whereas the measured orbit of NGC~6397 spans $2.6$--$6.3\,$kpc (Appendix~\ref{appendix:bv_orbit}), so its disruption time and tail morphology are not directly comparable with those of the real cluster.

Our own simulations are complementary. We take the cluster's measured present-day structure and evolve the tidal dynamics forward for $1.5\,$Gyr, which avoids assuming initial conditions a Hubble time ago and tuning them to the observations. We study the velocity dispersion between $20$ and $70\,$arcmin, extending well beyond the $\approx30\,$arcmin reached by the proper motion comparison of \citet{arnoldDirectNBodySimulations2025}. We show that tidal effects can plausibly produce the observed outer dispersion, although its amplitude depends on the orbital phase and evolutionary state at which our simulated cluster is observed. 

More broadly, other works have argued that outer dispersion rises like the one in NGC~6397 are a generic feature of tidally limited clusters rather than an exclusive signature of DM. \citet{wanDynamicsOutskirtsFour2022} found flat or rising dispersion profiles beyond the truncation radius in three of the four globular clusters they studied, NGC~1261, NGC~1851 and NGC~1904, all reproduced by $N$-body simulations in which escaped stars dominate, without a dark component. Energetically unbound `potential escapers' that remain temporarily trapped within the Jacobi radius inflate the dispersion and extend the density profile \citep{kupperPeculiaritiesVelocityDispersion2010,claydonPropertiesEnergeticallyUnbound2017,claydonSphericalModelsStar2019}. Consistently, the GC simulations of \citet{vitralPropertiesGlobularClusters2022a} find an inflated outer velocity dispersion for clusters both with and without a dark mini-halo, as a result of the host's tidal field. The additional boost to the velocity dispersion from the single-distance projection effect quantified here acts on top of these dynamical mechanisms.

\subsection{Constraints on predicted dark matter haloes}
\label{ssec:predicted_haloes}

\begin{figure*}
\centering
\includegraphics[width=0.89\textwidth]{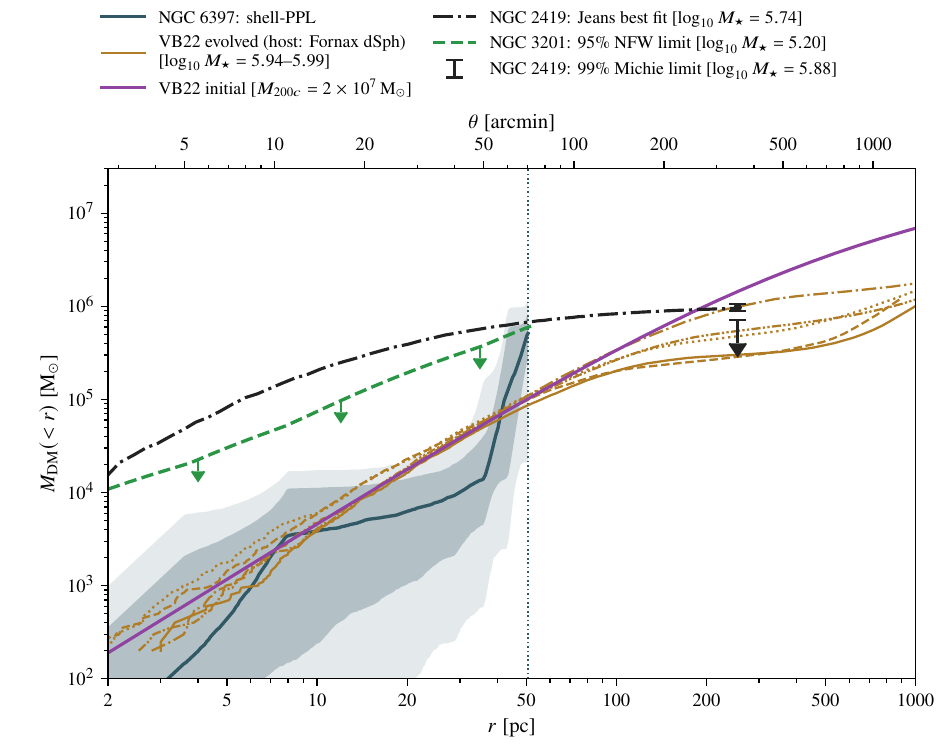}
\caption{Enclosed DM mass compared with literature halo models. The blue line and bands give the shell-PPL median and pointwise 68 and 95 per cent credible intervals for the $70\,$arcmin sample, ending at its projected radial limit (dotted line). Gold curves are the five halo profiles evolved within a Fornax-like dwarf galaxy by \citet{vitralPropertiesGlobularClusters2022a}, digitised from their figure and including stripped material; purple is their initial, unstripped NFW halo ($M_{200\rm c}=2\times10^{7}\,\msun$ at $z=0.36$, $c\simeq15$). Black shows NGC~2419 for comparison: the dot--dashed curve is the most likely non-parametric Jeans DM profile of \citet{ibataGlobularClustersPossess2013}, the circle their posterior mean dark mass within $10\,$arcmin with its rms, and the arrow the $99$ per cent upper limit from their Michie distribution function fit. The green dashed curve with downward arrows is the $95$ per cent profile-likelihood upper limit on the enclosed DM mass at each radius for NGC~3201, assuming an NFW halo, digitised from \citet{reynosoCordovaUpperLimitsDark2022} and shown only within their measured radial range ($0.16$--$51.9\,$pc; the plot starts at $2\,$pc). Bracketed legend values give each cluster's stellar mass $\log_{10}(M_\star/\msun)$, taken as the surviving bound mass for the evolved models of \citet{vitralPropertiesGlobularClusters2022a}, the posterior mean of each model for NGC~2419 and the reference value of \citet{reynosoCordovaUpperLimitsDark2022} for NGC~3201.}
\label{fig:halo_literature_comparison}
\end{figure*}

Fig.~\ref{fig:halo_literature_comparison} sets our constraint on the enclosed dark mass from our non-parametric PPL model against previous literature constraints on DM in other globular clusters, and theoretical models for GC haloes. In purple we show the unstripped NFW halo in which \citet{vitralPropertiesGlobularClusters2022a} embed their cluster ($M_{200\rm c}=2\times10^{7}\,\msun$, with a typical concentration for its mass and redshift). Between $\approx22$ and $32\,$pc our upper limit on the enclosed dark mass is comparable to this halo, with the one-sided $95$ per cent limit up to 14 per cent below it ($2.7\times10^{4}$ compared to $3.1\times10^{4}\,\msun$ at $27\,$pc). Over the radii of our data, this halo is similar to the one that the stellar mass--halo mass relation of \citet{zaritskyPhotometricMassEstimation2023}, as corrected by \citet{zaritskyCorrectionPhotometricMass2023}, assigns a dwarf galaxy of NGC~6397's stellar mass (a virial mass of $5.6\times10^{7}\,\msun$, of which we take the cosmic fraction, $84$ per cent, to be DM). Applying a relation calibrated on dwarfs to a GC is of course a naive extrapolation, but it sets a scale a cosmological halo may have. We are therefore beginning to constrain cosmologically motivated haloes, though only over the narrow range of radii that lie outside the dense core and approach the region we argue is affected by tides.

In gold we show how the initial NFW halo (purple) evolves in the simulations of \citet{vitralPropertiesGlobularClusters2022a}, which evolve a $10^{6}\,\msun$ GC within a Fornax-like dwarf galaxy.  The Milky Way tidal field may be expected to strip a halo more severely than a Fornax-like dwarf does, but the comparison illustrates that a tidally stripped halo may remain close to its unstripped profile over the range of the data. Their stripped DM also forms a second shell, but only beyond a few hundred parsecs, near the tidal radii of their clusters, and with a far gentler rise in enclosed mass than the jump we find in NGC~6397 between $36$ and $50\,$pc.

NGC~2419 (five to eight times the stellar mass of NGC~6397, depending on the model) provides a comparison with a published dark mass inference, shown for reference in Fig.~\ref{fig:halo_literature_comparison}. 
Its large distance ($88.5\,$kpc; \citealt{baumgardtAccurateDistancesGalactic2021}) makes it much less susceptible to Milky Way tides than NGC 6397, whose perigalacticon and apogalacticon are respectively 5 and 15 times smaller than those of NGC 2419 (from \citealt{Baumgardt23}). \citet{ibataGlobularClustersPossess2013} found the constrained mass to depend on the model. Non-parametric solutions of the Jeans equation prefer a dark mass of $9.7\pm0.8\times10^{5}\,\msun$ within $10\,$arcmin, roughly twice the stellar mass of the same solution, whereas a self-consistent Michie distribution function fitted to the same data prefers only $6$ per cent of the stellar mass and bounds the dark mass below $7.2\times10^{5}\,\msun$ at $99$ per cent confidence. The dark-to-stellar ratio their Jeans solutions favour is some six times the upper limit we allow at $R_{\rm fid}$. The authors caution that the recovered dark profile follows the stellar one rather than the NFW shape expected of a cosmological halo, and dropping the $25$ most central radial velocities reduces the inferred dark mass to $1.6\times10^{5}\,\msun$, a factor of six lower.

Fig.~\ref{fig:halo_literature_comparison} also shows an upper limit in  NGC 3201, whose peri- and apogalacticon are respectively 3.2 and 4 times greater than those of NGC~6397, implying weaker tides, and whose stellar mass is $\sim$40 per cent greater than that of NGC~6397. \citet{reynosoCordovaUpperLimitsDark2022} applied a spherical Jeans analysis to line-of-sight velocities in NGC~3201  obtained $95$ per cent upper limits on an NFW halo by profile likelihood, over $0.16$--$51.9\,$pc. Their bound is weaker than ours by about an order of magnitude up to $30\,$pc.

\subsection{When is proper motion forward modelling necessary?}
\label{ssec:pmforward_needed}

A star  with proper motion $\boldsymbol{\mu}$ at line-of-sight depth $\Delta s$  relative to that of the cluster centre acquires a velocity error $\delta {\bf v} \simeq - \kappa\,\boldsymbol{\mu}\,\Delta s$ when a common distance is adopted, where $\kappa = 4.7404\,\mathrm{km\,s^{-1}}\,(\mathrm{mas\,yr^{-1}\,kpc})^{-1}$. The cluster distance cancels from this velocity error, but not from the observable. In proper motion the same effect is  $\delta\boldsymbol{\mu}\simeq-\boldsymbol{\mu}\,\Delta s/D$, so what matters for the measured proper motions is the fractional depth $\Delta s/D$. For a selected population with rms depth $\sigma_s$, the corresponding rms  POS velocity error induced by the projection is $ \epsilon_{\mathrm{proj},j} \simeq \kappa|\mu_j|\sigma_s$, which is then combined in quadrature with the intrinsic dispersion. The value of $\sigma_s$ depends on projected radius, tidal structure and selection, and is not supplied by a catalogue tidal radius. We therefore  consider a characteristic error on POS velocity caused by projection as
\begin{equation}
     \epsilon_\mathrm{proj} \equiv \kappa\,r_{\rm t}\left(\mu_{\rm bulk}^2+\sigma_\mu^2\right)^{1/2} \simeq \kappa\,\mu_{\rm bulk}\,r_{\rm t} = v_{\rm bulk}\,\theta_{\rm t} \ ,
    \label{eq:proj_bias}
\end{equation}
where $r_{\rm t}$ and $\theta_{\rm t}=r_{\rm t}/D$ are the physical and angular tidal radii, $v_{\rm bulk}=\kappa\,\mu_{\rm bulk}D$ is the bulk transverse velocity, and $\sigma_\mu$ is the internal proper motion dispersion of the cluster. We use $\epsilon_\mathrm{proj}$ only as an order-of-magnitude scale for ranking clusters, obtained by taking a characteristic depth of order the catalogue tidal radius $r_{\rm t}$ (distinct from the Jacobi radius computed for NGC~6397 in Section~\ref{sssec:thetamax}) and the magnitude of the bulk proper motion. In every cluster with $\epsilon_{\rm proj}>1\,\mathrm{km\,s^{-1}}$, the bulk transverse velocity is at least ten times the central velocity dispersion, so dropping $\sigma_\mu$ changes $\epsilon_{\rm proj}$ by at most 0.5 per cent.  The distance cancels from this scale, so a distant cluster that is physically large or has a high proper motion can rank alongside a nearby one. The consequence for inference is shown directly in Fig.~\ref{fig:dm_posterior_pmforward_vs_singledist} (Appendix~\ref{appendix:singledist}), which compares the DM halo posteriors obtained with the PM-space likelihood against those from the single-distance approximation on the same NGC~6397 data. The same comparison on mocks whose DM content is known confirms the direction and size of the bias (Fig.~\ref{fig:mock_qdm_depth_bias}): with a DM halo  of normalisation $\zeta_{\rm DM}=0.071$, the single-distance fits shift it upwards by 29--70 per cent of the injected value in all four realisations tested, and on four equilibrium mocks with no DM they return posteriors that all exclude zero, where the PM-space fits do not (Section~\ref{ssec:results_simulations}).

The  characteristic POS velocity error due to projection also depends on how far out a cluster is modelled, because the line-of-sight depth of the tracer column grows with projected radius (equation~\ref{eq:proj_bias}): for the NGC~6397 S\'{e}rsic profile, the density-weighted rms depth rises from $7\,$pc at $2\,R_{\rm e}$ to $30\,$pc at $14.3\,R_{\rm e}$, our largest aperture. The single-distance approximation is therefore safe for the inner-region analyses in which it has been used: at the $2\,R_{\rm e}$ aperture of V+22, about the extent of the \emph{Gaia} proper motion dispersion profile of \citet{baumgardtMeanProperMotions2019} for this cluster, it inflates the dispersion by under $3$ per cent, comfortably within the quoted uncertainties. It fails only where an extended dark component would be detectable, at which point  $\epsilon_\mathrm{proj}$ becomes comparable to the local dispersion itself.

\begin{figure}
\includegraphics[width=\hsize]{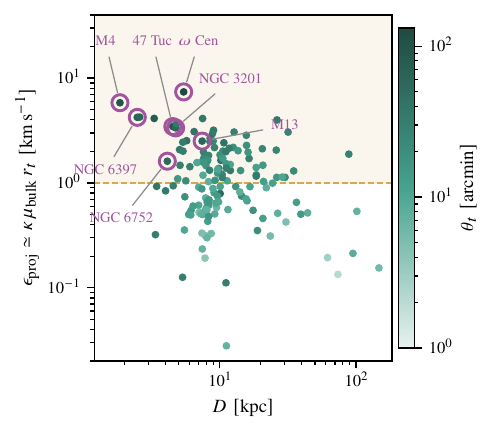}
\caption{
Approximate POS velocity error due to projection, $\epsilon_\mathrm{proj}
=\kappa\,\mu_{\rm bulk}\,r_{\rm t} = v_\mathrm{bulk}\,\theta_\mathrm{t}$ (equation~\ref{eq:proj_bias}) for the Galactic globular clusters, against heliocentric distance $D$, from the catalogues of \citet{baumgardtCatalogueMassesStructural2018} and \citet{baumgardtAccurateDistancesGalactic2021}. Points are coloured by the angular tidal radius $\theta_{\rm t}=r_{\rm t}/D$; the shaded band marks $\epsilon_{\rm proj}>1\,\mathrm{km\,s^{-1}}$. Proper motion forward modelling, as developed here, matters most for the outskirts of the circled clusters.}
\label{fig:projection_importance}
\end{figure}

Fig.~\ref{fig:projection_importance} ranks the Galactic globular clusters by  the characteristic POS velocity error caused by projection,  plotted against distance, using the structural parameters of \citet{baumgardtCatalogueMassesStructural2018} and \citet{baumgardtAccurateDistancesGalactic2021}, with points coloured by the angular tidal radius $\theta_{\rm t}=r_{\rm t}/D$. NGC~6397 has $\epsilon_{\rm proj}\approx4\,\mathrm{km\,s^{-1}}$, while $\omega$~Centauri reaches $\approx7\,\mathrm{km\,s^{-1}}$; M4 and 47~Tucanae also rank highly. These values identify clusters for which a single-distance conversion may affect outer-profile work. 

Several published claims of anomalous outer kinematics concern clusters that rank highly by this scale. For NGC~3201, $\epsilon_{\rm proj}\simeq3\,\mathrm{km\,s^{-1}}$ is comparable to the flat outer dispersion of $3.5\pm0.9\,\mathrm{km\,s^{-1}}$ measured at the Jacobi radius by \citet{bianchiniExploringOutskirtsGlobular2019}, indicating that the single-distance effect could be material there. M13 and NGC~6752, the rising-dispersion candidates of \citet{carlbergTestingDarkMatter2021}, similarly reach characteristic scales of $1.6$--$2.5\,\mathrm{km\,s^{-1}}$ at their tidal radii. The same systematic may enter the asymptotic dispersions used by \citet{hernandezAsymptoticKinematicsGlobular2020}. The effect is expected to be small where the signal lies well inside the tidal radius of a distant cluster with a small bulk proper motion, as for the rise beyond $\approx30\,$pc in M54 \citep{carlbergDarkMatterHalo2022}.

\subsection{Caveats}
\label{ssec:caveats}

Four groups of simplifications bound the strength of our conclusions. First, the likelihood describes the cluster as an equilibrium system and has no term for the potential escapers of Section~\ref{ssec:literature}. This is why we regard the apertures well inside the Jacobi radius as the reliable ones and read the preference at $\theta_{\rm max}=70\,$arcmin as contamination, because an equilibrium model presented with tidally heated stars tends to absorb them as mass, as the tidal mocks illustrate (Fig.~\ref{fig:tidal_analogue_halo}). Modelling this population explicitly is the natural extension of this study (Section~\ref{ssec:future}).

Second, the model has no internal rotation. NGC~6397 is among the slowest rotators known. \citet{bianchiniInternalRotationGlobular2018} place a $1\sigma$ upper limit of $V/\sigma = 0.03$ on its plane-of-sky rotation, the smallest of the 51 clusters in their \emph{Gaia} DR2 survey, and \citet{sollimaEyeGaiaGlobular2019} measure a three-dimensional amplitude of $0.48\pm0.17\,$km\,s$^{-1}$, under a tenth of the dispersion, with the rotation axis close to the plane of the sky ($i = 72.8^\circ\pm11.9^\circ$) so that the streaming appears almost entirely in the line of sight rather than in the proper motions we fit. Their global fraction of kinetic energy in ordered motion is $\xi = 0.004\pm0.001$. The line-of-sight measurement of \citet{petraliaSignatureSystemicRotation2024} is the largest of the three at $V_{\rm rot}/\sigma\simeq0.13$,\footnote{They tabulate $A_{\rm fit}/\sigma_{\rm rv} = 0.25$ against $\sigma_{\rm rv}=5.5\,$km\,s$^{-1}$; their $A_{\rm fit}$ is the difference between the mean velocities of the two hemispheres, and so is twice the mean streaming amplitude of either.} and simulated rotation curves peak at one to two half-mass radii \citep{vesperiniKinematicalFingerprints2014}, interior to the $4$--$10\,R_{\rm e}$ that determine our result. Unmodelled rotation would appear as a coherent tangential pattern, which an equilibrium model can absorb either as tangential anisotropy (within the prior range of $\beta_{\rm sym,\infty}$) or as additional dispersion, and hence as mass, so the direction of the resulting bias is not fixed; its amplitude is small at the radii that determine our result.

Third, a single S\'ersic profile supplies both the tracer density and the stellar mass, while NGC~6397 is strongly mass-segregated (\citealt{vitralDoesNGC63972021}): fainter stars are more extended than the \emph{Gaia}-bright tracer, so the true stellar mass profile in the outskirts may exceed the modelled one. Any such unmodelled stellar mass would be absorbed by the dark component, so our upper limits on the dark mass are conservative. A two-population fit leaves the halo evidence unchanged (Section~\ref{sssec:prior_sensitivity}). 

The outskirts are also the radii most sensitive to the field star model, which is itself set by the assumed tracer profile: both the tracer density and the field weight in equation~(\ref{eq:mixture}) come from the same S\'ersic profile, so the bound on $N_{\rm FS}/N_{\rm GC}$ is conditional on it. Because the uniform field density makes the field fraction rise steeply where the cluster profile falls, a tracer profile that misdescribes the outermost decade in surface density would be partly compensated by the field term. The adopted profile does over-predict the outer star counts of our sample. Beyond $30\,$arcmin the \emph{Gaia} counts are only $7$--$25$ per cent of those it predicts, so the field weight in the outermost bins is underestimated by a factor of $4$--$14$. An underweighted field term lets interlopers with discrepant proper motions be absorbed as cluster members, which would inflate the outer dispersion. The $21$ stars beyond $50\,$arcmin show no sign of this. Their proper motions are broader than at $30$--$50\,$arcmin but remain Gaussian, with only one star beyond $3\sigma$, and removing it lowers their dispersion by only 6 per cent. 

Fourth, two properties of the astrometric sample are not included in the likelihood.  First, our likelihood does not include the selection function of the $P_{\rm mem}$ membership cut (Section~\ref{sec:data}), which could in principle truncate the high-velocity tail and bias the inferred halo masses downwards. Because $P_{\rm mem}$ is a deterministic function of the measured proper motion, the cut is a hard boundary in proper motion space and every retained star lies inside it, so the largest retained offsets limit how tight the boundary can be: stars are retained at $3.2$--$4.3$ times the local proper motion dispersion in every annulus interior to $40\,$arcmin, including on the side of proper motion space facing the field population, where the boundary is tightest. Even if the boundary lay just beyond the largest retained offset, truncating a Gaussian population there would lower the measured dispersion by less than $2$ per cent and the enclosed mass by less than $3$ per cent, below our statistical uncertainties. Beyond $40\,$arcmin the sample is too sparse to place a tight bound, but a truncation there lowers the outer dispersion and therefore acts against the halo preference found at the largest apertures. Spatially correlated \emph{Gaia} EDR3 proper motion systematics are likewise not modelled, with a floor of $\simeq0.025\,\mathrm{mas\,yr^{-1}}$ on sub-degree scales \citep{vasilievGaiaEDR3View2021}, or $\simeq0.3\,\mathrm{km\,s^{-1}}$ at the cluster distance; they add coherent apparent velocity structure and so act to inflate the outer dispersions. They could be included as a floor in the per-star covariance, but sit nearly an order of magnitude below the $\simeq0.19\,\mathrm{mas\,yr^{-1}}$ dispersion measured in the bins that determine the outer result, so we use the catalogue's statistical errors alone, as \citet{vitralElusiveDarkCentral2023} also do.

\subsection{Future work}
\label{ssec:future}

The forward model can be applied without modification to any cluster with \emph{Gaia} proper motions, and Fig.~\ref{fig:projection_importance} identifies the systems where it matters most. Applying it to $\omega$~Centauri, 47~Tucanae, M4 and NGC~3201, and to the tentative DM halo candidates M13 and NGC~6752 \citep{carlbergTestingDarkMatter2021}, would test whether the elevated outer kinematics reported in these clusters survive a treatment that removes the single-distance bias.  The reformulation of the \mpo\ algorithm to handle the distance bias adds no computational cost; both likelihoods reduce to a single one-dimensional quadrature per star, and at matched settings the gradient evaluation, which dominates the sampling cost, is identical to within measurement scatter. The full measurement covariance, which the separable velocity-space distribution cannot represent, is included at the same time; its weight in the error budget grows as the measurement uncertainties approach the internal dispersion, so it matters most for precisely the distant systems where the depth term is negligible. The same marginalisation over unknown stellar distances extends to Jeans modelling of Milky Way field stars \citep[e.g.][]{nitschaiFirstGaiaDynamical2020}, where the parallax joins the per-star observable vector and is marginalised with its full covariance rather than inverted to a point-estimate distance. 

Where line-of-sight velocities are available, a joint analysis with the proper motions would further separate the halo from the central dark mass. Embedding a distribution-function description of the tidally limited cluster in the PM-space likelihood would let the outer apertures contribute signal instead of being set aside as systematics. The membership selection could be included in the forward model in the same way: because it is applied in the proper motion plane, its selection function can be evaluated for each star alongside the cluster and field densities, removing the need to treat it as an external systematic. The surface density could be fitted in the same step rather than supplied as a prior from a separate fit, with a more flexible profile than a single S\'ersic, so that the number counts and the field fraction are constrained by one description of the outskirts, provided the radial completeness of the astrometric sample relative to the photometry is also modelled. 

Deeper astrometry from future surveys will sharpen the constraints on the DM content of GCs. Combining \emph{Euclid} with \emph{Gaia} already yields proper motions of substantially higher precision for faint stars in the central field of NGC~6397 \citep{libralatoEuclidHighprecisionImaging2024}, and forecasts for a \emph{GaiaNIR}-like mission suggest that a DM halo of the kind sought here could be detected in a nearby cluster such as M4 \citep{henumGaiaGaiaNIRProbing2026}.

\section{Conclusions}
\label{sec:conclusions}

Whether any globular cluster retains a remnant DM halo is unsettled. We have tested this for NGC~6397, the second-closest cluster and one of the best targets for resolved kinematics, by applying Jeans modelling to its \emph{Gaia} EDR3 and \emph{HST} proper motions. In particular, we extended the Jeans mass-orbit modelling framework \mpo\ to work directly in proper motion space: the likelihood forward models each star's raw proper motion and marginalises over its heliocentric distance, in contrast to current Jeans modelling methods that work in velocity space. We support our dynamical analysis with $N$-body simulations of a stars-only NGC~6397 analogue, to separate the effects of DM and tides. Our main results are:

\begin{enumerate}
    \item Converting proper motions to velocities at one common distance, as velocity-space likelihoods do, biases the inferred dark mass upward and can manufacture a halo: on four equilibrium mocks containing no DM, the single-distance posterior excludes zero DM ($\zeta_{\rm DM}=0$) at $95$ per cent in every case, while our PM-space likelihood, which marginalises each star's unknown depth, does not.
    \item At intermediate apertures, where the data reach $4$--$6\,R_{\rm e}$ and lie well inside the Jacobi radius, the proper motions favour no DM: at $\theta_{\rm max}=20$--$30\,$arcmin the no-DM model is preferred over each of the three parametric families by Bayes factors of $4$--$9$. Out to $50\,$arcmin no parametric halo is preferred by a Bayes factor of more than $\simeq3$. The dark mass allowed within $ 5\,R_{\rm e}$ is at most $0.31$ of the enclosed stars-plus-CUO mass.
    \item A halo is significantly favoured only at the smallest and the two largest apertures. At $60$--$70\,$arcmin the sample reaches the Jacobi radius, and there the non-parametric model is preferred over every smooth halo family. Wherever the data extend beyond $\approx10\,R_\mathrm{e}\simeq36\,$pc (the pericentre Jacobi radius), it places the extra mass beyond that radius. At $11\,$arcmin the non-parametric fit places the dark mass mostly just beyond the data, and widening the aperture to $20\,$arcmin reduces that mass by an order of magnitude and reverses the evidence.
    \item $N$-body simulations of a purely stellar NGC~6397 on its orbit produce an outer dispersion rise like the observed one at some orbital phases. Mock catalogues drawn from 19 DM-free snapshots and fitted with the same \mpo\  equilibrium model return, at many (but not all) orbital phases, DM halo normalisations comparable to that measured from the data. Tides therefore offer a plausible origin for the outer rise in the dispersion.
    \item We assess which Galactic globular clusters are most exposed to the single-distance bias, and identify $\omega$~Centauri, M4, 47~Tucanae and NGC~3201 as priority targets for reanalysis in proper motion space.
\end{enumerate}

In conclusion, our analysis finds that the present-day internal dynamics of NGC~6397 do not require a dark matter halo. The methods developed here can be extended to the wider Galactic GC population in order to constrain their DM content.

\section*{Acknowledgements}

We thank Harry Desmond and Eugene Vasiliev for useful conversations. TY acknowledges support from UKRI Frontiers Research Grant [EP/X026639/1], which was selected by the ERC. TY is supported by a Hintze Fellowship at the Oxford Centre for Astrophysical Surveys, funded through generous support from the Hintze Family Charitable Foundation. TY thanks the New College (Oxford)--Johns Hopkins Centre for Cosmological Studies for a Balzan travel grant, funded by a Balzan Foundation Award to J.~Silk, which supported a visit during which part of this work was carried out. EV acknowledges funding from the Royal Society, under the Newton International Fellowship programme (NIF\textbackslash R1\textbackslash 241973). We thank Jonathan Patterson for smoothly running the Glamdring Cluster hosted by the University of Oxford, where some of the computations were performed. This work was also performed using resources provided by the Cambridge Service for Data Driven Discovery (CSD3) operated by the University of Cambridge Research Computing Service (\url{www.csd3.cam.ac.uk}), provided by Dell EMC and Intel using Tier-2 funding from the Engineering and Physical Sciences Research Council (capital grant EP/P020259/1), and DiRAC funding from the Science and Technology Facilities Council (\url{www.dirac.ac.uk}).

This work has made use of data from the European Space Agency (ESA) mission \emph{Gaia} (\url{https://www.cosmos.esa.int/gaia}), processed by the \emph{Gaia} Data Processing and Analysis Consortium (DPAC, \url{https://www.cosmos.esa.int/web/gaia/dpac/consortium}). Funding for the DPAC has been provided by national institutions, in particular the institutions participating in the \emph{Gaia} Multilateral Agreement. This work is also based on observations made with the NASA/ESA \emph{Hubble Space Telescope}, obtained from the data archive at the Space Telescope Science Institute, which is operated by the Association of Universities for Research in Astronomy, Inc., under NASA contract NAS 5-26555. 

This work made extensive use of \texttt{NumPyro} \citep{phanComposableEffectsFlexible2019}, \texttt{JAX} \citep{bradburyJAXComposableTransformations2018}, \texttt{harmonic} \citep{mcewenMachineLearningAssisted2021}, \texttt{AGAMA} \citep{vasilievAGAMAActionbasedGalaxy2019}, \texttt{GIZMO} \citep{hopkinsNewClassAccurate2015}, \texttt{galpy} \citep{bovyGalpyPythonLibrary2015}, \texttt{astropy} \citep{astropycollaborationAstropyProjectSustaining2022}, \texttt{numpy} \citep{harrisArrayProgrammingNumPy2020}, \texttt{scipy} \citep{virtanenSciPyFundamentalAlgorithms2020}, \texttt{matplotlib} \citep{hunterMatplotlib2DGraphics2007}, \texttt{corner} \citep{foremanmackeyCornerPyScatterplot2016} and \texttt{ArviZ} \citep{kumarArviZUnifiedLibrary2019}. ChatGPT \citep{openaiChatGPT2026} and Claude \citep{anthropicClaude2026} were used to assist with code development and manuscript preparation.

\section*{Data Availability}

The \emph{Gaia} EDR3 data underlying this work are publicly available from the \emph{Gaia} archive (\url{https://gea.esac.esa.int/archive/}). The globular-cluster structural parameters used in Section~\ref{ssec:pmforward_needed} are taken from the catalogues of \citet{baumgardtCatalogueMassesStructural2018} and \citet{baumgardtAccurateDistancesGalactic2021}. Our inference code, configuration files, posterior chains, the $N$-body simulation outputs and the analysis scripts that generate the figures will be shared on reasonable request to the corresponding author.

\bibliographystyle{mnras}
\bibliography{main,Gary}%

\appendix

\section{Relation to the velocity-space likelihood}
\label{app:vspace}

Earlier \mpo\ applications evaluate the likelihood in velocity space, projecting the velocity ellipsoid onto the sky \emph{before} integrating along the line of sight. We reproduce it here to show its relation to the PM-space likelihood of Section~\ref{sssec:forward_model}.

The plane-of-sky decomposition of the velocity ellipsoid is locally \citep*{Strigari+07}
\begin{subequations}\label{eq:projection}
\begin{flalign}
\sigma_{\rm POSr}^2(R\,|\,r) &= \left[1-\beta (r) + \beta(r)\,\frac{R^2}{r^2}\right]\,\sigma_r^2(r) \ ,\\
\sigma_{\rm POSt}^2(R\,|\,r) &= \left[1-\beta(r)\right]\,\sigma_r^2(r) \,= \sigma_\mathrm{t}^2(r) \ .
\end{flalign}
\end{subequations}
The local tangential POS dispersion  is equal to $\sigma_\mathrm{t}$, because the tangential sky direction is orthogonal to both the line of sight and the projected radius vector, so no part of $\sigma_r$ projects onto it. The radial POS dispersion receives contributions from both $\sigma_r$ and $\sigma_\theta$, weighted by the projection angle $R/r$.

Diagonalising equation~(\ref{eq:cmu}) in the tangent plane gives $\sigma_t^2$ perpendicular to $\mathbf w_i$ and $\sigma_t^2 + (\sigma_r^2-\sigma_t^2)|\mathbf w_i|^2$ along it, and in the single-line-of-sight limit $|\mathbf w_i|^2 = R^2/r^2$, returning equations~(\ref{eq:projection}a) and~(\ref{eq:projection}b) exactly. The difference is that the PM-space likelihood evaluates the projection point-by-point along each line of sight, where equations~(\ref{eq:projection}) presuppose a single global line-of-sight direction and a projected radius defined against it.

The corresponding local velocity distribution function is the separable \citep{vitralDoesNGC63972021} anisotropic Gaussian \citep{mamonMAMPOSStModellingAnisotropy2013}
\begin{equation}
    h(\mathbf{v}\,|\,R,r) = \mathcal{N}\!\left(v_{\rm POSr},\sigma_{\rm POSr}^2(R\,|\,r)\right)
    \mathcal{N}\!\left(v_{\rm POSt},\sigma_{\rm POSt}^2(R\,|\,r)\right) ,
      \label{eq:localvdf}
\end{equation}
where  $\mathcal{N}(x,\sigma^2)$ is the zero-mean Gaussian with variance $\sigma^2$. Local Gaussianity is the simplest assumption, and 
 performs well in tests on simulated haloes \citep{mamonMAMPOSStModellingAnisotropy2013} and dwarf spheroidal galaxies \citep{readBreakingBetaComparison2021}, even though the line-of-sight-\emph{integrated} velocity distribution $p(\mathbf{v}\,|\,R)$ can deviate significantly from Gaussian due to the superposition of different  Gaussians of different dispersions along the line of sight.

In the cluster rest frame, integration of $h$ over all three-dimensional radii consistent with the projected radius $R$ gives the intrinsic plane-of-sky velocity distribution (eqs. 4 and 18 of \citealt{mamonMAMPOSStModellingAnisotropy2013}):
\begin{equation}
    p_{\rm GC}^{\rm rest}(\mathbf{v}\,|\,R;\,\boldsymbol{\Theta}) = \frac{2}{\Sigma(R)}\, \int_R^\infty h(\mathbf{v}\,|\,R,r)\,\nu(r) \,\frac{r}{\sqrt{r^2-R^2}}\,{\rm d}r \ .
    \label{pvofR}
\end{equation}
The Abel kernel $r/\sqrt{r^2 - R^2}$ is the geometric weight for the line-of-sight projection, the tracer density $\nu(r)$ weights the contribution from each three-dimensional shell, the factor of~2 accounts for both sides of the cluster, and the normalisation by $\Sigma(R)$ makes equation~(\ref{pvofR}) a proper probability density --- the velocity-space counterpart of the column normalisation $W_i$ in equation~(\ref{eq:column}).

Equation~(\ref{pvofR}) is the intrinsic-frame analogue of our PM-space likelihood, equation~(\ref{eq:pm_forward_obs}). It is used in this work only to evaluate the posterior-predictive projected dispersions $\sigma_{\rm POSr}(R)$ and $\sigma_{\rm POSt}(R)$ overlaid on the binned-data plots.

\section{Bias from the single-distance approximation}
\label{appendix:singledist}

The inference is tested on equilibrium mock catalogues with known truth. We generate four independent realisations of a cluster with an injected exponential halo ($\zeta_{\rm DM}=0.071$, chosen to match the value inferred from the data at this aperture, and $a=0.25\,$kpc), using the same \texttt{AGAMA} Eddington construction as the $N$-body initial conditions (Section~\ref{sec:simulations}) but in the self-consistent stars + CUO + halo potential. From each realisation we draw a catalogue of 14\,018 stars within $70\,$arcmin, with proper motion uncertainties and covariances taken from the observed catalogue, and fit the exponential-halo model with the PM-space likelihood, holding the cluster distance fixed at the injected value. All four posteriors recover the injected $\zeta_{\rm DM}$ within their 68 per cent intervals, with one realisation displaced along the $\zeta_{\rm DM}$--$a$ degeneracy. The shared tracer and anisotropy parameters scatter about their injected values at close to the nominal rate, five of the 16 parameter--realisation pairs falling outside the 68 per cent interval against the $5.1$ expected.

\begin{figure*}
\centering
\includegraphics[width=\textwidth]{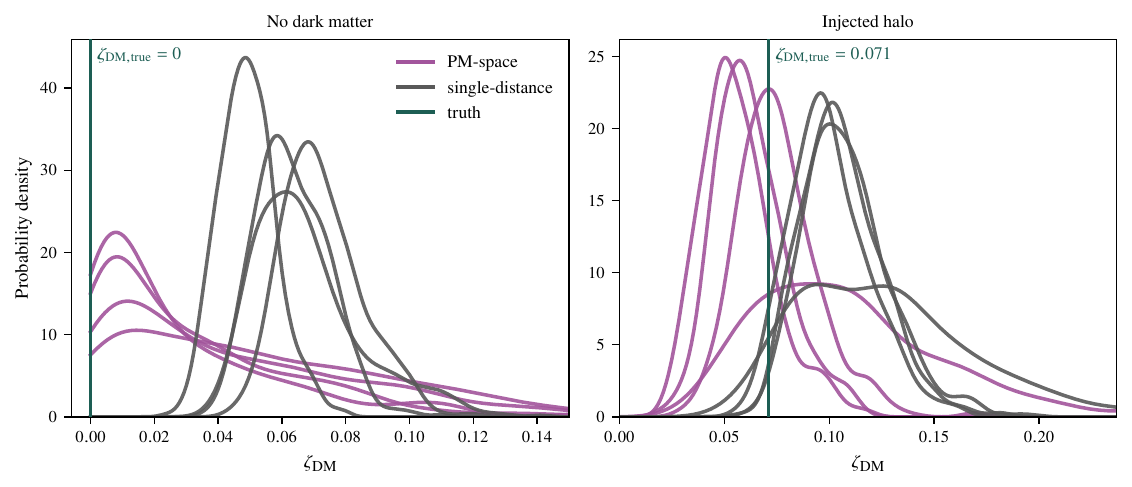}
\caption{Marginal  posteriors on the DM mass normalisation $\zeta_{\rm DM}$ from the PM-space likelihood (purple) and the matched single-distance approximation (grey), on equilibrium mocks whose DM content is known. Within each panel the two fits share the data, model, priors and full proper motion covariance, and hold the cluster distance fixed, differing only in whether each star's depth is marginalised along the line of sight or set to the common cluster distance. The teal vertical line marks the true $\zeta_{\rm DM}$. \emph{Left:} four independent mocks drawn from the stars-only \texttt{AGAMA} realisation used as the $N$-body initial conditions (Section~\ref{sec:simulations}), which contains no DM and no CUO. Every PM-space posterior peaks at the $\zeta_{\rm DM}=0$ boundary; every single-distance posterior excludes zero at 95 per cent. \emph{Right:} four realisations built in the self-consistent stars $+$ CUO $+$ halo potential with an injected halo at $\zeta_{\rm DM}=0.071$. The single-distance approximation shifts $\zeta_{\rm DM}$ upwards in all four. }
\label{fig:mock_qdm_depth_bias}
\end{figure*}

Each is then fitted again with the matched single-distance likelihood, which shares the data, model, priors and full proper motion covariance and differs only in converting each proper motion to a velocity at the common cluster distance instead of marginalising over the star's depth. The single-distance fits shift $\zeta_{\rm DM}$ upwards by $0.02$--$0.05$, i.e.\ 29--70 per cent of the injected value, in all four, while the PM-space fits straddle the truth (Fig.~\ref{fig:mock_qdm_depth_bias}, right panel). The left panel of the same figure is this pair of fits on mocks with no halo at all, reported in Section~\ref{ssec:results_simulations}. These are repeated-realisation recovery checks rather than a formal coverage calibration.

\begin{figure*}
\centering
\includegraphics[width=\textwidth]{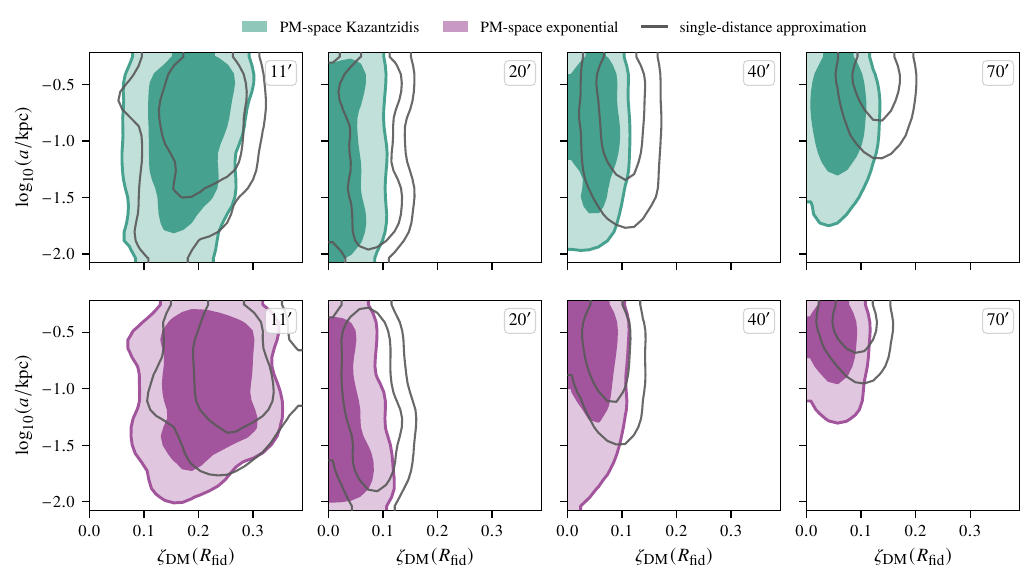}
\caption{Joint DM halo posterior distributions from the observed NGC~6397 catalogue, fitted with the PM-space likelihood and with the single-distance approximation (68 and 95 per cent credible regions). These are fits to the data, so no true $\zeta_{\rm DM}$ exists to mark; the equivalent comparison against an injected halo is Fig.~\ref{fig:mock_qdm_depth_bias}. Grey shows the single-distance approximation; filled coloured contours show the PM-space likelihood. The single-distance runs are identical to the PM-space runs shown here except for the likelihood, which converts each star's proper motion to a velocity with the single cluster distance instead of marginalising over its line-of-sight distance. Both sets of fits hold the cluster distance fixed rather than sampling it, so the comparison isolates the depth marginalisation. The single-distance approximation shifts $\zeta_{\rm DM}$ upwards at every aperture; at 70 arcmin its median changes from 0.060 to 0.129 for Kazantzidis and from 0.051 to 0.090 for exponential. Axes show the DM normalisation $\zeta_{\rm DM}$ (equation~\ref{eq:qdm}; uniform prior, plotted linearly) against the halo scale radius.}
\label{fig:dm_posterior_pmforward_vs_singledist}
\end{figure*}

Fig.~\ref{fig:dm_posterior_pmforward_vs_singledist} is a fit to the observed NGC~6397 catalogue, not a mock: it repeats the parametric halo runs with the single-distance likelihood in place of the PM-space one, so the two sets of fits differ only in the likelihood. The true halo is unknown here, so the mocks above supply the calibration. The shift here is in the same direction as in the mocks and of comparable size.

\section{Posterior distributions and model comparison}
\label{appendix:corners}

\begin{figure*}
\centering
\includegraphics[width=\textwidth]{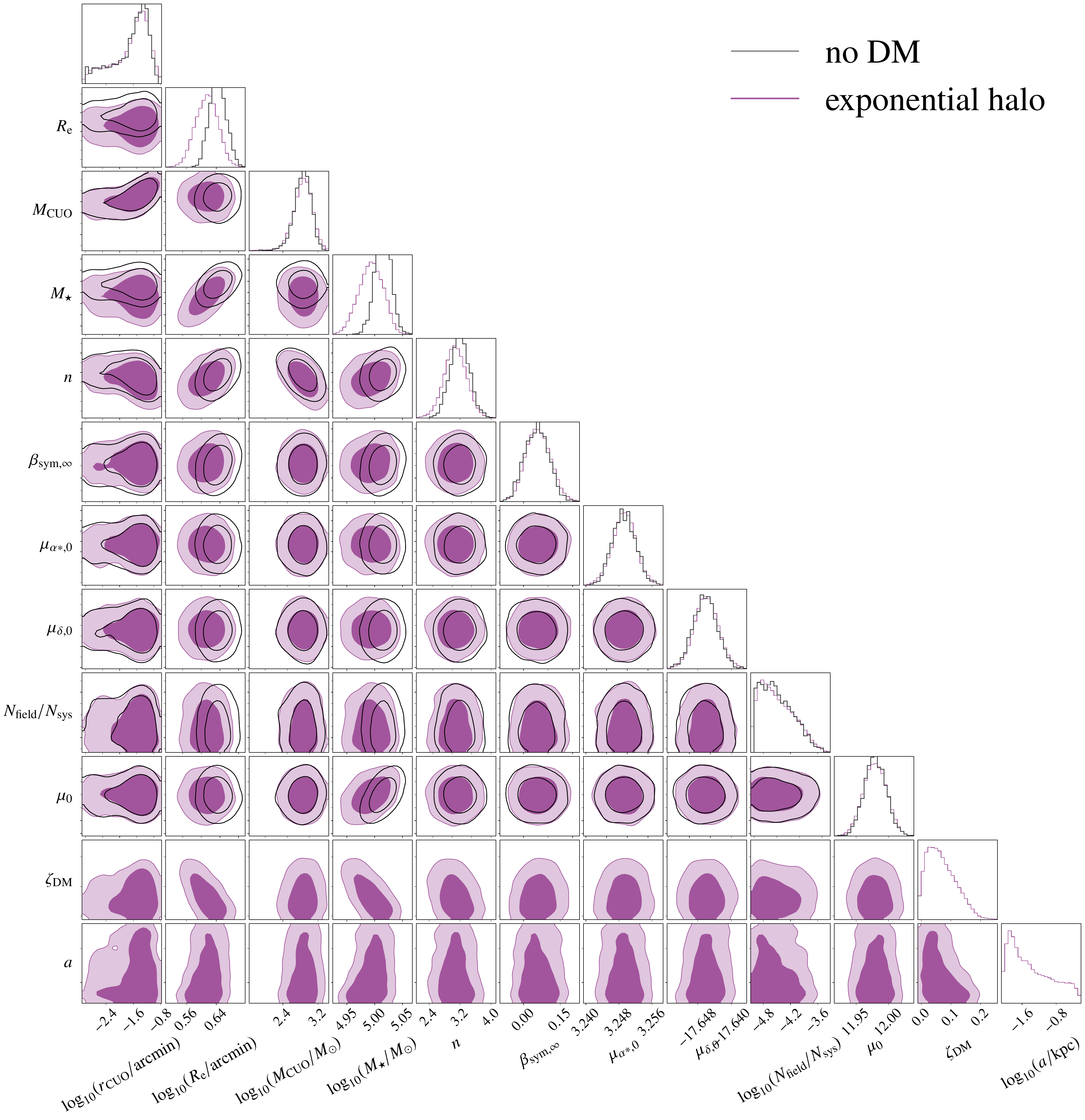}
\caption{Posterior distributions of the no-DM model (grey contours) and the exponential-halo model (purple filled contours, 68 and 95 per cent credible regions) at $\theta_{\rm max} = 20\,$arcmin. The two halo-only parameters, $\zeta_{\rm DM}$ and $\log_{10}(a/{\rm kpc})$, are shown for the exponential model only. Adding the halo leaves the shared parameters essentially unchanged, with only a slight decrease in the stellar scale radius $R_\star$ and mass $M_\star$.  The outer anisotropy parameter $\beta_{\rm sym,\infty}$ is consistent with zero, indicating isotropic orbits.
}
\label{fig:corner_nodm_expo}
\end{figure*}

Fig.~\ref{fig:corner_nodm_expo} overlays the full posterior distributions of the no-DM and exponential-halo models at $\theta_{\rm max} = 20\,$arcmin on their shared parameters. The halo normalisation and scale radius are also shown for the exponential model.

Table~\ref{tab:evidence} lists the Bayes factors of Fig.~\ref{fig:model-selection} with their \texttt{HARMONIC} uncertainties, together with those of the $M_{\rm CUO}=0$ runs discussed in Section~\ref{sssec:prior_sensitivity}.

\begin{table}
\centering
\caption{Bayesian evidence for each parametric DM halo model and the non-parametric shell-PPL model relative to the no-DM baseline, at every aperture. Entries are $\log_{10}B$, so the ``positive'', ``strong'' and ``very strong'' boundaries  of evidence of \citet{kassRaftery1995}  (see Section~\ref{sssec:mcmc}) fall at $0.48$, $1.30$ and $2.18$. Uncertainties are the \texttt{HARMONIC} internal uncertainties on the evidence differences, propagated in quadrature. The upper block uses the fiducial free-CUO treatment; the lower block fixes $M_{\rm CUO}=0$.}
\label{tab:evidence}
{\footnotesize
\setlength{\tabcolsep}{1.6pt}
\begin{tabular}{rrcccc}
\hline
\multicolumn{2}{c}{$\theta_{\rm max}$} & \multicolumn{4}{c}{$\log_{10}B$} \\
{}[arcmin] & [$R_{\rm e}$] & Kaz & Exp & gKaz & shell-PPL$^\dagger$ \\
\hline
\multicolumn{6}{c}{\textit{Fiducial (free CUO)}} \\
$11$ & $2.2$ & $+1.99\pm0.02$ & $+2.11\pm0.01$ & $+2.01\pm0.02$ & $+1.15\pm0.03$ \\
$20$ & $4.1$ & $-0.60\pm0.04$ & $-0.84\pm0.02$ & $-0.62\pm0.03$ & $-0.59\pm0.04$ \\
$30$ & $6.1$ & $-0.76\pm0.03$ & $-0.95\pm0.02$ & $-0.75\pm0.04$ & $-0.72\pm0.03$ \\
$40$ & $8.2$ & $+0.43\pm0.01$ & $+0.43\pm0.02$ & $+0.48\pm0.02$ & $+1.05\pm0.04$ \\
$50$ & $10.2$ & $+0.22\pm0.02$ & $+0.33\pm0.02$ & $+0.30\pm0.06$ & $+0.98\pm0.10$ \\
$60$ & $12.2$ & $+1.03\pm0.02$ & $+1.60\pm0.02$ & $+1.20\pm0.02$ & $+3.17\pm0.06$ \\
$70$ & $14.3$ & $+1.13\pm0.02$ & $+1.80\pm0.02$ & $+1.35\pm0.02$ & $+3.57\pm0.07$ \\
\hline
\multicolumn{6}{c}{\textit{$M_{\rm CUO}=0$ alternative}} \\
$11$ & $2.2$ & $+3.02\pm0.02$ & $+2.90\pm0.02$ & $+3.02\pm0.02$ & $+1.77\pm0.17$ \\
$20$ & $4.1$ & $-0.53\pm0.02$ & $-0.84\pm0.01$ & $-0.51\pm0.02$ & $+0.07\pm0.03$ \\
$40$ & $8.2$ & $-0.10\pm0.03$ & $-0.34\pm0.02$ & $-0.03\pm0.03$ & $+1.05\pm0.05$ \\
$70$ & $14.3$ & $+0.53\pm0.01$ & $+0.73\pm0.01$ & $+0.63\pm0.01$ & $+3.21\pm0.02$ \\
\hline
\end{tabular}
}
\vspace{2pt}\parbox{\columnwidth}{\footnotesize $^\dagger$ Shell-PPL has wide per-shell priors and so a large Occam penalty; its evidences are conservative against both the no-DM and the parametric models (Section~\ref{sssec:mcmc}).}
\end{table}

\section{Further diagnostics of the simulated dispersion profiles}
\label{appendix:unbound}

\subsection{Bound and unbound particles}

\begin{figure*}
\centering
\includegraphics[width=\textwidth]{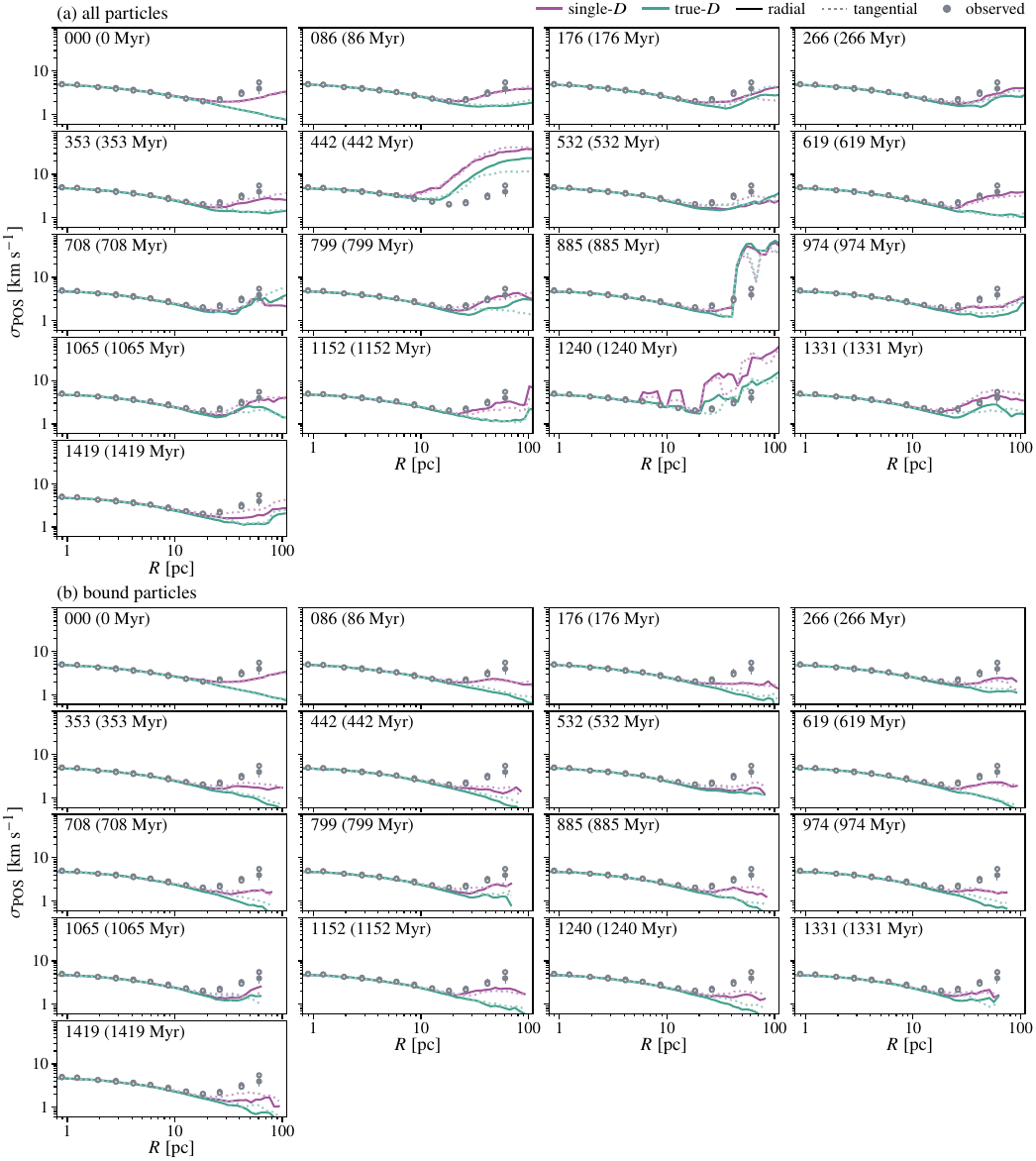}
\caption{Proper motion dispersions converted to velocity units, $\sigma_{\rm POS}$, for all 17 one-per-orbit radial-phase snapshots of the fiducial McMillan17 no-DM $\epsilon=0.02\,$pc simulation, each projected to the same $t=0$ viewing geometry and plotted on identical axes. Panel (a) includes all particles; panel (b) restricts the same snapshots to the gravitationally bound sets of Section~\ref{ssec:unbinding}. Purple and teal show the single-$D$ and true-$D$ conversions; solid and dotted curves show the radial and tangential components; grey filled and open points show the observed NGC~6397 radial and tangential profiles converted at $D_0=2.48\,$kpc. The snapshots at $t=86$, $799$ and $1331\,$Myr are examined further in Fig.~\ref{fig:multipanel_orbit_pm_examples}; all 17, with the two strict analogues, supply the mock catalogues of Fig.~\ref{fig:tidal_analogue_halo}. Most of the outer rises, and their phase-to-phase variation, disappear from the bound-only profiles.}
\label{fig:simulation_profile_grid}
\end{figure*}

Fig.~\ref{fig:simulation_profile_grid} shows the complete one-per-orbit radial tidal-phase sequence for the fiducial simulation, complementing the strict current-state analogues of Fig.~\ref{fig:multipanel_orbit_strict_analogues}. Panel (a) includes every particle, as an observed catalogue would, while panel (b) repeats the identical snapshots after restricting them to the gravitationally bound sets defined in Section~\ref{ssec:unbinding}. Placing the two grids on the same axes makes the contribution of stripped material visible directly. The large and strongly phase-dependent outer rises in the all-particle profiles are substantially reduced or removed in the bound-only profiles.

\subsection{Single-distance projection boost versus halo boost}
\label{appendix:boost}

\begin{figure}
\centering
\includegraphics[width=\columnwidth]{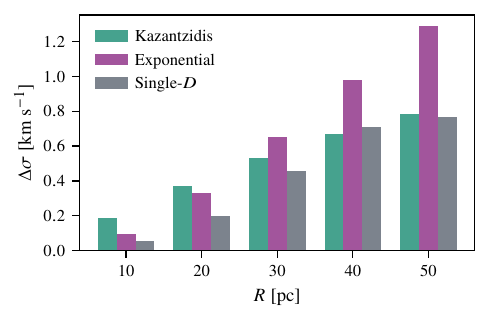}
\caption{Outward boost in the plane-of-sky velocity dispersion as a function of projected radius: the single-distance projection boost measured in the $t=0$ state of the fiducial McMillan17 $N$-body simulation (Section~\ref{ssec:sim_projection}) compared with the conditional boost produced by the best-fitting Kazantzidis and exponential DM haloes. The projection boost is comparable to the halo boosts at $30$ to $50\,$pc, where the observed dispersion turns up.}
\label{fig:boost_comparison}
\end{figure}

Fig.~\ref{fig:boost_comparison} compares, as a function of projected radius, the outward boost in the plane-of-sky velocity dispersion produced by the single-distance conversion in the fiducial $N$-body simulation (Section~\ref{ssec:sim_projection}) with the boost that a Kazantzidis or exponential DM halo of the inferred mass would produce. The comparison uses the $t=0$ state of the fiducial McMillan17 simulation. For each halo family, we hold all shared parameters at their best-likelihood values in that halo fit and calculate the conditional halo boost by switching only the DM contribution from its best-fit value to zero. At $30$, $40$ and $50\,$pc the single-distance boosts are $0.46$, $0.71$ and $0.77\,\mathrm{km\,s^{-1}}$, respectively: $85$--$106$ per cent of the Kazantzidis-halo boost and $60$--$73$ per cent of the exponential-halo boost. The projection artefact therefore has the amplitude required to contribute materially to a conventional single-distance halo inference, consistent with the matched posterior shift in Fig.~\ref{fig:dm_posterior_pmforward_vs_singledist}. The simulation boost is measured directly from the $t=0$ single-$D$ and true-$D$ conversions and is independent of the inference; the evolved projection boost is phase- and component-dependent.

\section{The orbit of the Boldrini \& Vitral (2021) simulation}
\label{appendix:bv_orbit}

\begin{figure*}
\centering
\includegraphics[width=\textwidth]{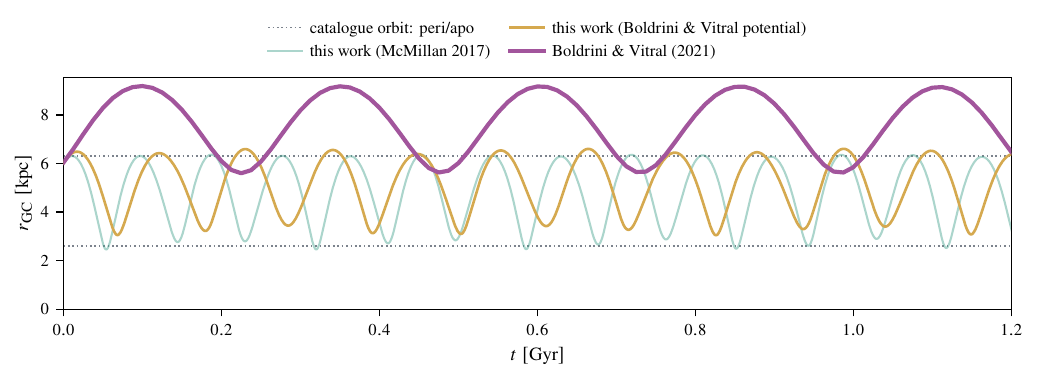}
\caption{Galactocentric distance $r_{\rm GC}$ against time for the published \citet{boldriniAbsenceObviousTidal2021} simulation (purple), our reproduction in their own potential (gold), and our fiducial \citet{mcmillanMassDistributionGravitational2017} run (faint teal). The grey dotted lines mark the \emph{Gaia} EDR3 catalogue pericentre and apocentre of NGC~6397. All curves are plotted in raw simulation time; the snapshot times in fig.~4 of \citet{boldriniAbsenceObviousTidal2021} are instead their rescaled $T^{\rm c}$, $\approx7.3$ times the simulation time for this run. The Boldrini \& Vitral orbit never descends below $\simeq5.6\,$kpc, missing every pericentric passage of the catalogue orbit.}
\label{fig:bv_orbit}
\end{figure*}

The $N$-body simulation of \citet{boldriniAbsenceObviousTidal2021} was run on an orbit that differs substantially from the measured \emph{Gaia} EDR3 orbit of NGC~6397. Fig.~\ref{fig:bv_orbit} shows the Galactocentric distance of their standard run (Run 3), from the orbital-radius track of that run provided by the authors. It is compared with two of our own runs and with the \emph{Gaia} EDR3 orbit of the cluster in the online catalogue (peri $\simeq2.6$, apo $\simeq6.3\,$kpc; \citealt{baumgardtMeanProperMotions2019,vasilievGaiaEDR3View2021}). The simulated cluster of \citet{boldriniAbsenceObviousTidal2021} oscillates between $\simeq5.6$ and $\simeq9.2\,$kpc, consistent with the $5.1$--$9.2\,$kpc they report for all their runs: its pericentre lies close to the catalogue apocentre, and it never descends below $\simeq5.6\,$kpc, so it misses every pericentric passage of the catalogue orbit. Integrating the present-day state of NGC~6397 in their potential returns pericentre $3.2$ and apocentre $6.5\,$kpc, close to the catalogue orbit, and our fiducial McMillan17 run recovers the catalogue orbit (Section~\ref{sec:simulations}), so the difference does not come from the potential model. Nor can the small change from their \emph{Gaia} DR2 starting point (orbital radius $5.91$ against $6.01\,$kpc) or dynamical friction (Section~\ref{sec:simulations}) account for it.

\bsp%
\label{lastpage}

\end{document}